\documentclass[11pt,a4paper]{article}
\usepackage[T1]{fontenc}
\usepackage{lmodern}
\usepackage[margin=25mm]{geometry}

\usepackage{graphicx}
\usepackage{subcaption}
\usepackage{amsmath,amssymb,amsthm,mathtools,booktabs,microtype}
\usepackage[colorlinks=true,linkcolor=blue,citecolor=blue,urlcolor=blue]{hyperref}
\hypersetup{pdftitle={Quantum certification of financial decisions with ambiguity-adaptive cost}}
\usepackage{enumitem,needspace,placeins}
\usepackage{xcolor}
\usepackage{tikz}
\usetikzlibrary{arrows.meta,positioning,calc,decorations.pathreplacing,fit,backgrounds}
\usepackage{quantikz}
\setlist{nosep}
\newtheorem{theorem}{Theorem}[section]
\newtheorem{proposition}[theorem]{Proposition}
\newtheorem{lemma}[theorem]{Lemma}
\newtheorem{corollary}[theorem]{Corollary}
\theoremstyle{definition}

\theoremstyle{remark}
\newtheorem{remark}[theorem]{Remark}
\theoremstyle{plain}
\newif\ifshowtodos\showtodostrue

\newcommand{\E}{\mathbb E}
\newcommand{\Prb}{\mathbb P}
\newcommand{\eps}{\epsilon}
\newcommand{\ind}{\mathbf 1}
\DeclareMathOperator{\Var}{Var}
\title{Quantum certification of financial decisions\\ with ambiguity-adaptive cost}
\author{Xiaohan Lu$^{1}$, {Ranyiliu Chen}$^{2}$\footnote{Corresponding author: chenranyiliu@quantumsc.cn}, {Xin Wang}$^{1}$\footnote{Corresponding author: felixxinwang@hkust-gz.edu.cn}\\[2pt]
\small $^{1}$Thrust of Artificial Intelligence, Information Hub,\\
\small The Hong Kong University of Science and Technology (Guangzhou)\\
\small $^{2}$Quantum Science Center of Guang dong-Hong Kong-Macao Greater Bay Area}
\date{\today}
\begin{document}
\maketitle

\begin{abstract}
Validating a financial decision rule, such as an early-exercise or credit-exposure policy, requires certifying that its value loss relative to the optimal choice lies within a tolerance $\epsilon$. Because the loss integrand has a nondifferentiable kink at the decision boundary, direct estimation forces classical and quantum methods into nested simulation. Here we bound the loss with a smooth quadratic certificate that remains valid for any positive magnitude predictor, even when misspecified. Uncomputing the inner simulation in a coherent quantum circuit averages future paths in amplitude before Born's rule squares the norm, reducing certification to single-layer amplitude estimation. We characterize the optimal trade-off between certificate tightness and query cost and prove a quadratic speedup over classical testing, with quantum cost scaling sublinearly in $1/\epsilon$ when near-boundary probability mass is small. On benchmark families, our protocol uses up to $88$ times fewer simulator queries than an oracle-informed classical baseline. Applied to a two-asset Bermudan option, the certificate accurately ranks regression policies, is $3.7$--$6.2$ times tighter than non-nested martingale-dual bounds, and localizes loss by exercise date.
\end{abstract}


\section{Introduction}\label{sec:intro}

Financial institutions routinely act on decisions whose value depends on
uncertain future market states, such as whether a derivative portfolio
contributes positive credit exposure or whether to exercise an early-exercise
option rather than continue. Constructing candidate decision rules is now
relatively inexpensive. In standard practice, a regression or machine-learning
surrogate approximates the conditional payoff $m(X)=\E[\Phi\mid X]$ given the
current market state $X$, and the sign of that fit defines a binary action
$s(X)\in\{-1,1\}$. Beyond classical surrogates, quantum machine-learning
pipelines are increasingly investigated across portfolio optimization, market
prediction, derivative pricing and risk management~\cite{mironowicz2026}; for
example, quantum circuit Born machines have been benchmarked against classical
restricted Boltzmann machines on correlated foreign-exchange distributions,
showing competitive scaling in simulation alongside performance gaps on noisy
hardware~\cite{coyle2021}. Because any heuristic, learned or hardware-evaluated
model carries approximation error or noise, risk teams must validate a proposed
rule independently. Given a nonnegative scenario weight $w(X)$, validation asks
whether the value loss relative to the optimal choice,
$L_s=\E\bigl[w\,(-s\,m)_+\bigr]$, lies within an acceptable tolerance $\eps$.

Validating a fixed rule is substantially harder than fitting it. Substituting a
single path payoff $\Phi$ for $m$ inside $(-s\,\cdot\,)_+$ overestimates $L_s$
by Jensen's inequality, whereas evaluating $L_s$ directly is a nested
expectation whose integrand has a nondifferentiable kink at the decision
boundary $m=0$, where the sign of the inner conditional mean is also hardest to
resolve. Classical nested simulation addresses this bottleneck either by
optimizing uniform inner-sample allocations~\cite{gordyjuneja}, by sequentially
concentrating inner draws on outer scenarios near the
threshold~\cite{broadiedumoallemi,gilesportfolio}, or by coupling coarse and
fine inner approximations through multilevel Monte Carlo and its antithetic or
quasi-Monte Carlo extensions~\cite{giles,gilesgoda,xu}. In statistical learning
and optimal stopping, near-boundary difficulty is similarly characterized
through margin conditions~\cite{audibert,belomestny} and targeted sequential
boundary designs~\cite{gramacyludkovski}. When an upper bound on stopping
suboptimality is required, classical practice typically relies on martingale
duality~\cite{rogers,haughkogan}, which either reintroduces inner rollouts in
primal--dual simulation~\cite{andersen} or incurs a global regression-error
penalty in non-nested martingale constructions~\cite{belomestnydual}. Across
these approaches, directly estimating $L_s$ still requires resolving inner
conditional means where the decision is most ambiguous.

On the quantum side, amplitude estimation~\cite{brassard} provides a quadratic
speedup for single-layer expectation estimation~\cite{montanaro,kothari} and
underpins quantum algorithms for option
pricing~\cite{rebentrost,stamatopoulos,chakrabarti}, risk
metrics~\cite{woerneregger}, credit valuation adjustments~\cite{alcazar},
multilevel simulation of stochastic differential Eqs.~\cite{anmlmc} and
regression-based optimal stopping~\cite{qlsm}. Extending these speedups to
nonsmooth functions of conditional expectations is nontrivial because naive
multilevel coupling breaks down across a kink; recent quantum
nested-expectation algorithms overcome this by embedding an inner quantum mean
estimator coherently within an outer multilevel schedule, achieving a
near-optimal $\widetilde O(1/\eps)$ query cost for Lipschitz
functionals~\cite{nonlinear,sun}. Those estimators, however, solve a harder
two-sided approximation problem and therefore retain an inner estimation layer
across outer scenarios. Model validation asks only a one-sided question, namely
an upper bound tight enough to compare with $\eps$. Meanwhile, frequency-domain
analyses of quantum circuits with nonlinear amplitude embedding show that
shifting classical inputs across signed domains alters the expressivity of
measurement observables, whereas increasing circuit depth compounds
noise-induced variance suppression~\cite{kang2026}. Here we show that combining
a signed payoff shift with coherent uncomputation yields a parameter-free,
single-layer audit circuit whose query cost can fall below $1/\eps$.

\begin{figure}[htbp]
\centering
\definecolor{iopNavy}{HTML}{1B365D}
\definecolor{iopBlue}{HTML}{2E6B9E}
\definecolor{iopCoral}{HTML}{C84B31}
\definecolor{iopTeal}{HTML}{1F7A6B}
\definecolor{iopSlate}{HTML}{4A5568}
\begin{tikzpicture}[
  >=Latex, font=\footnotesize,
  stage/.style={draw=iopNavy!70, fill=iopBlue!7, semithick, rounded corners=3pt,
    minimum height=1.25cm, text width=2.35cm, align=center},
  result/.style={draw=iopTeal!80!black, fill=iopTeal!9, semithick, rounded corners=3pt,
    minimum height=0.62cm, text width=1.95cm, align=center},
  gate/.style={draw=iopNavy!85, fill=iopBlue!10, semithick, rounded corners=2pt,
    minimum width=1.15cm, minimum height=0.62cm},
  rot/.style={gate, draw=iopCoral!90!black, fill=iopCoral!12},
  proj/.style={gate, draw=iopTeal!85!black, fill=iopTeal!11},
  dot/.style={circle, inner sep=0pt, minimum size=3.8pt, fill=#1},
  gatecap/.style={font=\scriptsize, text height=1.5ex, text depth=0.4ex, text=iopSlate},
  flow/.style={->, semithick, black!65}
]
  \node[anchor=west] at (-0.45,0.85) {(a)};
  \node[stage] (in)   at (1.15,0)  {Decision $s$,\\magnitude $b$,\\bound $D_b$};
  \node[stage] (circ) at (4.60,0)  {Coherent\\audit circuit};
  \node[stage] (qae)  at (8.05,0)  {Amplitude\\estimation};
  \node[result] (yes) at (12.05,0.48)  {Certified};
  \node[result, draw=black!45, fill=black!4] (no) at (12.05,-0.48) {Not certified};
  \draw[flow] (in) -- (circ);
  \draw[flow] (circ) -- (qae);
  \draw[semithick, black!65] (qae.east) -- (9.95,0);
  \draw[flow] (9.95,0) |- (yes.west);
  \draw[flow] (9.95,0) |- (no.west);
  \node[font=\scriptsize, anchor=south] at (10.42,0.50) {$\bar W\le\eps$};
  \node[font=\scriptsize, anchor=north] at (10.42,-0.50) {$\bar W>\eps$};

  \begin{scope}[on background layer]
    \fill[iopBlue!5] (circ.south west) -- (circ.south east) -- (12.24,-1.58) -- (1.06,-1.58) -- cycle;
    \fill[iopBlue!5, rounded corners=3pt] (0.95,-4.75) rectangle (12.35,-1.55);
  \end{scope}

  \node[anchor=west] at (-0.45,-1.55) {(b)};
  \foreach \y/\lab in {-2.10/{Outer $|0\rangle_X$},-3.05/{Inner $|0\rangle_Y$},-4.00/{Flag $|0\rangle$}}
    \node[anchor=east] at (0.90,\y) {\lab};
  \draw[semithick, black!75] (1.05,-2.10) -- (12.20,-2.10);
  \draw[semithick, black!75] (1.05,-3.05) -- (11.20,-3.05);
  \draw[semithick, black!75] (1.05,-4.00) -- (11.20,-4.00);
  \draw[semithick, black!65] (1.25,-2.21) -- (1.36,-1.99);
  \draw[semithick, black!65] (1.25,-3.16) -- (1.36,-2.94);

  \node[gate] (Up) at (2.50,-2.10)  {$U_{\widetilde p_b}$};
  \node[gate] (Uy) at (4.70,-3.05)  {$U_{Y|X}$};
  \node[rot]  (Ra) at (6.90,-4.00)  {$R_a$};
  \node[gate] (Ud) at (9.10,-3.05)  {$U_{Y|X}^{\dagger}$};
  \node[proj] (Py) at (11.20,-3.05) {$|0\rangle\!\langle 0|$};
  \node[proj] (Pf) at (11.20,-4.00) {$|1\rangle\!\langle 1|$};

  \draw[semithick, iopNavy!90] (4.70,-2.10) node[dot=iopNavy!90] {} -- (Uy.north);
  \draw[semithick, iopCoral!90!black] (6.90,-2.10) node[dot=iopCoral!90!black] {} -- (Ra.north);
  \node[dot=iopCoral!90!black] at (6.90,-3.05) {};
  \draw[semithick, iopNavy!90] (9.10,-2.10) node[dot=iopNavy!90] {} -- (Ud.north);

  \node[gatecap] at (2.50,-4.53)  {prepare};
  \node[gatecap] at (4.70,-4.53)  {simulate};
  \node[gatecap] at (6.90,-4.53)  {rotate};
  \node[gatecap] at (9.10,-4.53)  {uncompute};
  \node[gatecap] at (11.20,-4.53) {project};
\end{tikzpicture}
\caption{Overview of the one-sided audit. (a) A supplied decision $s$,
magnitude $b$ and source bound $D_b\ge|\Phi-sb|$ define a coherent audit
circuit. Amplitude estimation returns an upper certificate $\bar W$, certifying
the decision when $\bar W\le\eps$. (b) The audit circuit prepares the
reweighted outer register, simulates the inner register conditionally on it,
encodes the normalized shifted source $a=(\Phi-sb)/D_b$ in a flag qubit through
$R_a$, and reverses the inner simulation. The final projection averages this
shifted source over $Y$ in amplitude before squaring, so no separate inner mean
estimation is needed.}
\label{fig:overview}
\end{figure}
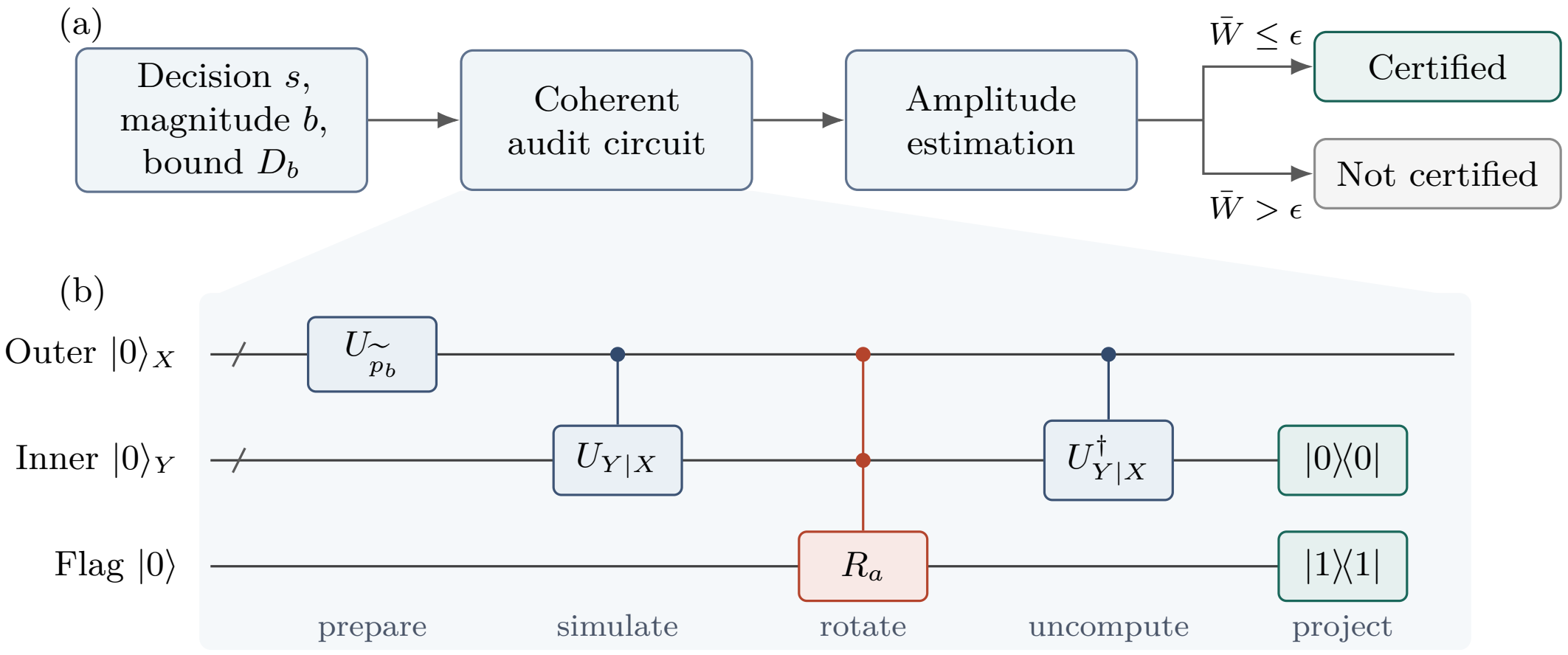

Our starting point is an algebraic identity that replaces the kink with a
smooth quadratic upper envelope. For any strictly positive magnitude function
$b(X)$,
\begin{equation}
 W_b=\E\frac{w(m-sb)^2}{4b}
     =L_s+\E\frac{w(|m|-b)^2}{4b}.
 \label{eq:intro-certificate}
\end{equation}
Because the second term is nonnegative everywhere, $W_b$ bounds $L_s$ from
above for every decision $s$ and every positive $b$: misspecifying either the
decision rule or the model used to choose $b$ loosens the bound through an
explicit calibration slack without compromising validity. While evaluating a
squared conditional mean classically still requires multiple inner draws per
scenario to suppress conditional variance, a coherent simulator produces
Eq.~\eqref{eq:intro-certificate} directly through interference
(Fig.~\ref{fig:overview}). Rotating a flag qubit by a normalized shifted
payoff and uncomputing the inner simulation averages the amplitude over future
paths before Born's rule squares it; omitting uncomputation would retain
conditional variance and loosen the bound near the boundary. Projecting onto
the uncomputed inner register and the rotated flag encodes $W_b$ into a
single-circuit success probability, reducing certification to one
amplitude-estimation task with no inner mean estimation.

Replacing value estimation with one-sided certification changes what governs
the simulation budget: the query cost now tracks how often the decision is
nearly tied rather than target precision alone. Across all decision problems,
coherent projection provides a quadratic query speedup over classical testing.
Whenever little probability mass sits near the decision boundary, and further
once states certified to have the correct sign are masked out, the one-sided
formulation lowers both classical and quantum costs, pushing the quantum query
scaling below the $\widetilde O(1/\eps)$ barrier of nested-expectation
estimators. This sublinear scaling in $1/\eps$ persists when the circuit
normalization must be learned from the original scenario law. We also
characterize the exact calibration frontier trading certificate tightness
against query cost, and establish a query--depth trade-off that quantifies the
speedup retained by short coherent circuits.

We apply this framework to multi-date Bermudan stopping, where summing the
certificate across exercise dates bounds the optimality gap of a fixed exercise
policy. On a two-asset lattice, the certificate ranks five regression policies
in exact agreement with their true optimality gaps, is $3.7$--$6.2$ times
tighter than the non-nested martingale-dual bound constructed from the same
continuation predictors, and localizes most of the loss to the final three
exercise dates. Across benchmark source families, an oracle-informed classical
likelihood-ratio comparator requires $44$--$88$ times more simulator queries at
the finest tolerance.

Section~\ref{sec:decision} develops the quadratic certificate and its
calibration frontier. Section~\ref{sec:projection} presents the conditional
projection circuit, and Sec.~\ref{sec:advantage} establishes tight query
complexities, the unknown-normalizer protocol and pricing-work accounting,
including bounded-depth execution. Section~\ref{sec:stopping} treats Bermudan
exercise policies, Sec.~\ref{sec:numerics} reports the numerical benchmarks,
and Sec.~\ref{sec:discussion} concludes. Proofs, finite-precision bounds and
extensions to heterogeneous simulation costs appear in the appendices.

\section{Decision-aware financial certificates and calibration}\label{sec:decision}

Consider an outer market state $X$ and conditional simulation randomness $Y$,
together with a real integrable payoff source $\Phi(X,Y)$ whose conditional
mean is $m(X)=\E[\Phi\mid X]$. Relative to a baseline choice of zero net value
($s=-1$), selecting $s=1$ earns the conditional value $m(X)$, whereas the
optimal choice earns $m(X)_+=\max\{m(X),0\}$. Given a sign decision
$s(X)\in\{-1,1\}$ and a nonnegative scenario weight $w(X)$ satisfying
$\E w<\infty$ and $\E[w|m|]<\infty$ ($w=1$ gives the unweighted task), the loss
relative to the better choice is
\begin{equation}
 \ell_s(m)=m_+-\frac{1+s}{2}m
 =\frac{|m|-sm}{2}=(-sm)_+,\qquad
 L_s=\E[w\ell_s(m)],
 \label{eq:decision-loss}
\end{equation}
which is positive precisely where $sm<0$. Throughout this section, $(X,Y)$ may
follow a general probability law, covering continuous laws such as the
power-law model of Corollary~\ref{cor:calibration-boundary} as well as the
finite simulators encoded coherently in Sec.~\ref{sec:projection}. State
functions are measurable, conditional expectations are taken in a finite-valued
version, and $\mathcal B_+$ denotes the class of measurable functions of $X$
taking finite values in $(0,\infty)$.

As a concrete example, let $X$ be the market state at a future exposure date,
$Y$ the subsequent market innovations, and $\Phi(X,Y)$ the discounted cash
flows of a derivative position or netting set from that date onward. Then
$m(X)$ is the conditional value of the position at the exposure date and
\begin{equation}
 J_w=\E\bigl[w(X)\,m(X)_+\bigr]
 \label{eq:task}
\end{equation}
is its weighted expected positive exposure, where $w$ may represent
discounting, default probabilities or portfolio weights. In practice, a
regression or learned approximation $A(X)$ of $m(X)$ supplies the sign rule
$s=2\ind_{\{A>0\}}-1$, with ties assigned to $s=-1$. Provided
$\E[w|\Phi|]<\infty$, conditioning on $X$ gives
$\E[w\ind_{\{A>0\}}\Phi]=\E[w\ind_{\{A>0\}}m]$, so
Eq.~\eqref{eq:decision-loss} decomposes the exposure into
\begin{equation}
 J_w=J_{w,\rm lin}+L_s,\qquad
 J_{w,\rm lin}=\E[w\ind_{\{A>0\}}\Phi].
 \label{eq:decision-price}
\end{equation}
Because $\ind_{\{A>0\}}$ depends only on $X$, the linear term
$J_{w,\rm lin}$ is an ordinary single-layer expectation over $(X,Y)$ and
needs no inner estimate; when $\E[w|A|]<\infty$ it can also be evaluated with
$A$ as a control variate via $\E[wA_+]+\E[w\ind_{\{A>0\}}(\Phi-A)]$. All of the
nonlinearity of the exposure therefore sits in $L_s$, which penalizes only
wrong-sign states by the magnitude $|m(X)|$ of the missed value. Substituting
$\Phi$ for $m$ inside $(-s\,\cdot\,)_+$ overestimates $L_s$ by Jensen's
inequality, while estimating $m(X)$ at each outer state incurs nested
simulation cost that concentrates near $m=0$. We instead bound $L_s$ from above
by a smooth quadratic functional whose expectation is later evaluated without
any inner mean estimate. Combining a certified upper bound on $L_s$ with an
estimate of $J_{w,\rm lin}$ then yields a certified exposure interval
(Sec.~\ref{sec:encoding}).

\begin{theorem}[Quadratic decision certificate]\label{thm:folded}
For the source, decision, and weight above, let $b\in\mathcal B_+$, and define
\begin{equation}
 W_b=\E\frac{w(m-sb)^2}{4b}.
 \label{eq:folded-W}
\end{equation}
The following identity holds, allowing $W_b=+\infty$:
\begin{equation}
 W_b=L_s+\E\frac{w(|m|-b)^2}{4b}.
 \label{eq:folded-slack}
\end{equation}
Consequently $L_s\leq W_b$ and $\inf_{b\in\mathcal B_+}W_b=L_s$. If
$b_h=\max\{|m|,h\}$ with $h>0$, then
\begin{equation}
 0\leq W_{b_h}-L_s\leq\frac h4\E w.
 \label{eq:exact-magnitude}
\end{equation}
If $m$ is nonzero almost surely on $\{w>0\}$, choosing $b=|m|$ on
$\{w>0,m\ne0\}$ and any positive value elsewhere attains equality.
\end{theorem}

\begin{proof}
Since $s^2=1$, expanding the squares gives, almost surely,
\[
 (m-sb)^2=(|m|-b)^2+2b(|m|-sm)
 =(|m|-b)^2+4b\ell_s(m).
\]
Divide by $4b>0$ and multiply by $w$. Both terms on the right are nonnegative,
so taking expectations proves Eq.~\eqref{eq:folded-slack}, even when
$W_b=+\infty$, and hence $L_s\leq W_b$. Moreover, $0\leq L_s\leq\E[w|m|]<\infty$.

For $b_h$, the slack integrand vanishes on $\{|m|\geq h\}$ and equals
$w(h-|m|)^2/(4h)\leq wh/4$ elsewhere. This proves
Eq.~\eqref{eq:exact-magnitude} and shows that $W_{b_h}<\infty$. Since each
$b_h$ is admissible,
\[
 L_s\leq\inf_{b\in\mathcal B_+}W_b\leq W_{b_h}
 \leq L_s+\frac h4\E w.
\]
Letting $h\downarrow0$ proves the infimum statement. For the stated equality
choice, the slack vanishes on $\{w>0,m\ne0\}$ because $b=|m|$, and on $\{w=0\}$
because of the weight. The remaining set $\{w>0,m=0\}$ is null by assumption,
so the slack has zero expectation and $W_b=L_s$.
\end{proof}

Geometrically, for fixed $s\in\{-1,1\}$ and $b>0$, the quadratic envelope
$m\mapsto (m-sb)^2/(4b)$ is tangent to both linear branches of $\ell_s(m)$ at $m=\pm b$, where the slack vanishes, and smooths over the kink at $m=0$ with
height $b/4$. The sign $s$ fixes the decision under audit, whereas $b$ governs
only the calibration slack and, as shown below, the simulation cost. In
practice, a fitted certification predictor $F(X)$ supplies $b=\max\{|F|,h\}$
with floor $h>0$; the decision predictor $A$ and the certification predictor
$F$ may be chosen independently. We suppress the fixed decision, weight and
source in the subscript of $W_b$.

\begin{remark}[Validity does not depend on the predictor]
\label{rem:soundness}
The inequality $L_s\leq W_b$ holds for every $b\in\mathcal B_+$, so no
certification predictor $F$ can produce an invalid upper bound; fit quality
affects only certificate tightness and simulation cost
(Sec.~\ref{sec:boundary}). This decoupling is what model validation
requires: both the decision rule under audit and the surrogate used to
calibrate $b$ may be misspecified without compromising the guarantee.
\end{remark}

When structural bounds or certified approximations rule out wrong-sign errors
on part of the state space, restricting the audit to a computable safe region
$\mathcal D$ containing $\{\ell_s(m)>0\}$ up to a null set tightens the bound
further. Replacing $w$ by $w\ind_{\mathcal D}$ preserves $L_s$, yields a
certificate no larger than $W_b$, and removes slack and sampling weight from
$\mathcal D^c$ while leaving the pricing target $J_w$ and linear term
$J_{w,\rm lin}$ unchanged. For instance, any state with $s(X)=1$ at which
conditional payoffs are known to be nonnegative incurs zero loss and can be
excluded from $\mathcal D$, as occurs in early-exercise problems when future
continuation payoffs are nonnegative and the immediate exercise payoff is zero
(Sec.~\ref{sec:stopping}).

\subsection{Optimal calibration and normalization}
\label{sec:calibration}

The magnitude that minimizes certificate slack need not minimize the cost of
evaluating the certificate. Let $B\in\mathcal B_+$ satisfy $|\Phi|\leq B$
almost surely and $0<\E[wB]<\infty$. Section~\ref{sec:encoding} loads the
shifted source $\Phi-sb$ into a single-qubit rotation amplitude, which must lie
in $[-1,1]$. Since $|\Phi-sb|\leq B+b$, the natural scaling envelope is
$D_b=B+b$. Both the coherent circuit and the classical tester then weight outer
scenarios in proportion to $wD_b^2/(4b)$, so their query cost is governed by
the total normalization
\begin{equation}
 Z_b=\E\frac{w(B+b)^2}{4b},
 \label{eq:calibration-normalization}
\end{equation}
where we again suppress the fixed source, decision, weight and envelope $B$ in
the subscript. Driving the slack in Eq.~\eqref{eq:folded-slack} to zero
pushes $b$ toward $|m|$, whereas small values of $b$ near $m=0$ inflate
Eq.~\eqref{eq:calibration-normalization} like $B^2/(4b)$. Balancing the
certificate integrand against $\lambda>0$ times the normalization integrand at
each outer state leads to the following pointwise calibration rule.

\begin{proposition}[Source-aware magnitude calibration]
\label{prop:source-calibration}
For every $\lambda>0$, the pointwise objective
\[
 \frac{(m-sb)^2+\lambda(B+b)^2}{4b},\qquad b>0,
\]
has the unique minimizer
\begin{equation}
 b_\lambda=\sqrt{\frac{m^2+\lambda B^2}{1+\lambda}},
 \label{eq:calibration-magnitude}
\end{equation}
and minimum
\[
 \frac12\sqrt{(1+\lambda)(m^2+\lambda B^2)}
 -\frac{sm}{2}+\frac{\lambda B}{2}.
\]
Moreover,
\[
 B\sqrt{\frac{\lambda}{1+\lambda}}\leq b_\lambda\leq B,
 \qquad b_\lambda\longrightarrow |m|
 \quad\text{as }\lambda\downarrow0.
\]
\end{proposition}

\begin{proof}
The objective equals
\[
 \frac{m^2+\lambda B^2}{4b}
 +\frac{1+\lambda}{4}b-\frac{sm}{2}+\frac{\lambda B}{2}.
\]
The arithmetic--geometric mean inequality gives the stated minimum, with
equality precisely at Eq.~\eqref{eq:calibration-magnitude}. The bounds and
limit follow from $|m|\leq B$.
\end{proof}

For a prescribed slack budget $\eps_{\mathrm{slack}}>0$, define the minimal
achievable normalization
\begin{equation}
 Z_*(\eps_{\mathrm{slack}})
 =\inf_{\substack{b\in\mathcal B_+\\ W_b-L_s\leq\eps_{\mathrm{slack}}}} Z_b.
 \label{eq:calibration-frontier}
\end{equation}
Thus $Z_*(\eps_{\mathrm{slack}})$ characterizes the exact Pareto frontier
between the excess of the certificate over $L_s$ and the normalization
governing query complexity.

\begin{theorem}[Optimal normalization at fixed slack]
\label{thm:calibration-frontier}
For every $0<\eps_{\mathrm{slack}}<W_B-L_s$, there is a unique $\lambda>0$ such
that
\begin{equation}
 W_{b_\lambda}-L_s=\eps_{\mathrm{slack}},
 \qquad Z_*(\eps_{\mathrm{slack}})=Z_{b_\lambda}.
 \label{eq:calibration-optimum}
\end{equation}
For $\eps_{\mathrm{slack}}\geq W_B-L_s$, the optimum is attained at $b=B$, with
$Z_*(\eps_{\mathrm{slack}})=\E[wB]$. In both cases, the minimizing magnitude is
unique almost surely on $\{w>0\}$.
\end{theorem}

\begin{proof}
The bounds in Proposition~\ref{prop:source-calibration} give
$Z_{b_\lambda}<\infty$ for every $\lambda>0$. On $\{|m|<B\}$, $b_\lambda$
increases strictly from $|m|$ to $B$ as $\lambda$ increases from zero to
infinity. Its pointwise slack $(b_\lambda-|m|)^2/(4b_\lambda)$ also increases
strictly; on $\{|m|=B\}$ it is zero. Since
\[
 0\leq\frac{w(b_\lambda-|m|)^2}{4b_\lambda}\leq\frac{wB}{4},
\]
dominated convergence shows that $W_{b_\lambda}-L_s$ is continuous, with limits
zero and $W_B-L_s$ at the two endpoints. If $W_B>L_s$, it is strictly
increasing because $\{w>0,\ |m|<B\}$ has positive probability. This proves
existence and uniqueness of the stated $\lambda$.

Integrating the pointwise inequality in
Proposition~\ref{prop:source-calibration}, for every feasible $b$ with
$Z_b<\infty$, gives
\[
 \lambda\bigl(Z_b-Z_{b_\lambda}\bigr)
 \geq
 (W_{b_\lambda}-L_s)-(W_b-L_s)
 \geq0.
\]
A magnitude with $Z_b=\infty$ cannot improve on $b_\lambda$. Equality of the
normalizations forces equality of the slacks and in the integrated pointwise
inequality, hence $b=b_\lambda$ almost surely on $\{w>0\}$. Finally,
\[
 \frac{(B+b)^2}{4b}
 =B+\frac{(B-b)^2}{4b}\geq B,
\]
with equality exactly when $b=B$. This magnitude is feasible whenever
$\eps_{\mathrm{slack}}\geq W_B-L_s$, proving the remaining claim and its
uniqueness.
\end{proof}

In Eq.~\eqref{eq:calibration-magnitude}, the multiplier $\lambda>0$
automatically supplies a smooth boundary floor of size
$B\sqrt{\lambda/(1+\lambda)}$, preventing $1/b$ blow-up where $m(X)$ vanishes.
In practice, for outer-computable $B$ and predictor $F$ clipped to $|F|\leq B$,
substituting $F$ for $m$ in Eq.~\eqref{eq:calibration-magnitude} produces
a strictly positive, implementable magnitude that preserves the upper-bound
guarantee of Theorem~\ref{thm:folded}. Theorem~\ref{thm:calibration-frontier}
then provides the exact oracle frontier against which fitted calibrations are
benchmarked in Sec.~\ref{sec:calibration-numeric}.

To quantify how this frontier scales as the slack budget tightens, consider an
unweighted source with constant envelope $B$ whose conditional mean follows a
power-law margin distribution near the decision boundary.

\begin{corollary}[Boundary mass and the optimal normalization]
\label{cor:calibration-boundary}
Let $w=1$ and let $B>0$ be constant. If, for a fixed $\kappa>0$,
\[
 \Prb(|m|\leq Bu)=u^\kappa,\qquad 0\leq u\leq1,
\]
then, as $\eps_{\mathrm{slack}}/B\downarrow0$,
\begin{equation}
 \frac{Z_*(\eps_{\mathrm{slack}})}{B}
 =
 \begin{cases}
 \Theta\!\left((B/\eps_{\mathrm{slack}})^{(1-\kappa)/(1+\kappa)}\right),
     &0<\kappa<1,\\[2pt]
 \Theta\!\left(\log(B/\eps_{\mathrm{slack}})\right),
     &\kappa=1,\\[2pt]
 \Theta(1),&\kappa>1.
 \end{cases}
 \label{eq:optimal-normalization-rates}
\end{equation}
The implied constants depend only on $\kappa$. Without the power-law
assumption, an atom at zero gives
\begin{equation}
 Z_b\geq
 \frac{B^2\Prb(m=0)^2}{16\eps_{\mathrm{slack}}}
 \quad\text{whenever }W_b-L_s\leq\eps_{\mathrm{slack}}.
 \label{eq:atomic-normalization-bound}
\end{equation}
If $m=0$ almost surely, then, for $0<\eps_{\mathrm{slack}}\leq B/4$,
\begin{equation}
 Z_*(\eps_{\mathrm{slack}})
 =\frac{B^2}{16\eps_{\mathrm{slack}}}+\frac B2
  +\eps_{\mathrm{slack}},
 \label{eq:atomic-normalization-optimum}
\end{equation}
attained uniquely by $b=4\eps_{\mathrm{slack}}$ almost surely.
\end{corollary}

Equation~\eqref{eq:optimal-normalization-rates} sets an information-theoretic
lower envelope on normalization that no choice of $b$ can beat, determined
solely by probability mass near $m=0$. When $\kappa>1$, arbitrarily small slack
is achievable at bounded normalization $Z_*(\eps_{\mathrm{slack}})=\Theta(B)$,
and at $\kappa=1$ (corresponding to a bounded density near zero) the minimal
normalization grows only logarithmically. For $0<\kappa<1$, heavier boundary
mass forces $Z_*(\eps_{\mathrm{slack}})$ to grow at the stated algebraic rate,
reaching the extreme scaling $Z_b\propto B^2/\eps_{\mathrm{slack}}$ whenever
$m$ carries a point mass at zero. Safe-region masking and tighter source
bounds shift this frontier downward by modifying $w$ and $B$
(Secs.~\ref{sec:boundary} and~\ref{sec:work}). The proof of
Corollary~\ref{cor:calibration-boundary} is given in
Appendix~\ref{app:calibration-asymptotics}.

\section{Coherent encoding of the certificate}\label{sec:projection}\label{sec:encoding}

The coherent encoding concerns a fixed finite simulator implemented on finite
quantum registers, with $|0\rangle$ denoting the all-zero state of the
registers in question. Throughout, state-vector norms are Euclidean, operator
norms are induced norms, logarithms are natural unless indicated otherwise, and
$\widetilde O$ and $\widetilde\Theta$ suppress logarithmic factors in the
accuracy and confidence parameters. On the simulator support let
\[
 p_x=\Prb(X=x),\qquad
 q_{y|x}=\Prb(Y=y\mid X=x).
\]
Coherent simulator access supplies the unitaries
\begin{equation}
 U_X|0\rangle=\sum_x\sqrt{p_x}|x\rangle,\qquad
 U_{Y|X}|x,0\rangle
 =|x\rangle\sum_y\sqrt{q_{y|x}}|y\rangle,
 \label{eq:simulator-access}
\end{equation}
where the conditional label $y$ includes simulation seeds and retained
workspace. Given a reversibly evaluable real source $a(x,y)\in[-1,1]$, a
controlled rotation $R_a$ acts on an auxiliary flag qubit according to
\[
 |x,y\rangle|0\rangle_{\mathrm{flag}}
 \longmapsto
 |x,y\rangle\left(
 \sqrt{1-a(x,y)^2}\,|0\rangle_{\mathrm{flag}}
 +a(x,y)\,|1\rangle_{\mathrm{flag}}\right),
\]
retaining the sign of $a$ in the flag-one amplitude so that positive and
negative path deviations can interfere under uncomputation (cf.\ signed-domain
effects in nonlinear amplitude embedding~\cite{kang2026}). After $R_a$, the
source-value arithmetic and the conditional preparation are reversed through
$U_{Y|X}^{\dagger}$ while the flag is kept. Finite-precision arithmetic and
rotation errors are accounted for in Appendix~\ref{app:finite}.

To encode the quadratic certificate, define the shifted source
\begin{equation}
 \chi_b(x,y)=\Phi(x,y)-s(x)b(x),\qquad
 \E[\chi_b\mid X=x]=m(x)-s(x)b(x).
 \label{eq:shifted-source}
\end{equation}
Let $D_b(x)\in(0,\infty)$ be computable from $x$ and satisfy
$|\chi_b(x,y)|\leq D_b(x)$ on the simulator support. The outer weight, circuit
normalizer and reweighted outer law are
\begin{equation}
 G_b(x)=\frac{w(x)D_b(x)^2}{4b(x)},\qquad
 Z_b=\E[G_b(X)],
 \label{eq:quantum-normalization}
\end{equation}
\begin{equation}
 \widetilde p_b(x)=\frac{p_xG_b(x)}{Z_b}.
 \label{eq:weighted-preparation}
\end{equation}
For $D_b=B+b$, Eq.~\eqref{eq:quantum-normalization} reduces to
Eq.~\eqref{eq:calibration-normalization}. Since
$|m-sb|\leq\E[|\chi_b|\mid X]\leq D_b$, one has $0\leq W_b\leq Z_b$. If
$Z_b=0$, then $W_b=0$; henceforth we assume $0<Z_b<\infty$.

In the baseline common-access setting of this section, the normalizer $Z_b$ is
known and a unitary $U_{\widetilde p_b}|0\rangle=\sum_x\sqrt{\widetilde
p_b(x)}\,|x\rangle$ preparing the reweighted outer law is supplied directly,
together with the conditional simulator $U_{Y|X}$ of
Eq.~\eqref{eq:simulator-access}, reversible evaluation of the normalized
shifted source $a=\chi_b/D_b$ driving $R_a$, and the inverses and controlled
versions of these operations. Each call to a supplied operation counts as one
query, whose unit cost encompasses reversible arithmetic, reflections, inverses
and controls; as in quantum Monte Carlo generally~\cite{montanaro,kothari}, the
cost of running a reversible simulator enters through this unit charge. The
classical counterpart draws outer states from the same reweighted law
$\widetilde p_b$ and generates fresh conditional samples from $q_{\cdot|x}$ at
any chosen state, using the same source functions and unit costs. This
common-access model isolates the core estimation speedup;
Sec.~\ref{sec:heralded} (and Appendix~\ref{app:hetero} under heterogeneous
costs) removes prior knowledge of $Z_b$ and $U_{\widetilde p_b}$ by combining
the original preparation $U_X$ with reversible evaluation of $G_b$, showing
that the quantum separation survives when normalization is learned from
scratch.

For a general unitary preparation $\mathcal U$, write
$|\psi\rangle=\mathcal U|0\rangle$. Let $\Pi$ be the orthogonal projector onto
a designated success subspace with reflection $S_\Pi=I-2\Pi$, and define the
success amplitude
\begin{equation}
 \alpha=\|\Pi|\psi\rangle\|=\sin\theta,\qquad
 0\leq\theta\leq\pi/2.
 \label{eq:success-amplitude}
\end{equation}
With the initial-state reflection $S_0=I-2|0\rangle\langle0|$, the associated
Grover iterate is $\mathcal G=-\mathcal U S_0\mathcal U^{\dagger}S_\Pi$.

\begin{lemma}[Amplitude estimation]\label{lem:amplitude}
Given $\mathcal U$, $\mathcal U^{\dagger}$, $S_0$, $S_\Pi$, and their
controlled versions, for $0<\xi<1$ and $0<\beta<1/2$, one can return
$\widehat\alpha\in[0,1]$ such that $|\widehat\alpha-\alpha|\leq\xi$ with
probability at least $1-\beta$, using $O(\xi^{-1}\log(1/\beta))$ calls to these
operations. The implied constant is independent of the register dimensions,
$\alpha$, $\xi$, and $\beta$.
\end{lemma}

The canonical phase-estimation proof, including endpoint cases and median
confidence amplification, is given in Appendix~\ref{app:algorithmic}.

\begin{theorem}[Conditional projection of the decision certificate]\label{thm:projection}
A unitary circuit $\mathcal U$ built from the common-access operations above
has success probability
\[
 p_{\mathrm{cert}}=\frac{W_b}{Z_b}.
\]
For $0<\eta<\sqrt{Z_b}$ and $0<\beta<1/2$, amplitude estimation returns
$\widehat\alpha\in[0,1]$ satisfying
\[
 \left|\sqrt{Z_b}\widehat\alpha-\sqrt{W_b}\right|\leq\eta
\]
with probability at least $1-\beta$, using
\begin{equation}
 O\!\left(\frac{\sqrt{Z_b}}{\eta}\log(1/\beta)\right)
 \label{eq:normcost}
\end{equation}
calls to the complete preparation, its inverse, and the associated reflections,
including controlled versions.
\end{theorem}

\begin{proof}
Write $a=\chi_b/D_b\in[-1,1]$. Prepare the reweighted outer law in
Eq.~\eqref{eq:weighted-preparation} via $U_{\widetilde p_b}$, apply
$U_{Y|X}$, and rotate the flag qubit via $R_a$ with signed amplitude $a$.
Before the conditional preparation is reversed, the joint state is
\[
 \sum_x\sqrt{\widetilde p_b(x)}\,|x\rangle
 \sum_y\sqrt{q_{y|x}}\,|y\rangle
 \Bigl(\sqrt{1-a(x,y)^2}\,|0\rangle_{\mathrm{flag}}
       +a(x,y)\,|1\rangle_{\mathrm{flag}}\Bigr).
\]
Reverse the source-value arithmetic and apply $U_{Y|X}^{\dagger}$, leaving the
flag unchanged. Declare success on the subspace projected by
$\Pi=I\otimes|0\rangle\langle0|_Y\otimes|1\rangle\langle1|_{\mathrm{flag}}$,
where $|0\rangle_Y$ includes all seed and workspace registers. By
Eq.~\eqref{eq:simulator-access},
\[
 \langle x,0|U_{Y|X}^{\dagger}|x,y\rangle=\sqrt{q_{y|x}},
\]
so the complete preparation $\mathcal U$ produces
\[
 \mathcal U|0\rangle
 =|\psi_{\mathrm{succ}}\rangle|0\rangle_Y|1\rangle_{\mathrm{flag}}
  +|\perp\rangle,
 \qquad
 \Pi|\perp\rangle=0.
\]
Here $|\perp\rangle$ collects the flag-zero branch together with every flag-one
component that $U_{Y|X}^{\dagger}$ maps outside $|0\rangle_Y$. The unnormalized
outer state on the successful branch is
\begin{equation}
 \begin{aligned}
 |\psi_{\mathrm{succ}}\rangle
 &=\sum_x\sqrt{\widetilde p_b(x)}
   \left(\sum_y q_{y|x}\frac{\chi_b(x,y)}{D_b(x)}\right)|x\rangle\\
 &=\frac1{\sqrt{Z_b}}\sum_x\sqrt{\frac{p_xw(x)}{4b(x)}}
   \bigl(m(x)-s(x)b(x)\bigr)|x\rangle,
 \end{aligned}
 \label{eq:conditional-projection}
\end{equation}
where the second line uses Eq.~\eqref{eq:shifted-source} and the
definitions of $\widetilde p_b$ and $G_b$ in
Eqs.~\eqref{eq:quantum-normalization}
and~\eqref{eq:weighted-preparation}. Orthogonality of the outer basis states
yields
\[
 p_{\mathrm{cert}}
 =\|\Pi\mathcal U|0\rangle\|^2
 =\frac1{Z_b}\sum_x
   \frac{p_xw(x)(m(x)-s(x)b(x))^2}{4b(x)}
 =\frac{W_b}{Z_b}.
\]
The reflection $S_\Pi$ is a phase flip conditioned on $|0\rangle_Y$ and
$|1\rangle_{\mathrm{flag}}$. Applying Lemma~\ref{lem:amplitude} with amplitude
tolerance $\xi=\eta/\sqrt{Z_b}$ gives
\[
 \left|\sqrt{Z_b}\widehat\alpha-\sqrt{W_b}\right|
 =\sqrt{Z_b}\left|\widehat\alpha-\sqrt{W_b/Z_b}\right|
 \leq\eta
\]
with probability at least $1-\beta$, using the stated number of calls.
\end{proof}

Projecting onto the uncomputed conditional register $|0\rangle_Y$ is the key
mechanistic step: it makes each outer state's successful amplitude proportional
to the conditional mean $m(x)-s(x)b(x)$, so Born's rule produces its square.
Measuring the flag qubit without projecting onto $|0\rangle_Y$ would instead
replace $(m-sb)^2$ by the conditional second moment
$\E[\chi_b^2\mid X]=(m-sb)^2+\Var(\Phi\mid X)$; although still an upper bound
on $L_s$, this retains an extra term $\E[w\Var(\Phi\mid X)/(4b)]$ over
Eq.~\eqref{eq:folded-slack} that need not vanish at $b=|m|$ and diverges
as $b\downarrow |m|$ if $\Prb(m=0,\,w\Var(\Phi\mid X)>0)>0$.

This interference mechanism also distinguishes conditional projection from
nested quantum estimators~\cite{nonlinear,sun}. In those algorithms, an inner
quantum mean estimator~\cite{kothari} approximates $m(x)$ to a prescribed inner
accuracy, the outer nonlinearity is applied to that estimate, and multilevel
coupling links successively finer inner accuracies tied to the target
tolerance, so outer scenarios pay for an inner estimation layer. Here the
conditional average is formed coherently without computing any point estimate
of $m(x)$. Viewed as an operator circuit, the prepare--rotate--uncompute
sequence is a block-encoding~\cite{gilyen} of the diagonal operator
$\sum_x[(m(x)-s(x)b(x))/D_b(x)]\,|x\rangle\langle x|$, and the success
probability is the squared norm of this operator acting on the reweighted outer
state. Projection therefore extracts squared conditional means directly,
whereas approximating the nonsmooth kink $(-s\,\cdot\,)_+$ via quantum singular
value or eigenvalue transformation would require polynomial approximations
whose degree grows as resolution near $m=0$ is refined. The quadratic identity
in Eq.~\eqref{eq:folded-slack} bypasses polynomial smoothing altogether,
trading the kink for a calibration slack that affects tightness and query cost
but never validity.

Equally important for phase resolution, $W_b/Z_b$ is encoded directly as a
small probability near zero rather than shifted to a conventional mean near
$1/2$. As formalized in Sec.~\ref{sec:query-task}, certifying tolerance
$\eps$ requires resolving probabilities of scale $\eps/Z_b$, which are
separated by $\Theta(\sqrt{\eps/Z_b})$ in amplitude near zero. Lemma~\ref{lem:amplitude} then gives the $\sqrt{Z_b/\eps}$ query scale, whereas a mean encoding near $1/2$ separates the corresponding eigenphases only by
$\Theta(\eps/Z_b)$ (Sec.~\ref{sec:encoding-benchmark}).

Theorem~\ref{thm:projection} immediately supplies a one-sided acceptance rule
for any decision-loss budget $\eps>0$ and target failure probability
$\beta\in(0,1/2)$. If $Z_b\leq\eps$, return $\bar W=Z_b$ and accept without
simulation. Otherwise fix $0<c'<1/2$, obtain $\widehat\alpha$ from
Theorem~\ref{thm:projection} with $\eta=c'\sqrt\eps<\sqrt{Z_b}$, return the
upper certificate
\[
 \bar W=\left(\sqrt{Z_b}\widehat\alpha+\eta\right)^2,
\]
and accept when $\bar W\leq\eps$. On the confidence event of
Theorem~\ref{thm:projection},
\[
 L_s\leq W_b\leq\bar W,\qquad
 \sqrt{\bar W}\leq\sqrt{W_b}+2c'\sqrt\eps,
\]
so acceptance occurs with probability at least $1-\beta$ whenever
$W_b\leq(1-2c')^2\eps$. The total number of oracle calls is
\begin{equation}
 O\!\left(
 \left[1+\frac{1}{c'}\sqrt{Z_b/\eps}\right]
 \log(1/\beta)
 \right).
 \label{eq:certificate-test}
\end{equation}
Unless stated otherwise we set $c'=1/4$, ensuring acceptance whenever
$W_b\leq\eps/4$. Any tolerance strictly above $W_b$ is reachable by adjusting
$c'$: setting $\eps=W_b/(1-2c')^2$ achieves high-probability acceptance with
call count scaling proportionally to $1/c'$.

Finally, combining decision certification with linear valuation yields a
rigorous asymmetric confidence interval for the target exposure or value $J_w$.
If $\widehat J_{w,\rm lin}$ estimates $J_{w,\rm lin}$ within additive
error $\eps_{\mathrm{lin}}$, then on the joint confidence event
Eq.~\eqref{eq:decision-price} gives
\begin{equation}
 J_w\in
 [\widehat J_{w,\rm lin}-\eps_{\mathrm{lin}},
  \widehat J_{w,\rm lin}+\eps_{\mathrm{lin}}+\bar W],
 \label{eq:interval}
\end{equation}
with overall failure probability bounded by the sum of the linear-estimation
and certification failure budgets.

\section{Query complexity and its dependence on decision ambiguity}
\label{sec:advantage}

Section~\ref{sec:projection} showed that coherent conditional projection
evaluates the quadratic certificate using $O(\sqrt{Z_b/\eps})$ simulator calls
at constant confidence. We now establish that this query rate is minimax
optimal, prove that any classical tester is quadratically more expensive, and
show how probability mass near the decision boundary governs the normalizer $Z_b$. We then remove prior knowledge of $Z_b$ and convert oracle query counts into end-to-end pricing work.

\subsection{The certification promise problem}
\label{sec:query-task}

We begin in the common-access setting of Sec.~\ref{sec:projection}, with
fixed $s,b,w$, a valid source bound $D_b$ and known normalizer $Z_b>0$. The
classical model draws independent outer states from $\widetilde p_b$ and, at
any sampled state $x$, requests fresh conditional draws from $q_{\cdot|x}$
together with source evaluations; each outer draw and each conditional sample
with source evaluation costs one query. The quantum model has the corresponding
coherent preparations, reversible evaluations, and their controlled versions
and inverses as in Theorem~\ref{thm:projection}. Each invocation is charged as
one query, so a complete certificate circuit $\mathcal U$ uses a constant
number of queries.

For $0<\eps\leq Z_b/4$, consider the promise problem of distinguishing
\begin{equation}
 W_b\leq\eps/4
 \quad\hbox{or}\quad
 W_b\geq2\eps.
 \label{eq:promise}
\end{equation}
A valid tester must answer correctly with probability at least $2/3$ on both
branches of Eq.~\eqref{eq:promise}. At this confidence level, acceptance
rules out $W_b\geq2\eps$ and therefore certifies $L_s\leq W_b<2\eps$, matching
the operational requirement of model validation in which an accepted rule is
released and an uncertified rule is held back for refinement. Any two-sided
estimator of $L_s$ with additive accuracy $\eps/2$ implements the same release
criterion by accepting estimates below $3\eps/2$: on its confidence event,
acceptance certifies $L_s\leq2\eps$ while every rule with $L_s\leq\eps/4$
passes. Two-sided nested estimators, with query cost $\widetilde O(\eps^{-2})$ classically~\cite{gordyjuneja,gilesgoda} and $\widetilde O(\eps^{-1})$ quantumly~\cite{nonlinear,sun}, therefore solve the same validation task and provide a common baseline for the bounds below.

\begin{theorem}[Quantum query complexity]
\label{thm:query-optimal}
For $Z_b>0$ and $0<\eps\leq Z_b/4$, the promise problem in
Eq.~\eqref{eq:promise} has worst-case quantum query complexity
$\Theta(\sqrt{Z_b/\eps})$ over finite sources. The lower bound already holds on
a finite source family with no inner randomness and $W_b=L_s$, on which the
classical randomized query complexity is $\Theta(Z_b/\eps)$.
\end{theorem}

The upper bound follows directly from Theorem~\ref{thm:projection}, while the
lower bound embeds unstructured search~\cite{bennett} into a deterministic
payoff family sharing common $s,b,w,D_b$, a common normalizer $Z_b$ and an
oracle-independent outer preparation (Appendix~\ref{app:query-proof}). Because
conditional variance and calibration slack both vanish on this family
($W_b=L_s$), the $\Omega(\sqrt{Z_b/\eps})$ quantum bound and its quadratic
separation from $\Omega(Z_b/\eps)$ classical queries belong to one-sided loss
certification itself.

To construct a matching classical upper bound across general noisy inner
sources, write
\begin{equation}
 \begin{aligned}
 a(x,y)
   &=\frac{\chi_b(x,y)}{D_b(x)}\in[-1,1],
 &\qquad
 \mu(x)
   &=\E[a\mid X=x],\\
 p_{\mathrm{cert}}
   &=\E_{\widetilde p_b}\bigl[\mu(X)^2\bigr]=\frac{W_b}{Z_b},
 &\qquad
 \delta
   &=\frac{\eps}{Z_b},
 \end{aligned}
 \label{eq:normalized-testing}
\end{equation}
where $\mu(x)=(m(x)-s(x)b(x))/D_b(x)$ is the conditional mean of the normalized
shifted source. Under noisy conditional payoffs, $p_{\mathrm{cert}}\geq\delta$
can arise either from rare outer states with large $|\mu(X)|$ or from
widespread outer states with $|\mu(X)|$ of order $\sqrt\delta$, so a naive
single-scale inner allocation across $O(\delta^{-1})$ outer draws would cost
$O(\delta^{-2})$ samples. Stratifying the test across dyadic thresholds avoids
this quadratic penalty.

\begin{theorem}[Multiscale classical certification]
\label{thm:classical}
Under classical sampling access, for every $0<\delta\leq1/4$ there is a
classical tester that distinguishes $p_{\mathrm{cert}}\leq\delta/4$ from
$p_{\mathrm{cert}}\geq\delta$ with error at most $1/3$, using $O(\delta^{-1})$
outer draws and $O(\delta^{-1}\log^2(1/\delta))$ conditional samples. The
sample counts are fixed in advance, and the bounds are uniform over all outer
laws and conditional sources $a\in[-1,1]$.
\end{theorem}

The proof is given in Appendix~\ref{app:classical-proof}. At each dyadic
threshold $\theta$, the tester draws $O(\theta^2/\delta)$ outer states and
takes $O(\theta^{-2}\log(1/\delta))$ conditional samples per state. Each of the
$O(\log(1/\delta))$ geometric levels therefore uses
$O(\delta^{-1}\log(1/\delta))$ conditional samples while the total number of
outer draws sums to $O(\delta^{-1})$, jointly detecting rare large deviations
and widespread small deviations. Independent repetition with majority vote
reduces the error probability on either branch to $\beta\in(0,1/2)$ at a
multiplicative cost $O(\log(1/\beta))$. Setting $\delta=\eps/Z_b$ solves
Eq.~\eqref{eq:promise}, since the rejection guarantee already holds
whenever $W_b\geq\eps$ and hence whenever $W_b\geq2\eps$.

Combining Theorems~\ref{thm:query-optimal} and~\ref{thm:classical} yields the
minimax comparison
\begin{equation}
 Q^*(R)=\Theta(\sqrt R),
 \qquad
 cR\leq C^*(R)\leq CR\log^2R,
 \qquad R=Z_b/\eps\to\infty,
 \label{eq:matched-complexity}
\end{equation}
where $Q^*(R)$ and $C^*(R)$ denote the minimum worst-case numbers of coherent
and classical queries needed to solve Eq.~\eqref{eq:promise} with error at
most $1/3$ over finite sources satisfying $Z_b/\eps=R$, for absolute constants
$c,C>0$ (allowing the state support to grow with $R$). Coherent projection thus
reduces the minimax query complexity from linear to square-root in the
normalized precision $R=Z_b/\eps$. How $R$ itself scales with $\eps$ depends on
the financial structure of the decision boundary, which we analyze next in
Sec.~\ref{sec:boundary} before removing prior knowledge of $Z_b$ in
Sec.~\ref{sec:heralded} and accounting for end-to-end pricing work in
Sec.~\ref{sec:work}.

\subsection{Normalization and mass near zero}
\label{sec:noise}\label{sec:boundary}

Throughout this subsection, let $w=1$ and $|\Phi|\leq B$, where $B>0$. Outer
expectations and probabilities in the normalization bounds are taken under the
original law of $X$. The certificate promise contains noisy mean estimation, which fixes the worst
case: a single outer state with a two-point payoff already has
$R=Z_b/\eps=\Theta((B/\eps)^2)$.

\begin{theorem}[A tight noisy-payoff comparison]\label{thm:noisy}
Fix $B>0$ and $0<\eps\leq B/8$. Let $X$ have one state, $w=1$, $s=-1$,
$b=\eps$, and let $\Phi\in\{-B,B\}$ have unknown mean $m\in\{-\eps,2\eps\}$.
Classical access returns independent payoffs. Quantum access supplies the
unknown real rotation $U_m$, its controlled version and inverse, where
\[
 U_m|0\rangle=\sqrt{1-p_m}\,|0\rangle+\sqrt{p_m}\,|1\rangle,
 \qquad p_m=(1+m/B)/2.
\]
The rotation angle is not supplied as classical data. Distinguishing the two
means with error at most $1/3$ has tight complexities, as $\eps/B\downarrow0$,
\begin{equation}
 Q_{\rm noise}=\Theta(B/\eps),\qquad
 C_{\rm noise}=\Theta(B^2/\eps^2).
 \label{eq:noisy-complexity}
\end{equation}
This is also an exposure-loss and certificate promise: $L_s=m_+$ is
respectively $0$ and $2\eps$, while
\begin{equation}
 W_b\in\{0,9\eps/4\},\qquad
 Z_b=\frac{(B+\eps)^2}{4\eps}
 \label{eq:noisy-normalization}
\end{equation}
using the common bound $D_b=B+\eps$.
\end{theorem}

These are the optimal rates of noisy mean estimation~\cite{kothari,nayak}, and
Theorem~\ref{thm:projection} attains the quantum rate directly
(Appendix~\ref{app:noise-proof}). The worst case $R=\Theta((B/\eps)^2)$ is
therefore intrinsic to the task. What improves on it is the structure of the
decision boundary.

For a general outer law, the normalization depends on the lower tail of the
magnitude used to construct $b$. Let $F=F(X)$ be a fixed measurable predictor
with $|F|\leq B$, and let $s$ be any $X$-measurable sign. For $0<h\leq B$, set
\[
 b=\max\{|F|,h\},
 \qquad
 D_b=B+b.
\]

\begin{proposition}[Boundary mass controls normalization]
\label{prop:boundary}
The inverse moment $I_h:=\E[B/b]$ satisfies
\begin{equation}
 \begin{aligned}
 I_h
 &=1+\int_{h/B}^{1}
      \frac{\Prb(|F|\leq Bt)}{t^2}\,dt,\\
 Z_b
 &=\frac B4 I_h+\frac B2+\frac14\E b.
 \end{aligned}
 \label{eq:inverse-moment}
\end{equation}
If, for constants $C\geq1$ and $\kappa\geq0$,
\begin{equation}
 \Prb(|F|\leq Bt)\leq Ct^\kappa,
 \qquad h/B\leq t\leq1,
 \label{eq:boundary-mass}
\end{equation}
then
\begin{equation}
 Z_b
 \leq
 B\left(
  1+\frac C4\int_{h/B}^{1}t^{\kappa-2}\,dt
 \right).
 \label{eq:boundary-Z}
\end{equation}
If $|F-m|\leq h$ almost surely, then
\begin{equation}
 0\leq W_b-L_s
 \leq\frac{h^2}{4B}I_h.
 \label{eq:boundary-slack}
\end{equation}
\end{proposition}

\begin{proof}
The pointwise identity
\[
 \frac{B}{\max\{|F|,h\}}
 =
 1+\int_{h/B}^{1}
       \frac{\ind_{\{|F|\leq Bt\}}}{t^2}\,dt
\]
and Tonelli's theorem give the first identity in
Eq.~\eqref{eq:inverse-moment}. Since $w=1$ and $D_b=B+b$,
\[
 Z_b
 =
 \E\frac{(B+b)^2}{4b}
 =
 \frac{B^2}{4}\E\frac1b+\frac B2+\frac14\E b,
\]
which gives the second identity. Substituting
condition~\eqref{eq:boundary-mass} into Eq.~\eqref{eq:inverse-moment} and
using $b\leq B$ proves Eq.~\eqref{eq:boundary-Z}.

Suppose now that $|F-m|\leq h$ almost surely. On $\{|F|\geq h\}$, the reverse
triangle inequality gives $\bigl||m|-b\bigr|\leq|m-F|\leq h$. On $\{|F|<h\}$,
one has $b=h$ and $0\leq|m|\leq|F|+h<2h$, so the same bound holds. The
certificate identity in Eq.~\eqref{eq:folded-slack} therefore yields
\[
 W_b-L_s
 =
 \E\frac{(|m|-b)^2}{4b}
 \leq
 \frac{h^2}{4}\E\frac1b
 =
 \frac{h^2}{4B}I_h.
\]
\end{proof}

Condition~\eqref{eq:boundary-mass} applies on $[h/B,1]$, includes the endpoint
mass $\Prb(|F|\leq h)$, and permits atomic distributions that satisfy the same
bound; a density of $F/B$ bounded near zero gives $\kappa=1$, and for a finite
source the condition refers to its actual atomic law. Since $I_h\geq1$ and
$b\leq B$, Eq.~\eqref{eq:inverse-moment} also gives
$\frac B4 I_h\leq Z_b\leq B I_h$, and under condition~\eqref{eq:boundary-mass},
with $C,\kappa$ fixed, as $h/B\downarrow0$,
\[
 I_h=
 \begin{cases}
 O\!\left((h/B)^{\kappa-1}\right),
   &0\leq\kappa<1,\\
 O\!\left(\log(eB/h)\right),
   &\kappa=1,\\
 O(1),
   &\kappa>1.
 \end{cases}
\]
Theorems~\ref{thm:query-optimal} and~\ref{thm:classical} therefore give, for
$0<\eps\leq Z_b/4$, constant-confidence query bounds
$Q=O(\sqrt{BI_h/\eps})$ and $C_{\rm test}=\widetilde O(BI_h/\eps)$. The
boundary-mass condition refers to the original outer law, while the testers
sample or coherently prepare $\widetilde p_b$.

The predictor condition can also be inherited from the true conditional value.
Suppose $|F-m|\leq h$ almost surely and, for $C_0\geq1$,
\[
 \Prb(|m|\leq Bu)\leq C_0u^\kappa,
 \qquad h/B\leq u\leq1.
\]
For $h/B\leq t\leq1$,
\begin{equation}
 \Prb(|F|\leq Bt)
 \leq
 \Prb\bigl(|m|\leq B(t+h/B)\bigr)
 \leq
 2^\kappa C_0t^\kappa.
 \label{eq:true-boundary-transfer}
\end{equation}
When $t+h/B\leq1$, the second inequality follows from the assumed bound and
$t+h/B\leq2t$; otherwise $2t>1$ and $2^\kappa C_0t^\kappa\geq1$. Under a
uniform fit bound, the query cost is therefore governed by the boundary $m=0$
of the true conditional value (where the continuation value equals the
immediate exercise reward in optimal stopping; Sec.~\ref{sec:stopping}),
whichever predictor is used. The same fit bound transfers the boundary-mass
condition and controls the slack in Eq.~\eqref{eq:boundary-slack}, while
$F$ can be calibrated independently of the supplied decision $s$. Related
near-boundary conditions appear in classification~\cite{audibert},
regression-based Bermudan pricing~\cite{belomestny}, and nested simulation of
risk and decision values~\cite{giles,gilesgoda}.

The safe-region reduction of Sec.~\ref{sec:decision} yields loss-dependent
rates when a certified fit identifies states on which the supplied decision is
correct. In the setting of Proposition~\ref{prop:boundary}, assume
$0<h\leq B/2$ and $|F-m|\leq h$ almost surely, and define
\begin{equation}
 \begin{aligned}
 \mathcal D&=\{sF\leq h\},\\
 W_{b,\mathcal D}
 &=\E\frac{\ind_{\mathcal D}(m-sb)^2}{4b},
 &\qquad
 Z_{b,\mathcal D}
 &=\E\frac{\ind_{\mathcal D}(B+b)^2}{4b}.
 \end{aligned}
 \label{eq:masked-boundary-certificate}
\end{equation}
On $\mathcal D^c=\{sF>h\}$, the fit bound gives $sm\geq sF-h>0$ and hence
$\ell_s(m)=0$, so the mask leaves the decision and its unweighted loss $L_s$
unchanged while restricting the certificate weight to $\mathcal D$.

\begin{proposition}[Loss-dependent normalization after safe masking]
\label{prop:masked-boundary}
The masked certificate satisfies $W_{b,\mathcal D}\leq W_b$ and
\begin{equation}
 0\leq W_{b,\mathcal D}-L_s
 \leq \frac{h^2}{B^2}Z_{b,\mathcal D}.
 \label{eq:masked-boundary-slack}
\end{equation}
Under condition~\eqref{eq:boundary-mass},
\begin{equation}
 Z_{b,\mathcal D}
 \leq
 2^\kappa C B(h/B)^{\kappa-1}
 +\frac{B^2}{2h^2}L_s.
 \label{eq:masked-boundary-normalization}
\end{equation}
\end{proposition}

The proof is given in Appendix~\ref{app:masked-boundary}: states with
$|F|\leq2h$ contribute at most the first term in
Eq.~\eqref{eq:masked-boundary-normalization}, whereas retained wrong-sign
states with $|F|>2h$ incur pointwise loss exceeding $|F|/2$ and are bounded
proportionally to $L_s$. Combining these normalization bounds with
Theorems~\ref{thm:query-optimal} and~\ref{thm:classical} gives the query cost
of certification under a margin condition.

\begin{theorem}[Margin-dependent certification cost]
\label{thm:margin-rates}
Assume condition~\eqref{eq:boundary-mass} with fixed $C\geq1$ and $\kappa\geq0$,
and let $\eps/B=\Theta((h/B)^{\kappa+1})$ as $h/B\downarrow0$, with the
comparison constants fixed. In the common-access model, testing
$W\leq\eps/4$ against $W\geq2\eps$ with error at most $1/3$ uses
\begin{equation}
 Q=O\!\left((B/\eps)^{1/(\kappa+1)}\right),
 \qquad
 C_{\rm test}
 =\widetilde O\!\left((B/\eps)^{2/(\kappa+1)}\right)
 \label{eq:boundary-rates}
\end{equation}
coherent and classical queries, respectively, in each of the following cases:
\begin{enumerate}[label=(\roman*)]
\item $W=W_b$ and $0\leq\kappa<1$;
\item $W=W_{b,\mathcal D}$ for every $\kappa\geq0$, with $0<h\leq B/2$,
$|F-m|\leq h$ almost surely, and $C,\kappa$ known.
\end{enumerate}
In case~(i), if moreover $|F-m|\leq h$ almost surely, then
$W_b-L_s=O(\eps)$. For $W=W_b$ and $\kappa=1$, the same relation between
$h$ and $\eps$ gives $Q=\widetilde O(\sqrt{B/\eps})$ and
$C_{\rm test}=\widetilde O(B/\eps)$, with $W_b-L_s=O(\eps\log(B/\eps))$
under the same fit condition. In both cases the exponents in
Eq.~\eqref{eq:boundary-rates} cannot be improved
(Proposition~\ref{prop:boundary-hard}); for $W=W_b$ at $\kappa=1$ the bounds
are tight up to logarithmic factors.
\end{theorem}

\begin{proof}
For case~(i), Proposition~\ref{prop:boundary} bounds the normalizer by
$Z_b\leq BI_h$, where $I_h=O((h/B)^{\kappa-1})$. Hence
$Z_b/\eps=O((B/h)^2)=O((B/\eps)^{2/(\kappa+1)})$; moreover
$Z_b\geq B/4\geq4\eps$ once $\eps\leq B/16$.
Theorems~\ref{thm:query-optimal} and~\ref{thm:classical} give
Eq.~\eqref{eq:boundary-rates}, and Eq.~\eqref{eq:boundary-slack}
gives $W_b-L_s\leq h^2I_h/(4B)=O(\eps)$. At $\kappa=1$ the same steps with
$I_h=O(\log(eB/h))$ give the stated bounds. Case~(ii) is proved in
Appendix~\ref{app:masked-boundary}: the tester first rejects every input whose
masked normalizer exceeds what Eq.~\eqref{eq:masked-boundary-normalization}
allows when $W_{b,\mathcal D}\leq\eps/4$, and then applies the common-access
testers to the masked certificate.
\end{proof}

These bounds are uniform over source and predictor families satisfying
condition~\eqref{eq:boundary-mass} with fixed $C,\kappa$. In case~(i) they use
only the outer law of the predictor itself, which outer draws reveal without
any conditional simulation, so neither the cost nor the validity of the test
depends on how well $F$ fits $m$. Fit quality enters through the slack alone,
that is, through which decisions are accepted, and a uniform fit keeps that
slack at the order of the tolerance being certified. Without masking, safe
states away from the boundary keep $Z_b\geq B/4$, so the unmasked quantum rate
saturates at $\widetilde O(\sqrt{B/\eps})$ for $\kappa\geq1$. Masking removes
those states and extends Eq.~\eqref{eq:boundary-rates} to $\kappa>1$,
where the quantum and classical costs fall below $\sqrt{B/\eps}$ and $B/\eps$.
Since the masked normalizer contains the term $B^2L_s/(2h^2)$, a decision that
is already nearly correct is cheaper to certify: the cost tracks the loss being
certified, not only the precision.

The exponents are attained by an explicit two-label family.

\begin{proposition}[An explicit boundary-mass separation]
\label{prop:boundary-hard}
Fix $B>0$ and $\kappa\geq0$. For every $0<h\leq B/4$, there is a two-input
source family with two known outer labels, a common predictor and decision, and
direct tilted preparation independent of the unknown input, such that
condition~\eqref{eq:boundary-mass} holds with $C=1$, $|F-m|\leq h$, and
$\eps=\frac B4(h/B)^{\kappa+1}$. The masked certificate satisfies
$W_{b,\mathcal D}\in\{\eps/4,4\eps\}$ and $Z_{b,\mathcal D}/\eps=(B+h)^2/h^2$;
if $\kappa\leq1$, the unmasked certificate also satisfies
$W_b\in\{\eps/4,4\eps\}$ and $Z_b/\eps=\Theta((B/h)^2)$. At constant
confidence, distinguishing the inputs has complexities
\begin{equation}
 Q=\Theta((B/\eps)^{1/(\kappa+1)}),\qquad
 C_{\rm test}=\Theta((B/\eps)^{2/(\kappa+1)}),
 \label{eq:boundary-tight}
\end{equation}
as $h/B\downarrow0$ at fixed $B,\kappa$. Access uses the sampling and
unknown-rotation oracles of Theorem~\ref{thm:noisy}, controlled by the selected
label.
\end{proposition}

At $\kappa=0$ all mass is uncertain. At $\kappa=1$, a shrinking uncertain set
gives $\Theta(\sqrt{B/\eps})$ versus $\Theta(B/\eps)$ on this family. The
construction and its lower bounds are given in
Appendix~\ref{app:boundary-proof}; the same family supplies the boundary
benchmarks of Sec.~\ref{sec:numerics}.

\subsection{Unknown normalization}\label{sec:heralded}

Prior knowledge of the normalizer $Z_b$ and direct preparation of the
reweighted law $\widetilde p_b$ can be dispensed with. Suppose instead that the
outer law is accessed only through the original preparation $U_X$ of
Eq.~\eqref{eq:simulator-access}, reversible evaluation of the outer weight
$G_b(x)$, and a public bound $0\leq G_b(x)\leq K$, while conditional simulation
and shifted-source rotation remain as in Sec.~\ref{sec:projection}
(including inverses, reflections and controlled versions). Let $T_X$ bound the
work of an outer preparation with its weight-flag rotation and
$T_{\rm inner}$ the work of a conditional encoding.

\begin{theorem}[Certification from the original scenario law]\label{thm:heralded}
In this setting, let $D_b$ be a valid source bound and $K>0$. For
$0<\eps<K$ and $0<\beta<1/2$, an algorithm returns $\bar W$ and accepts when
$\bar W\leq\eps$. With probability at least $1-\beta$,
\[
 W_b\leq\bar W,\qquad
 W_b\leq\eps/4\ \Longrightarrow\ \bar W\leq\eps,
\]
and, on the same event, its work is
\begin{equation}
 \widetilde O\!\left(
 T_X\sqrt{K/\eps}
 +T_{\rm inner}\left[1+\sqrt{Z_b/\eps}\right]
 \right).
 \label{eq:rejection-cost}
\end{equation}
On every outcome the work is
$\widetilde O((T_X+T_{\rm inner})\sqrt{K/\eps})$.
\end{theorem}

The algorithm runs in three stages (Appendix~\ref{app:heralded-proof}). First,
it prepares the original outer law via $U_X$, rotates a weight flag with
amplitude $\sqrt{G_b(x)/K}$, and estimates the flag amplitude $\sqrt{Z_b/K}$.
This brackets the normalizer as $Z_-\leq Z_b\leq Z_+$. If $Z_+\leq\eps$, the
algorithm returns $\bar W=Z_+$ at once without inner simulation; on every
continuing outcome ($Z_+>\eps$), the bracket satisfies $Z_+/Z_-\leq256/225$.
Second, fixed-point amplitude amplification~\cite{yoder}, calibrated to the
lower bound $Z_-/K$, raises the flag-one probability to
$r_{\mathrm{amp}}\geq r_0=15/16$ using $O(\sqrt{K/Z_-})$ weight preparations.
Because its reflections act only within the span of the flagged and unflagged
outer components, the normalized flagged outer state is
$\sum_x\sqrt{\widetilde p_b(x)}\,|x\rangle$ up to a global phase. Third,
applying conditional projection on the flagged branch yields joint success
probability $r_{\mathrm{amp}}W_b/Z_b$; its amplitude estimate is converted into
$\bar W$ using $Z_+/r_0$ in place of the unknown factor
$Z_b/r_{\mathrm{amp}}$, which it dominates, preserving $W_b\leq\bar W$. Since
$Z_+/Z_-$ is bounded by a constant, $\widetilde O(\sqrt{Z_+/\eps})$ calls to
this amplified circuit use $\widetilde O(\sqrt{K/\eps})$ outer weight
preparations and $\widetilde O(1+\sqrt{Z_b/\eps})$ inner encodings, giving
Eq.~\eqref{eq:rejection-cost}.

Normalization learning is itself quadratically accelerated. Classical
normalizer estimation and rejection sampling, followed by the multiscale tester
of Theorem~\ref{thm:classical}, require
\begin{equation}
 \widetilde O\!\left(
 T_X^{\rm C}\frac{K}{\eps}
 +T_{\rm inner}^{\rm C}
 \left[1+\frac{Z_b}{\eps}\right]
 \right)
 \label{eq:classical-rejection-work}
\end{equation}
work for the same promise, where $T_X^{\rm C}$ charges an original outer
draw, weight evaluation and rejection step, and $T_{\rm inner}^{\rm C}$
charges a conditional sample with source evaluation. Each term of
Eq.~\eqref{eq:rejection-cost} is therefore the square root of its
classical counterpart, and matching oracle lower bounds show that neither term
can be improved (Appendix~\ref{app:heralded-proof}).

In the unweighted setting of Proposition~\ref{prop:boundary} ($w=1$,
$|\Phi|\leq B$) under condition~\eqref{eq:boundary-mass}, the boundary-mass
rates transfer directly. With $b=\max\{|F|,h\}$ and $D_b=B+b$, one has
$G_b=(B+b)^2/(4b)\leq B^2/h$, so $K=B^2/h$ is a valid public bound. When
$\eps/B=\Theta((h/B)^{\kappa+1})$ and $0\leq\kappa<1$, one has
$K/\eps=\Theta((B/\eps)^{(\kappa+2)/(\kappa+1)})$ and
$Z_b/\eps=O((B/\eps)^{2/(\kappa+1)})$, so
Eqs.~\eqref{eq:rejection-cost} and~\eqref{eq:classical-rejection-work}
give priced work
\begin{equation}
 \widetilde O\!\left(T_X\,(B/\eps)^{\frac{\kappa+2}{2(\kappa+1)}}
 +T_{\rm inner}\,(B/\eps)^{\frac{1}{\kappa+1}}\right)
 \quad\text{and}\quad
 \widetilde O\!\left(T_X^{\rm C}\,(B/\eps)^{\frac{\kappa+2}{\kappa+1}}
 +T_{\rm inner}^{\rm C}\,(B/\eps)^{\frac{2}{\kappa+1}}\right)
 \label{eq:original-margin}
\end{equation}
for the quantum and classical constructions, respectively, with the same
exponents up to logarithms at $\kappa=1$. Every classical exponent is halved.
At $\kappa=1$ the leading $\eps$-dependent factors are $(B/\eps)^{3/4}$ and
$(B/\eps)^{3/2}$. For $\kappa>1$, $I_h=O(1)$ and setting
$h/B=(\eps/B)^{1/2}$ keeps the slack of a uniform fit at $O(\eps)$ while giving
$K/\eps=(B/\eps)^{3/2}$ and $Z_b/\eps=O(B/\eps)$, so the leading factors remain
$(B/\eps)^{3/4}$ and $(B/\eps)^{3/2}$. In the original-access model, the
quantum exponent therefore stays strictly below the $1/\eps$ rate of
nested-expectation estimators for every $\kappa>0$, whereas the classical
exponent exceeds $1$ throughout. A sharper public bound on $G_b$, obtained for
instance by stratifying on $|F|$ (Appendix~\ref{app:hetero}), lowers the outer term further.

\subsection{From queries to pricing work}\label{sec:work}

A complete certificate-circuit call costs
$O(T_{\rm tilt}+T_{\rm inner})$, where $T_{\rm tilt}$ bounds the
reweighted outer preparation $U_{\widetilde p_b}$ and $T_{\rm inner}$ the
conditional encoding. For a target price-interval width $\eps_{\mathrm{price}}$,
set $\eps_{\mathrm{lin}}=\eps_{\mathrm{price}}/4$ and apply
Eq.~\eqref{eq:certificate-test} with certificate tolerance
$\eps_{\mathrm{price}}/2$. On the joint confidence event, acceptance implies
that Eq.~\eqref{eq:interval} contains $J_w$ and has width
$2\eps_{\mathrm{lin}}+\bar W\leq\eps_{\mathrm{price}}$. At fixed overall
confidence, fitting, linear pricing, and one certificate test therefore require
\begin{equation}
 C_{\rm fit}
 +C_{\rm lin}(\eps_{\mathrm{price}}/4)
 +\widetilde O\!\left(
 (T_{\rm tilt}+T_{\rm inner})
 \left[1+\sqrt{\frac{Z_b}{\eps_{\mathrm{price}}}}\right]
 \right),
 \label{eq:full-price-cost}
\end{equation}
where $C_{\rm fit}$ constructs the decision and certification functions and
$C_{\rm lin}$ prices the linear term $J_{w,\rm lin}$. The
certification predictor is a regression of the kind that already produces the
decision, so $C_{\rm fit}$ is paid once per model and shared across
certificate runs; by Remark~\ref{rem:soundness} its quality affects only the
last term of Eq.~\eqref{eq:full-price-cost}, and
Sec.~\ref{sec:calibration-numeric} shows rollout-fitted predictors reaching
the certified level of their population projection.

For unweighted exposure with $|\Phi|\leq B$ and $0<\eps_{\mathrm{lin}}\leq B$,
direct coherent mean estimation gives
$C_{\rm lin}(\eps_{\mathrm{lin}})
=\widetilde O(T_{\rm lin}B/\eps_{\mathrm{lin}})$, where $T_{\rm lin}$
charges preparation and reversible evaluation of the linear-pricing
source~\cite{kothari}. A control variate with known mean reduces this residual
scale further, while neither term incurs inner conditional-mean estimation.

These costs also depend on the source representation. With the outer law and
$s,b,w$ fixed, a replacement source $\Phi'$ satisfying $\E[\Phi'\mid X]=m$
preserves $W_b$, and any pointwise smaller valid bound $D_b$ on $|\Phi'-sb|$
weakly reduces $Z_b$. Changing $b$, in contrast, affects both normalization and
certificate slack. For the baseline envelope $D_b=B+b$,
Theorem~\ref{thm:calibration-frontier} characterizes their optimal trade-off,
and Corollary~\ref{cor:calibration-boundary} quantifies how boundary mass sets
the minimum normalization. For exposure, a simulable residual $\psi$ with
$\E[\psi\mid X]=m-A$ defines the replacement source $\Phi'=A+\psi$ satisfying
$\E[\Phi'\mid X]=m$, so $\Phi'-sb=(A-sb)+\psi$ can be bounded directly from
$|A-sb|$ and the residual range. Similarly, for portfolios, netting payoffs
under a common joint future scenario before bounding the shifted source retains
cross-position cancellations inside $D_b$.

Finally, the quantum speedup persists at bounded coherent depth, where
low-depth amplitude estimation trades consecutive oracle calls against repeated
short runs~\cite{lowdepth,erle}. Let $R=Z_b/\eps\geq4$ and let $d\geq1$ be an
integer. The schedule in Appendix~\ref{sec:depth} uses $O(\min\{d,\sqrt R\})$
consecutive complete circuit calls per run and, at constant confidence, attains
quantum simulator work
\[
 \widetilde O\!\left(
 T_{\rm Q}\left[\sqrt R+\frac{R}{d}\right]
 \right),
 \qquad\text{compared with}\qquad
 \widetilde O(T_{\rm C}R)
\]
for the classical multiscale tester, where $T_{\rm Q}$ is the work per
complete coherent call and $T_{\rm C}$ bounds the work of each classical
outer draw or conditional source sample. Up to logarithmic factors, the work
advantage is $(T_{\rm C}/T_{\rm Q})\min\{d,\sqrt R\}$, so any
coherent depth $d$ retains a speedup factor $\min\{d,\sqrt R\}$, and
Corollary~\ref{cor:depth-noise} shows that no depth-$d$ strategy with
predetermined budgets improves on this scaling on the noisy family. Because
this query ratio grows without bound as $\eps\downarrow0$, any fixed hardware
overhead $T_{\rm Q}/T_{\rm C}$ is overtaken once $\min\{d,\sqrt R\}$
exceeds $T_{\rm Q}/T_{\rm C}$, with an additional factor
$\overline T/T_{\rm rms}$ under heterogeneous stratum costs
(Eq.~\eqref{eq:cost-advantage}). Under the margin condition, a larger
exponent $\kappa$ lowers the absolute certification cost in both models while
narrowing the relative query ratio $(B/\eps)^{1/(1+\kappa)}$, shifting the
hardware crossover to finer tolerances; compiling the reversible rollout (with
its retained seeds and workspace) to logical gate counts fixes
$T_{\rm Q}/T_{\rm C}$ for a concrete workload.

\section{Financial application: fixed exercise-policy certification}\label{sec:stopping}
For a fixed exercise policy in a Bermudan stopping problem, the certificate
separates the loss relative to optimal stopping from the slack introduced by
the magnitude approximation. The conditional source at each date is the
policy payoff after one forced continuation step, and pooling these sources
across dates bounds the optimality gap of the policy. Quantum algorithms for
repeatedly nested expectations estimate the optimal value $J^*$ itself with
$\widetilde O(1/\eps)$ cost~\cite{sun}; the certificate addresses the
complementary validation task of bounding the loss of a supplied policy, and
its cost falls below $1/\eps$ when the exercise boundary carries little mass.

Let $(X_j)_{j=0}^H$ be a finite-state Markov process with a specified initial law and $H\geq1$. Its transitions are unaffected by stopping, and the process is defined through $H$ even after exercise. Rewards $g_j(X_j)\in[0,M]$, with $0<M<\infty$, are expressed in a common date-zero numeraire. For fixed state functions $A_j$, policy $\pi$ continues when $A_j>g_j$ and exercises otherwise, with mandatory exercise at $H$. Write $p_j(x)=\Prb(X_j=x)$. Unless otherwise specified, expectations use these unconditional full-process marginals. The policy and certification functions are fixed throughout; simulation guarantees for fitted functions are conditional on the fitting data.

Let $V_j^\pi(x)$ be the policy value when restarted at $(j,x)$. For $j=0,\ldots,H-1$, define
\begin{align}
 C_j^\pi(x)&=\E[V_{j+1}^\pi(X_{j+1})\mid X_j=x],\nonumber\\
 m_j&=C_j^\pi-g_j,\qquad
 s_j=2\ind_{\{A_j>g_j\}}-1,\nonumber\\
 d_j&=\max\{g_j,C_j^\pi\}-V_j^\pi.
 \label{eq:policy-definitions}
\end{align}
Let $V_j^*$ be the optimal stopping value for the natural filtration of $X$, and set $J^*=\E V_0^*(X_0)$ and $J^\pi=\E V_0^\pi(X_0)$. Both terminal values equal $g_H$.

For each $j<H$, let $b_j$ be a finite-valued positive state function and let $\mathcal D_j$ be a computable mask containing $\{d_j>0\}$ on the support of $p_j$. Define
\begin{equation}
 W_\Sigma=\sum_{j=0}^{H-1}\E
 \frac{\ind_{\mathcal D_j}(m_j-s_jb_j)^2}{4b_j}.
 \label{eq:policy-certificate}
\end{equation}

\begin{theorem}[Fixed-policy stopping certificate]\label{thm:policy}
Under the assumptions above, $d_j=\ell_{s_j}(m_j)$ for $0\leq j<H$, and
\begin{equation}
 0\leq J^*-J^\pi
 \leq\sum_{j=0}^{H-1}\E d_j(X_j)
 \leq W_\Sigma.
 \label{eq:policy-bound}
\end{equation}
Moreover,
\begin{equation}
 W_\Sigma
 =\sum_{j=0}^{H-1}\E d_j
 +\sum_{j=0}^{H-1}\E
 \frac{\ind_{\mathcal D_j}(|m_j|-b_j)^2}{4b_j}.
 \label{eq:policy-slack}
\end{equation}
For each fixed collection of masks,
\[
 \inf_{b_0,\ldots,b_{H-1}>0}W_\Sigma
 =\sum_{j=0}^{H-1}\E d_j,
\]
where the infimum is over finite-valued positive state functions.
\end{theorem}

\begin{proof}
The policy recursion gives
$V_j^\pi=g_j+\ind_{\{s_j=1\}}m_j$, so
\[
 d_j=(m_j)_+-\ind_{\{s_j=1\}}m_j
 =\ell_{s_j}(m_j).
\]
Since $V_{j+1}^*\geq V_{j+1}^\pi$, the Bellman recursion and the
$1$-Lipschitz property of the maximum in its continuation argument imply
\[
 0\leq (V_j^*-V_j^\pi)(X_j)
 \leq d_j(X_j)
 +\E\bigl[(V_{j+1}^*-V_{j+1}^\pi)(X_{j+1})\mid X_j\bigr].
\]
Taking expectations under the full-process law and iterating to
$V_H^*=V_H^\pi$ proves the local-defect bound.

The mask condition gives $\ind_{\mathcal D_j}d_j=d_j$ almost surely.
Applying Theorem~\ref{thm:folded} at each date with weight
$\ind_{\mathcal D_j}$ and summing proves~\eqref{eq:policy-slack}.
Its nonnegative remainder yields the last inequality
in~\eqref{eq:policy-bound}. For fixed masks and $h>0$, the choice
$b_j=\max\{|m_j|,h\}$ satisfies
\[
 0\leq W_\Sigma-\sum_{j=0}^{H-1}\E d_j
 \leq\frac h4\sum_{j=0}^{H-1}\Prb(X_j\in\mathcal D_j)
 \leq\frac{Hh}{4}.
\]
Letting $h\downarrow0$ establishes the infimum.
\end{proof}

Magnitude calibration controls the second term in~\eqref{eq:policy-slack}; the
pathwise bound of Appendix~\ref{sec:dual} refines the accumulated local-defect
term.

Because the certificate uses full-process marginals, it validates the
decision rule at every reachable state, not only along the paths the policy
follows from the initial law. This is the guarantee needed when a policy is
refitted date by date or reused from other initial conditions. For $H=2$, deterministic rewards $(1,0,2)$ and $A_0=A_1=0$ give $J^\pi=1$, $J^*=2$, and $(d_0,d_1)=(0,2)$. Replacing the initial reward by $3$ gives $J^\pi=J^*=3$, yet the date-one decision is still wrong, and $W_\Sigma$ detects it through $d_1=2$; the pathwise bound of Appendix~\ref{sec:dual} isolates the gap under the initial law.

Let $P_j^\pi$ be the discounted payoff obtained by continuing from $(j,x)$ to date $j+1$ and following $\pi$ thereafter. Then
\[
 \Phi_j=P_j^\pi-g_j,\qquad
 \E[\Phi_j\mid X_j]=m_j,\qquad
 \chi_j=\Phi_j-s_jb_j.
\]
Since $P_j^\pi\in[0,M]$, the source lies in $[-g_j,M-g_j]$. Its envelope
$B_j=\max\{g_j,M-g_j\}$ gives the source bound $B_j+b_j$ of
Sec.~\ref{sec:calibration}, and the endpoint values give the tighter bound
\[
 D_j(x)=\max\bigl\{
 |g_j(x)+s_j(x)b_j(x)|,
 |M-g_j(x)-s_j(x)b_j(x)|
 \bigr\}\leq B_j(x)+b_j(x).
\]
For fixed predictors $\widehat C_j\in[0,M]$ and $h>0$, the choice
$b_j=\max\{|\widehat C_j-g_j|,h\}$
corresponds to $F=\widehat C_j-g_j$ in Sec.~\ref{sec:decision} and leaves the decisions determined by $A_j$ unchanged.

Nonnegative continuation payoffs imply $d_j=0$ when $g_j=0$ and $s_j=1$. More generally, certified bounds $\underline C_j^\pi\leq C_j^\pi\leq\overline C_j^\pi$ imply $d_j=0$ on
\[
 \{s_j=1,\ g_j\leq\underline C_j^\pi\}
 \;\cup\;
 \{s_j=-1,\ g_j\geq\overline C_j^\pi\}.
\]
Such states can be excluded from the mask.

For quantum certification, assume the reversible access of Sec.~\ref{sec:projection} to the process, rewards, and fixed decision and certification functions; the coherent rollout retains its seeds and workspace until uncomputation. For the joint date--state law $p_j(x)/H$ with weight $H\ind_{\mathcal D_j}(x)$, the certificate is $W_\Sigma$ and its normalizer is
\[
 Z_\Sigma=\sum_{j=0}^{H-1}\sum_x
 \frac{p_j(x)\ind_{\mathcal D_j}(x)D_j(x)^2}{4b_j(x)}.
\]
The source bound gives $0\leq W_\Sigma\leq Z_\Sigma<\infty$, so $Z_\Sigma=0$ implies $J^*=J^\pi$.

Suppose $Z_\Sigma>0$ is known and the joint law proportional to its summands admits controlled reversible preparation. Theorem~\ref{thm:projection} gives success probability $W_\Sigma/Z_\Sigma$. For $\eps>0$ and $0<\beta<1/2$, its acceptance rule uses
$O([1+\sqrt{Z_\Sigma/\eps}]\log(1/\beta))$
complete circuit calls and returns $\bar W_\Sigma$ such that, with probability at least $1-\beta$,
\[
 W_\Sigma\leq\bar W_\Sigma,
 \qquad
 W_\Sigma\leq\eps/4
 \ \Longrightarrow\ \bar W_\Sigma\leq\eps.
\]
On this event, $\bar W_\Sigma\leq\eps$ certifies $J^*-J^\pi\leq\eps$, with
guaranteed acceptance when $W_\Sigma\leq\eps/4$. A known $Z_\Sigma\leq\eps$
supplies the deterministic bound $\bar W_\Sigma=Z_\Sigma$.

If known positive bounds $K_j$ satisfy
\[
 K_j\geq\max_{x:p_j(x)>0}
 \frac{\ind_{\mathcal D_j}(x)D_j(x)^2}{4b_j(x)},
\]
then the uniform-date reweighting factor is bounded by $H\max_jK_j$. Theorem~\ref{thm:heralded} then applies with $K=H\max_jK_j$, without a supplied normalizer or weighted preparation, and treating dates as strata lets the rollout cost depend on the remaining horizon (Appendix~\ref{app:hetero}).

If $|\widehat J^\pi-J^\pi|\leq\eps_\pi$ with failure probability at most $\beta_\pi$, the certificate gives
\begin{equation}
 J^*\in
 [\widehat J^\pi-\eps_\pi,
  \widehat J^\pi+\eps_\pi+\bar W_\Sigma]
 \label{eq:policy-interval}
\end{equation}
with probability at least $1-\beta_\pi-\beta$. If the continuation bounds defining the masks hold simultaneously over the excluded date--state pairs with failure probability at most $\beta_{\rm mask}$, the coverage is at least $1-\beta_\pi-\beta-\beta_{\rm mask}$.

The pathwise refinement in Appendix~\ref{sec:dual} gives
$J^*-J^\pi\leq \E\Delta_\pi\leq\sum_j\E d_j$.
For fixed continuation predictors $\widehat C_j\in[0,M]$, substitute
$\widehat C_j-g_j$ for $m_j$ in~\eqref{eq:dual-defect}, keeping the
policy indicators fixed, to obtain $\widehat\Delta_\pi$.
Corollary~\ref{cor:dual-action} gives
\[
 J^*-J^\pi
 \leq\min\{W_\Sigma,\ \E\widehat\Delta_\pi+\Gamma_\pi\},
\]
where the action-dependent correction
$\Gamma_\pi$ in~\eqref{eq:dual-action-correction} is no larger than
$\sum_{j=0}^{H-1}\|C_j^\pi-\widehat C_j\|_{L^2(p_j)}$, with
\[
 \|f\|_{L^2(p_j)}
 :=\left(\sum_xp_j(x)|f(x)|^2\right)^{1/2}.
\]
Exercise-state errors can accumulate along a candidate stopping
prefix, whereas a continuation-state error enters only at its endpoint.
This distinction permits pooling the latter errors across dates.
Simultaneous upper confidence bounds for the surrogate expectation
and its correction can be combined with $\bar W_\Sigma$ in
\eqref{eq:policy-interval}; Appendix~\ref{sec:dual} gives the required
conditional sources and confidence accounting.

\section{Numerical benchmarks}\label{sec:numerics}

Each benchmark tests one claim of the preceding sections: that the encoding,
and not amplitude estimation alone, sets the phase resolution
(Sec.~\ref{sec:encoding-benchmark}); that the query separation is visible
at moderate precision (Sec.~\ref{sec:me1-common-access}) and survives
learning the normalization (Sec.~\ref{sec:original-access-benchmark});
that the certificate ranks and localizes policy loss
(Sec.~\ref{sec:bermudan-numeric}); and that the calibration frontier
governs the certified level (Sec.~\ref{sec:calibration-numeric}). All
reference quantities are
computed exactly on finite models by state summation or full-path enumeration.
Quantum phase outcomes are drawn from the exact canonical-QPE outcome
distribution of each circuit; the circuits themselves are validated in
QuAIRKit~\cite{quairkit} (Appendix~\ref{app:quantum-implementation}). Work is reported in the
priced-oracle units of the corresponding access model, and every procedure
targets the same per-input failure probability $\beta=0.05$. The precision
index $q\in\{3,4,6,8,10,12,14\}$ sets $h=2^{-q}$. With $B=1$, the noisy family
of Theorem~\ref{thm:noisy} uses $\eps=h$, the boundary families of
Proposition~\ref{prop:boundary-hard} use $\rho=h^\kappa$ and $\eps=\rho h/4$, and
the normalized threshold is $\delta=\eps/Z_b$; the number of phase bits is then
fixed by $\delta$ through the QPE schedule.

\subsection{The encoding determines the phase resolution}
\label{sec:encoding-benchmark}

Conditional projection is the only ingredient of the algorithm that is not
standard amplitude estimation, so we first isolate its effect. We compare it
with the generic alternative that encodes the same quantity as a mean,
$p_{\mathrm{MEAN}}=(1+W_b/Z_b)/2$, holding the supplied $Z_b$, the tilted
preparation, the QPE schedule and the median rule fixed. Testing
$W_b\leq\eps/4$ against $W_b\geq2\eps$ then requires resolving an additive
change of order $\eps/Z_b$ in $p_{\mathrm{MEAN}}$, which sits near $1/2$, but only
an amplitude change of order $\sqrt{\eps/Z_b}$ in $\sqrt{p_{\mathrm{CP}}}$,
which sits near zero. Table~\ref{tab:b1-encoding} shows the consequence on the
boundary family with $\kappa=1$: the
required phase grid, and hence the work, is $8$, $16$ and $64$ times smaller
for conditional projection at $Z_b/\eps=305$, $1{,}249$ and $20{,}353$, with
the ratio growing as $\sqrt{Z_b/\eps}$. Both methods classify all $12{,}000$
trials correctly.

\begin{table}[htbp]
\centering
\caption{QPE phase-grid size $N$ and priced work per complete
trial for conditional projection (CP) and generic mean encoding (Mean) on the
boundary family with $\kappa=1$, at precision index $q$ ($h=2^{-q}$). Both
encodings use $r_{\rm QPE}=7$ repetitions and
$\operatorname{Work}(N)=r_{\rm QPE}(10N-6)$; each row shares one schedule
between the two promise inputs $W_b\leq\eps/4$ and $W_b\geq2\eps$.}
\label{tab:b1-encoding}
\begingroup
\small
\setlength{\tabcolsep}{6pt}
\renewcommand{\arraystretch}{1.10}
\begin{tabular}{@{}rrrrrrr@{}}
\toprule
 & & \multicolumn{2}{c}{Phase-grid size}
   & \multicolumn{2}{c}{Priced work} & \\
\cmidrule(lr){3-4}\cmidrule(lr){5-6}
$q$ & $Z_b/\eps$ & $N_{\mathrm{CP}}$ & $N_{\mathrm{MEAN}}$
& CP & Mean & Mean/CP\\
\midrule
3 & $305$ & $512$ & $4{,}096$
  & $35{,}798$ & $286{,}678$ & $8.0082$\\
4 & $1{,}249$ & $1{,}024$ & $16{,}384$
  & $71{,}638$ & $1{,}146{,}838$ & $16.0088$\\
6 & $20{,}353$ & $4{,}096$ & $262{,}144$
  & $286{,}678$ & $18{,}350{,}038$ & $64.0092$\\
\bottomrule
\end{tabular}
\endgroup
\end{table}

\subsection{Query separation under common access}
\label{sec:me1-common-access}

\begin{figure}[htbp]
\centering
\IfFileExists{figures/fig_query_primary.png}{%
  \includegraphics[width=0.92\linewidth]{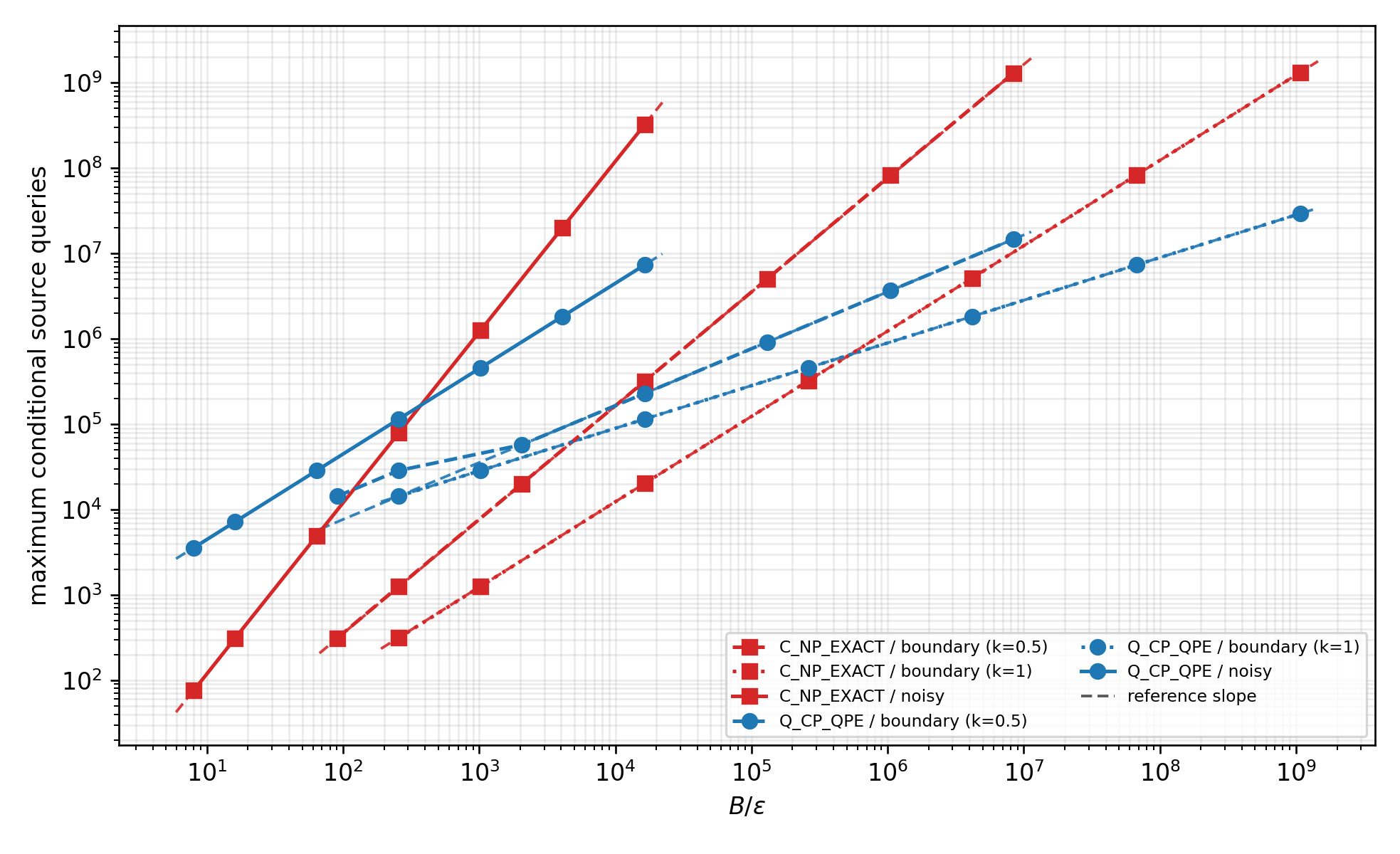}%
}{%
  \framebox{\parbox{0.85\linewidth}{\centering\vspace{2cm}
  \textbf{Figure 2 Placeholder (\texttt{figures/fig\_query\_primary.png})}\\
  \small\textit{Automatically loads the image when compiled with the \texttt{figures/} directory.}
  \vspace{2cm}}}%
}
\caption{Maximum single-trial conditional-source queries vs tolerance
$B/\eps$ for the quantum tester $\texttt{Q\_CP\_QPE}$ and the finite-family
classical comparator $\texttt{C\_NP\_EXACT}$, on the noisy family ($\kappa=0$)
and the boundary families with $\kappa=1/2$ and $\kappa=1$, on logarithmic
axes. Dashed lines have the slopes $1/(1+\kappa)$ and $2/(1+\kappa)$ of
Theorem~\ref{thm:noisy} and Proposition~\ref{prop:boundary-hard}. The quantum
schedule is cheaper from $q=10$ ($h=2^{-q}$) on in all three families.}
\label{fig:me1-query-primary}
\end{figure}

On three source families (the noisy family of Theorem~\ref{thm:noisy} and the
boundary families of Proposition~\ref{prop:boundary-hard} with $\kappa=1/2$
and $\kappa=1$), the classical comparator needs $44$, $88$ and $45$ times as
many source queries at $q=14$, and $22$, $35$ and $18$ times as much priced
work. Against the tolerance, the two schedules grow at the exponents of
Theorem~\ref{thm:noisy} and Proposition~\ref{prop:boundary-hard},
$1/(1+\kappa)$ quantumly and $2/(1+\kappa)$ classically, with the noisy family
at $\kappa=0$ (Fig.~\ref{fig:me1-query-primary}): a smaller boundary mass
lowers both exponents, and the quantum schedule keeps half the classical one.
The benchmark covers $21$ source configurations, two promise inputs each and
$1{,}000$ repetitions per input.

The classical comparator $\texttt{C\_NP\_EXACT}$ is a likelihood-ratio test
that knows both hypotheses of each finite family, and is therefore stronger
than any tester that must work for the whole source class. It operates at its
error target (empirical error $4.92\%$, worst group $67/1{,}000$), whereas
$\texttt{Q\_CP\_QPE}$ records no error in $42{,}000$ trials, so at matched
error the advantage exceeds the ratios above. Against the general-source
tester of Theorem~\ref{thm:classical} ($\texttt{C\_MS}$), the
advantage is larger still (Appendix~\ref{app:me1-details}).

\FloatBarrier

\subsection{Learning the normalization}
\label{sec:original-access-benchmark}

Without a supplied normalizer, the construction of
Theorem~\ref{thm:heralded}, with a 9-bit normalization stage followed by an
8-bit certification stage, certifies every input correctly in $27{,}000$
trials at $285{,}169$ priced-work units per trial, $85$ times less than the
classical construction ($2.4\times10^{7}$ units;
Appendix~\ref{app:a1-original-access}). The work splits as $95{,}108$ for
normalization, $110{,}887$ for reweighted preparation and $79{,}174$ for
certification. Most of it therefore goes to the $\sqrt{K/\eps}$ stages
of~\eqref{eq:rejection-cost}, exactly the stages whose classical counterpart
scales as $K/\eps$.

\FloatBarrier

\subsection{Certifying exercise policies}
\label{sec:bermudan-numeric}

The Bermudan benchmark is a put on the arithmetic average of two assets with
initial prices $(S^1_0,S^2_0)=(100,95)$ on a recombining two-asset binomial
lattice. With risk-free rate $r_f=0.025$ and per-step volatility parameters
$(\sigma_1,\sigma_2)=(0.18,0.23)$, asset $i$ moves by
$u_i=e^{r_f+\sigma_i}/\cosh\sigma_i$ or $d_i=e^{r_f-\sigma_i}/\cosh\sigma_i$,
i.e.\ $(u_1,d_1)=(1.2079,0.8427)$ and $(u_2,d_2)=(1.2571,0.7936)$, so that
$(u_i+d_i)/2=e^{r_f}$. The two shocks are independent with probability $1/2$
each, so each of the four branches has probability $1/4$ and
$p_j(k_1,k_2)=\binom{j}{k_1}\binom{j}{k_2}4^{-j}$. With strike $110$, the
discounted reward is $g_j=e^{-r_fj}\bigl(110-(S^1_j+S^2_j)/2\bigr)_+$, so the
reward bound is $M=110$. Exercise is allowed at dates $0,\ldots,7$ and forced at date
$H=8$. The lattice has $(j+1)^2$ states at date $j$, $285$ date--state pairs,
$204$ nonterminal certificate nodes and $4^8=65{,}536$ paths, and the optimal
value is $J^*=16.635299$. Five fixed policies are obtained from least-squares
continuation regressions~\cite{longstaffschwartz} of degree $d_{\rm fit}=0,\ldots,4$ on the scaled-spot monomials
$(S^1_j/100-1)^a(S^2_j/100-1)^b$ with $a,b\geq0$ and $a+b\leq d_{\rm fit}$
($1$, $3$, $6$, $10$ and $15$ basis functions), weighted by the exact
unconditional node probabilities and solved by SVD with relative cutoff
$10^{-12}$. Fitting on all reachable nodes uses the full-process marginals
under which Theorem~\ref{thm:policy} audits the decision, so the policy and
its certificate refer to the same measure; Appendix~\ref{app:itm} repeats the
study with the in-the-money regression of~\cite{longstaffschwartz}. The
degree-five predictors $\widehat C_j$ use the $21$ monomials
of degree at most five. The degree-three certification predictors of the
calibration study are fitted from $4{,}096$ forced-continuation rollouts per
date with the same target: in both cases $\widehat C_j$ is clipped to $[0,M]$
and $F_j=\widehat C_j-g_j$.

Table~\ref{tab:bermudan} compares the optimality gap $J^*-J^\pi$ of each policy
with the reference certificate $W_\Sigma$. The reference uses the magnitudes
$b_j=\max\{|\widehat C_j-g_j|,0.1\}$, where $\widehat C_j$ are degree-five
continuation predictors fitted after each policy is frozen, together with the
shifted interval bound $D_j=\max\{|g_j+s_jb_j|,|M-g_j-s_jb_j|\}$ of
Sec.~\ref{sec:stopping}. The same degree-five predictors reappear as one of
the three calibration families below. The certificate orders the five
policies exactly as their true gaps ($d_{\rm fit}=0,4,3,2,1$ from best to
worst), and so does the local-defect sum $\sum_j\E d_j$. Within this family
regression degree, by contrast, is not a monotone indicator of policy
quality: the constant fit is the best of the five. Every certificate stays
below $4\%$ of the option
value, and its level decomposes exactly, by Theorem~\ref{thm:policy}, into
the gap, the datewise accumulation of defects and the calibration slack,
which are quantified below.

\begin{figure}[htbp]
\centering
\IfFileExists{figures/fig_bermudan_localization.png}{%
  \includegraphics[width=0.92\linewidth]{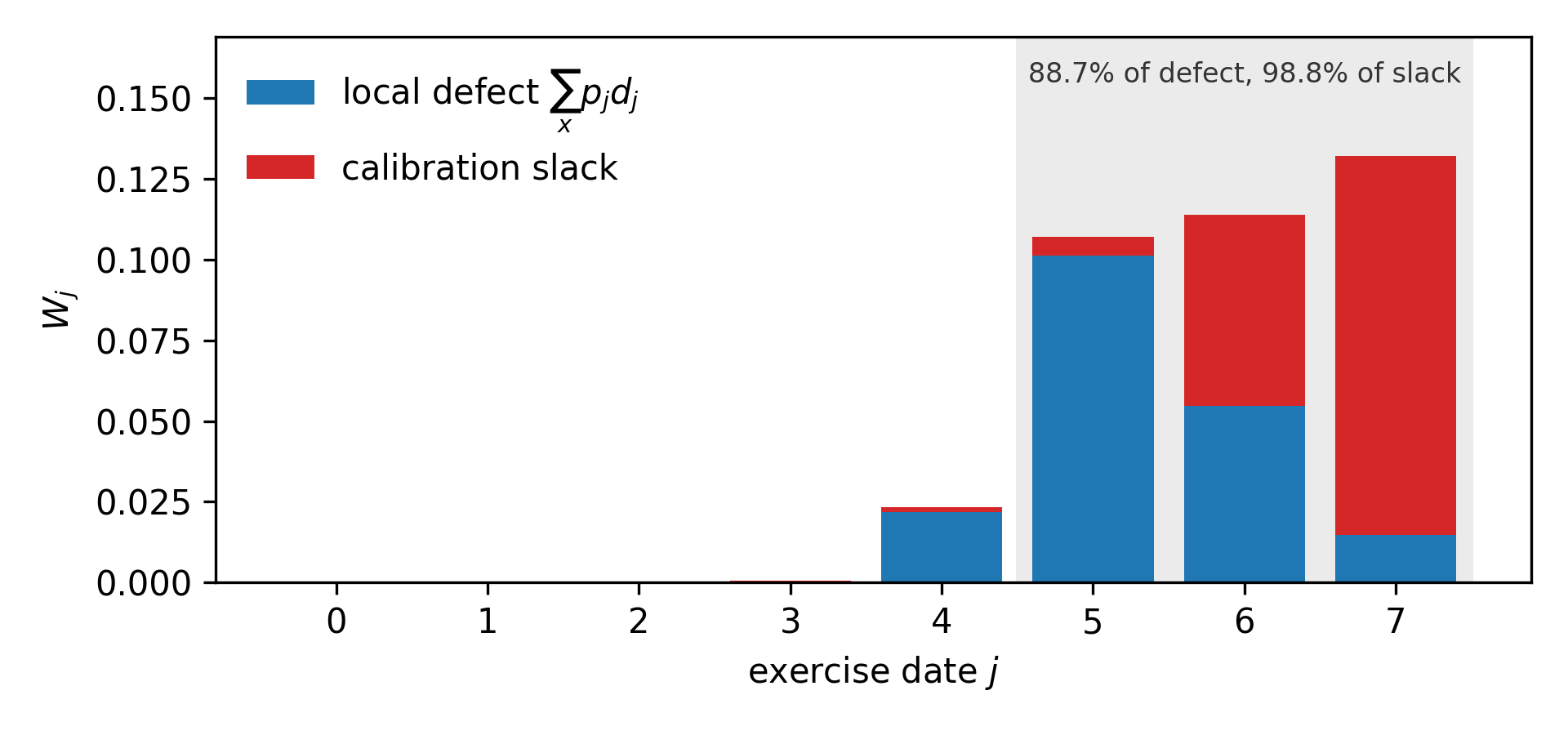}%
}{%
  \framebox{\parbox{0.85\linewidth}{\centering\vspace{2cm}
  \textbf{Figure 3 Placeholder (\texttt{figures/fig\_bermudan\_localization.png})}\\
  \small\textit{Automatically loads the image when compiled with the \texttt{figures/} directory.}
  \vspace{2cm}}}%
}
\caption{Datewise certificate $W_j$ of the degree-three Bermudan policy under
the reference magnitudes, split into local defect $\sum_xp_j(x)d_j(x)$ and
calibration slack, by exact finite-model summation. Dates five to seven carry
$88.7\%$ of the defect and $98.8\%$ of the slack; dates zero to two
contribute nothing. Values in Table~\ref{tab:bermudan-by-date}.}
\label{fig:bermudan-localization}
\end{figure}

The certificate also localizes the loss. Under the reference (degree-five)
magnitudes, the datewise decomposition (Fig.~\ref{fig:bermudan-localization})
attributes $88.7\%$ of the local-defect term and $98.8\%$ of the calibration
slack of the degree-three policy to dates five to seven, the last three
exercise dates before expiry. The certificate therefore identifies where a
policy should be refitted, not only whether it is acceptable. The difference
between $W_\Sigma$ and the gap consists of the two identified terms, each with
its own remedy: the pathwise bound of Appendix~\ref{sec:dual} for datewise
accumulation, which with exact continuation values comes within
$3.8\times10^{-3}$ of the gap for every policy
(Table~\ref{tab:b2-stopping-correction}), and better magnitudes for
calibration slack.

The standard classical upper bound for Bermudan prices is the duality
approach~\cite{rogers,haughkogan}, implemented by primal--dual
simulation~\cite{andersen} or by non-nested martingale
regression~\cite{belomestnydual}. Its duality gap bounds $J^*-J^\pi$ only
through an upper bound on $J^*$, which requires nested simulation or an
approximation of the optimal martingale, whereas $W_\Sigma$ bounds the loss of
the given policy directly through its datewise defects. The relevant
comparison is therefore among bounds that, like $W_\Sigma$, need no inner
simulation at the exercise dates; primal--dual simulation~\cite{andersen}
pays for exactly the nested layer that the certificate removes. Within the
present framework, $\E\Delta_\pi$ is the dual bound generated by the policy's
own value martingale~\cite{haughkogan,andersen}. Its non-nested implementable
form $\E\widehat\Delta_\pi+\Gamma_\pi$ (Corollary~\ref{cor:dual-action}) has
two parts (Table~\ref{tab:bermudan}). The surrogate $\E\widehat\Delta_\pi$
tracks the gap closely but carries no guarantee by itself, and the fit
correction $\Gamma_\pi\in[1.67,1.92]$ is the price of certifying it. With
that price included, $W_\Sigma$ is the smaller certified bound for all five
policies, by factors of $3.7$--$6.2$; for the degree-three policy the two are
$2.014$ and $0.377$. Built from the same continuation predictors, the direct
certificate is therefore the tighter of the two non-nested upper-bound
channels.

The same conclusions hold under the in-the-money regression
of~\cite{longstaffschwartz} (Appendix~\ref{app:itm}), which yields markedly
stronger policies: degrees three and four are optimal on the lattice, and
degrees one and two lie within $0.014\%$ of $J^*$. The certificate cleanly
separates all four near-optimal policies from the constant
baseline---certifying them below $1.05\%$ of $J^*$ against $3.60\%$ for
$d_{\rm fit}=0$---attributes every local defect and at least $99.4\%$ of the
slack to dates five to seven, and is $2.9$--$10.8$ times tighter than the
non-nested dual bound. Finer distinctions below the calibration slack are
resolved directly as the magnitude calibration is refined
(Appendix~\ref{app:itm}).

\begin{table}[htbp]
\centering
\caption{Optimality gap $J^*-J^\pi$, reference certificate $W_\Sigma$ and
non-nested martingale-dual bound $\E\widehat\Delta_\pi+\Gamma_\pi$, split
into its surrogate $\E\widehat\Delta_\pi$ and certification correction
$\Gamma_\pi$, all built from the same degree-five continuation predictors,
for five Bermudan policies of regression degree $d_{\rm fit}$, from exact
finite-model enumeration. The ranking by $W_\Sigma$ coincides with the
ranking by the gap, and $W_\Sigma$ is the tighter certified bound for every
policy. Table~\ref{tab:b2-stopping-correction} adds the exact pathwise bound
$\E\Delta_\pi$ and the local-defect sum.}
\label{tab:bermudan}
\begingroup
\small
\setlength{\tabcolsep}{4pt}
\begin{tabular}{lrrrrrrc}
\toprule
$d_{\rm fit}$ & $J^*-J^\pi$ & $W_\Sigma$ & $\E\widehat\Delta_\pi$ & $\Gamma_\pi$
 & $\E\widehat\Delta_\pi+\Gamma_\pi$
 & Dual$/W_\Sigma$ & Rank (gap / $W_\Sigma$)\\
\midrule
0 & 0.034272 & 0.273863 & 0.036616 & 1.672509 & 1.709125 & 6.24 & 1 / 1\\
1 & 0.348472 & 0.614170 & 0.509688 & 1.809324 & 2.319012 & 3.78 & 5 / 5\\
2 & 0.256975 & 0.597386 & 0.365347 & 1.863902 & 2.229249 & 3.73 & 4 / 4\\
3 & 0.091530 & 0.376996 & 0.094883 & 1.919189 & 2.014072 & 5.34 & 3 / 3\\
4 & 0.081422 & 0.351173 & 0.138740 & 1.918566 & 2.057307 & 5.86 & 2 / 2\\
\bottomrule
\end{tabular}
\endgroup
\end{table}

\subsection{Calibration frontier}
\label{sec:calibration-numeric}

\begin{figure}[htbp]
\centering
\IfFileExists{figures/fig_calibration_frontier.png}{%
  \includegraphics[width=0.92\textwidth]{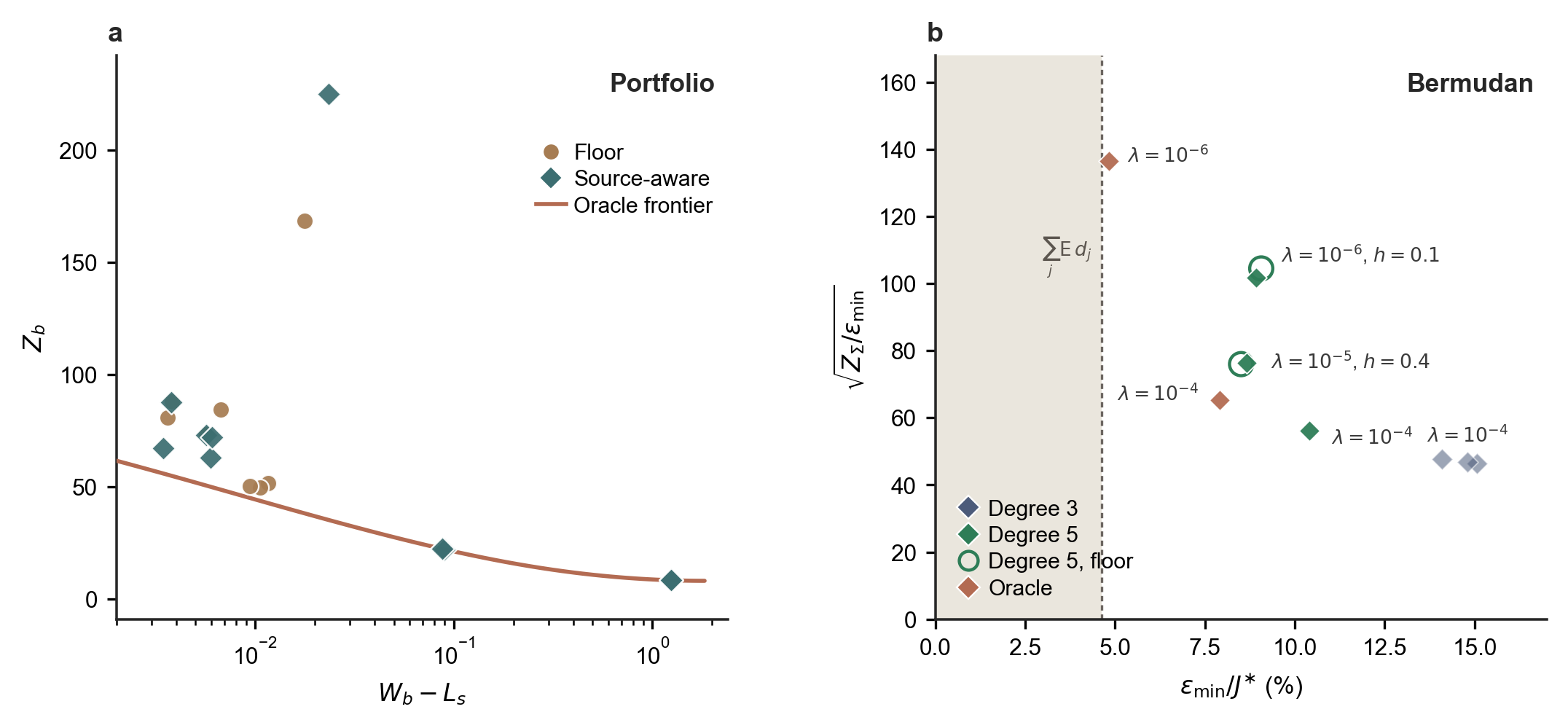}%
}{%
  \framebox{\parbox{0.85\linewidth}{\centering\vspace{2cm}
  \textbf{Figure 4 Placeholder (\texttt{figures/fig\_calibration\_frontier.png})}\\
  \small\textit{Automatically loads the image when compiled with the \texttt{figures/} directory.}
  \vspace{2cm}}}%
}
\caption{Calibration frontier. (a) Exposure
benchmark: normalizer $Z_b$ vs calibration slack $W_b-L_s$; the solid
curve is the minimal normalizer at fixed slack, $Z_*$, and every fitted
calibration lies above it. (b) Bermudan benchmark, degree-three policy:
leading query factor $\sqrt{Z_\Sigma/\eps_{\min}}$ vs certified level
$\eps_{\min}/J^*$, with $\eps_{\min}=4W_\Sigma$. The dashed line is the
structural floor $\sum_j\E d_j$, which no magnitude function can cross; oracle
magnitudes come within $0.2$ percentage points of it.}
\label{fig:me2-calibration-frontier}
\end{figure}

We first examine calibration on an exposure benchmark with two assets of
initial prices $(100,95)$, volatilities $(0.13,0.17)$, up-probability $1/2$ and zero interest rate. The
outer state $X$ is the price pair after $n_{\rm out}$ binomial steps and the
inner randomness $Y$ consists of the next $n_{\rm fut}$ steps, with
conditional law $q_{y|x}=\binom{n_{\rm fut}}{k_1}\binom{n_{\rm fut}}{k_2}2^{-2n_{\rm fut}}$
for $k_1,k_2$ up-moves. The position is the net of two capped baskets,
\[
 \Phi=\operatorname{cap}(0.60S^1+0.40S^2)-\operatorname{cap}(0.55S^1+0.45S^2)-0.1,
 \qquad \operatorname{cap}(u)=\min\{(u-100)_+,20\},
\]
evaluated at the horizon, so that $m(x)=\sum_yq_{y|x}\Phi$. The decision $s$ is
the sign of the same payoff evaluated at the current prices, and $w=1$. Two
configurations, SMALL with $(n_{\rm out},n_{\rm fut})=(2,2)$ and $9\times9$
outer--inner states and FULL with $(5,4)$ and $36\times25$ states, are
evaluated by exact enumeration.
Figure~\ref{fig:me2-calibration-frontier}(a) compares fitted calibrations of
this position with the oracle frontier of
Theorem~\ref{thm:calibration-frontier}: every fitted calibration lies above
the minimal normalizer at its slack.

For the degree-three Bermudan policy, the source-aware magnitudes of
Proposition~\ref{prop:source-calibration}, with a predictor $F_j$ in place of
$m_j$, trace the frontier of Theorem~\ref{thm:calibration-frontier}. We compare three predictors under
the common source bound $D_j=B_j+b_j$: degree-three fits from $4{,}096$
rollouts per date, the degree-five predictors $\widehat C_j$ of the reference
certificate, and the exact continuation values as an oracle. The financially
relevant reading is Table~\ref{tab:certified-level} and
Fig.~\ref{fig:me2-calibration-frontier}(b). There
$\eps_{\min}=4W_\Sigma$ is the smallest tolerance at which acceptance is
guaranteed, reported as a fraction of $J^*$, and $\sqrt{Z_\Sigma/\eps_{\min}}$
is the leading query factor at that tolerance. Along each frontier,
$\lambda$ trades normalizer against certified level: for degree-five
magnitudes, raising $\lambda$ from $10^{-6}$ to $10^{-4}$ lowers $Z_\Sigma$
by a factor of $2.8$ while the certified level moves only from $8.9\%$ to
$10.4\%$ of $J^*$.

In Table~\ref{tab:certified-level}, the certificate itself is tight:
$W_\Sigma$ reaches $2.13\%$ of $J^*$ for the best degree-five calibration and
$1.21\%$ for oracle magnitudes, approaching the structural floor of $1.16\%$.
The guaranteed-acceptance threshold $\eps_{\min}=W_\Sigma/(1-2c')^2$ adds a
tunable statistical margin controlled by $c'$ in~\eqref{eq:certificate-test}---defaulting
to $4W_\Sigma$ at $c'=1/4$, and tightening toward $W_\Sigma$ at the user's
chosen query budget.

Writing $\eps_{\min}=4[(J^*-J^\pi)+(\sum_j\E d_j-(J^*-J^\pi))+\text{slack}]$
separates three sources (Table~\ref{tab:certified-decomposition}). The gap
itself contributes $2.20$ percentage points of $J^*$, and the datewise
accumulation of Theorem~\ref{thm:policy}, $\sum_j\E d_j=2.10\,(J^*-J^\pi)$,
another $2.42$. These $4.63\%$ are fixed by the policy and the masks,
independently of calibration, and are reached as $h\to0$
($Z_\Sigma=9.5\times10^{8}$ at $h=10^{-6}$). Everything above them is
calibration slack: $9.5$--$10.4$ points for degree-three fits at
$\lambda=10^{-4}$, $3.9$ points for the best
degree-five calibration ($8.50\%$ of $J^*$, floor $h=0.4$), and $0.21$ points for
oracle magnitudes at $\lambda=10^{-6}$ ($4.83\%$, $Z_\Sigma=1.5\times10^4$).
Moving from degree-three to degree-five predictors thus removes most of the
calibration slack: the certificate rewards a better model of the continuation
value directly.

The degree-five level is the projection limit of its basis. Fitted from
forced-continuation rollouts, degree-five certificates approach it from above,
reaching $8.54\%$ of $J^*$ with $65{,}536$ rollouts per date against $8.50\%$
for the population projection. What separates $8.5\%$ from the oracle value
$4.8\%$ is therefore the approximation error of the degree-five class, and the
certificate attributes it to the date where it arises: date seven carries
$0.114$ of the total slack $0.161$. Structural masking of the zero-defect
states lowers the certificate further, by $13$--$32\%$, without changing the
target loss (Appendix~\ref{app:bermudan-numerics}).

\begin{table}[htbp]
\centering
\caption{Certified level and leading quantum query factor
along the calibration frontier for the degree-three Bermudan policy
($J^*=16.635$), for three certification predictors under the source bound
$D_j=B_j+b_j$. The column $W_\Sigma/J^*$ is the level that the returned
bound approaches; the smallest tolerance with guaranteed acceptance at
$c'=1/4$ is $\eps_{\min}=4W_\Sigma$. Every magnitude function has
$W_\Sigma\geq\sum_j\E d_j=0.1924$, i.e.,\ $W_\Sigma/J^*\geq1.16\%$ and
$\eps_{\min}/J^*\geq4.63\%$.}
\label{tab:certified-level}
\small
\setlength{\tabcolsep}{4pt}
\resizebox{\linewidth}{!}{%
\begin{tabular}{@{}llrrrrrr@{}}
\toprule
Predictor & Calibration & $W_\Sigma$ & Slack & $Z_\Sigma$
 & $W_\Sigma/J^*$ (\%) & $\eps_{\min}/J^*$ (\%) & $\sqrt{Z_\Sigma/\eps_{\min}}$\\
\midrule
Oracle $m_j$ & $\lambda=10^{-6}$ & $0.2010$ & $0.0087$ & $14{,}975$ & $1.21$ & $4.83$ & $136.5$\\
 & $\lambda=10^{-4}$ & $0.3293$ & $0.1369$ & $5{,}616$ & $1.98$ & $7.92$ & $65.3$\\
\addlinespace
Degree five$^{\mathrm{a}}$ & floor $h=0.1$ & $0.3770$ & $0.1846$ & $16{,}459$ & $2.27$ & $9.07$ & $104.5$\\
 & floor $h=0.4$ & $0.3537$ & $0.1613$ & $8{,}166$ & $2.13$ & $8.50$ & $76.0$\\
 & $\lambda=10^{-6}$ & $0.3714$ & $0.1790$ & $15{,}345$ & $2.23$ & $8.93$ & $101.6$\\
 & $\lambda=10^{-5}$ & $0.3598$ & $0.1675$ & $8{,}378$ & $2.16$ & $8.65$ & $76.3$\\
 & $\lambda=10^{-4}$ & $0.4330$ & $0.2406$ & $5{,}443$ & $2.60$ & $10.41$ & $56.1$\\
\addlinespace
Degree three$^{\mathrm{b}}$ & $\lambda=10^{-4}$ & $0.586$--$0.626$ & $0.394$--$0.434$ & $5{,}327$--$5{,}400$ & $3.52$--$3.76$ & $14.1$--$15.1$ & $46.4$--$47.7$\\
\bottomrule
\end{tabular}}
\par\smallskip
\begin{minipage}{\linewidth}\footnotesize
$^{\mathrm{a}}$The row with $h=0.1$ is the reference certificate of
Table~\ref{tab:bermudan}.\\
$^{\mathrm{b}}$Ranges over three independent fits from $4{,}096$ rollouts per
date.
\end{minipage}
\end{table}

\begin{table}[htbp]
\centering
\caption{Decomposition of the certified level
$\eps_{\min}/J^*$ ($\eta=\sqrt\eps/4$) for the degree-three Bermudan policy, in
percentage points of $J^*$. The first two rows are common to all magnitude
functions.}
\label{tab:certified-decomposition}
\small
\begin{tabular}{@{}lrr@{}}
\toprule
Contribution & Value & Points of $J^*$\\
\midrule
Optimality gap $J^*-J^\pi$ & $0.0915$ & $2.20$\\
Datewise accumulation $\sum_j\E d_j-(J^*-J^\pi)$ & $0.1008$ & $2.42$\\
\quad\emph{Floor for every magnitude function} & & $4.63$\\
\addlinespace
Slack, oracle magnitudes, $\lambda=10^{-6}$ & $0.0087$ & $0.21$\\
Slack, best degree-five calibration ($h=0.4$) & $0.1613$ & $3.88$\\
Slack, degree-three fits, $\lambda=10^{-4}$ & $0.394$--$0.434$ & $9.5$--$10.4$\\
\bottomrule
\end{tabular}
\end{table}

\FloatBarrier

\section{Discussion}\label{sec:discussion}

The cost of certifying a financial decision is set less by the estimation
primitive than by what is being estimated. Replacing the kink of the decision
loss by a square turns certification into a single coherent projection,
makes the guarantee independent of the predictor used to calibrate it, and
ties the cost to the probability mass near the decision boundary. Decisions
that are rarely ambiguous are cheap to certify, quantumly at
$(B/\eps)^{1/(1+\kappa)}$ and classically at $(B/\eps)^{2/(1+\kappa)}$, and
the calibration frontier makes the choice between a tight certificate and a
cheap one explicit. On the Bermudan benchmark the certificate orders policies
exactly as their true gaps, identifies the dates at which a policy should be
refitted, and decomposes its own level into the gap, the datewise
accumulation of defects and the calibration slack.

This decomposition also sets the agenda. The calibration slack falls from
about $10$ to $3.9$ to $0.2$ percentage points of the option value as the
magnitude function moves from degree-three fits to degree-five fits to exact
continuation values. The degree-five value is the projection limit of its
basis, which more rollouts approach from above. Closing the
remaining distance to the oracle therefore calls for a richer function class
at the last exercise date, where most of the slack sits. The datewise accumulation is removed by the pathwise bound of
Appendix~\ref{sec:dual}, which with exact continuation values is within
$4\times10^{-3}$ of the gap for every policy and whose fit correction already
has a coherent estimator.

Looking ahead, combining the present certificate with the pathwise bound of
Appendix~\ref{sec:dual} and compiling the reversible rollout---together with
normalization learning and bounded-depth estimation---to gate-level resource
counts will enable end-to-end benchmarks against leading classical
primal--dual and multilevel methods at matched accuracy. Beyond
single-decision exposure and Bermudan stopping, problems with multiple
interacting decisions, such as netting-set optimization and multiple-exercise
contracts, offer a natural setting where decision-specific certificates focus
simulation effort directly on ambiguous boundaries.






\section*{Conflict of interest}
The authors declare no competing interests.

\newpage

\appendix

\section{Asymptotics of the optimal normalization}
\label{app:calibration-asymptotics}

\begin{proof}[Proof of Corollary~\ref{cor:calibration-boundary}]
Under the power-law assumption, $W_B-L_s>0$. For sufficiently
small $\eps_{\mathrm{slack}}$, let $\lambda$ be the parameter in
Theorem~\ref{thm:calibration-frontier} and write
$\lambda=h^2/(B^2-h^2)$, with $0<h<B$. Then
\[
 b_\lambda
 =\sqrt{(1-h^2/B^2)m^2+h^2},
 \qquad
 \max\{|m|,h\}\leq b_\lambda
 \leq\sqrt{2}\max\{|m|,h\}.
\]
The strict monotonicity established in the theorem gives
$h/B\downarrow0$ as $\eps_{\mathrm{slack}}/B\downarrow0$.
Since $b_\lambda\leq B$, expanding~\eqref{eq:calibration-normalization}
and using these bounds yields
\begin{equation}
 \frac{Z_{b_\lambda}}{B}
 \asymp\E\frac{B}{\max\{|m|,h\}}
 =\left(\frac hB\right)^{\kappa-1}
  +\kappa\int_{h/B}^{1}u^{\kappa-2}\,du.
 \label{eq:frontier-normalization-integral}
\end{equation}
This expression has orders $(h/B)^{\kappa-1}$, $\log(B/h)$ and
$1$ for $0<\kappa<1$, $\kappa=1$ and $\kappa>1$, respectively.

It remains to relate $h$ to the slack budget in the two divergent
regimes. On $\{|m|\leq h\}$, the slack integrand is at most
$\sqrt{2}h/4$, while on $\{|m|\leq h/2\}$ it is at least $h/16$.
On $\{|m|>h\}$,
\[
 0\leq b_\lambda-|m|
 =\frac{h^2(1-m^2/B^2)}{b_\lambda+|m|}
 \leq\frac{h^2}{2|m|},
 \qquad
 \frac{(b_\lambda-|m|)^2}{4b_\lambda}
 \leq\frac{h^4}{16|m|^3}.
\]
The density of $|m|$ on $(0,B)$ is $\kappa u^{\kappa-1}/B^\kappa$.
Consequently,
\[
 \frac{h}{16}\left(\frac{h}{2B}\right)^\kappa
 \leq W_{b_\lambda}-L_s
 \leq
 \frac{\sqrt{2}h}{4}\left(\frac hB\right)^\kappa
 +\frac{\kappa h^4}{16B^\kappa}
   \int_h^B u^{\kappa-4}\,du.
\]
For $0<\kappa\leq1$, these inequalities give
\[
 \frac{\eps_{\mathrm{slack}}}{B}
 =\frac{W_{b_\lambda}-L_s}{B}
 =\Theta\!\left((h/B)^{\kappa+1}\right).
\]
Substituting into~\eqref{eq:frontier-normalization-integral}
proves~\eqref{eq:optimal-normalization-rates} for
$0<\kappa\leq1$. For $\kappa>1$, the bounded order in
\eqref{eq:frontier-normalization-integral} already proves the claim.
All comparisons are uniform in $B$ and the slack budget, with
constants depending only on the fixed $\kappa$.

For an atom at zero, the slack identity and feasibility imply
\[
 \E[\ind_{\{m=0\}}b]\leq4\eps_{\mathrm{slack}}.
\]
If $Z_b=\infty$, \eqref{eq:atomic-normalization-bound} is immediate.
Otherwise Cauchy--Schwarz gives
\[
 \Prb(m=0)^2
 \leq
 \E[\ind_{\{m=0\}}b]\,
 \E\!\left[\frac{\ind_{\{m=0\}}}{b}\right],
 \qquad
 Z_b\geq\frac{B^2}{4}
 \E\!\left[\frac{\ind_{\{m=0\}}}{b}\right],
\]
which proves~\eqref{eq:atomic-normalization-bound}.
If $m=0$ almost surely, then $W_B-L_s=B/4$.
For $0<\eps_{\mathrm{slack}}<B/4$, the constant magnitude
$b=4\eps_{\mathrm{slack}}$ belongs to the family
\eqref{eq:calibration-magnitude} and has slack exactly
$\eps_{\mathrm{slack}}$; at $\eps_{\mathrm{slack}}=B/4$, it equals $B$.
Theorem~\ref{thm:calibration-frontier} therefore proves its optimality
and uniqueness. Substitution into~\eqref{eq:calibration-normalization}
gives~\eqref{eq:atomic-normalization-optimum}.
\end{proof}

\section{Proofs of the query and access-cost results}\label{app:algorithmic}

The proofs are organized by access regime, followed by the common-access comparison and the boundary-dependent refinements.

\subsection{Amplitude estimation and original-scenario access}\label{app:heralded-proof}
\begin{proof}[Proof of Lemma~\ref{lem:amplitude}]
For $0<\alpha<1$, the normalized components
$\Pi|\psi\rangle/\alpha$ and
$(I-\Pi)|\psi\rangle/\sqrt{1-\alpha^2}$ form an orthonormal basis of an
invariant subspace in which $\mathcal G$ has matrix
\[
 \begin{pmatrix}
  \cos(2\theta)&\sin(2\theta)\\
  -\sin(2\theta)&\cos(2\theta)
 \end{pmatrix}.
\]
Its eigenphases are $\pm2\theta$. For $\alpha=0$ or $1$, $|\psi\rangle$ is
an eigenvector with phase $0$ or $\pi$, respectively.

Phase estimation applied to $\mathcal G$ on $|\psi\rangle$ returns
$\widehat\varphi\in[0,2\pi)$ within $2\xi$ modulo $2\pi$ of an eigenphase
$\varphi\in\{\pm2\theta\}$, with probability at least $3/4$, using
$O(\xi^{-1})$ controlled calls to $\mathcal G$ \cite{brassard}. Set
$\widetilde\alpha=|\sin(\widehat\varphi/2)|$. Since
$|\sin(\varphi/2)|$ is $2\pi$-periodic and $1/2$-Lipschitz, on this event
\[
 |\widetilde\alpha-\alpha|
 \leq\frac12\min_{k\in\mathbb Z}
 |\widehat\varphi-\varphi+2\pi k|
 \leq\xi.
\]
Take the median of an odd number $r\geq8\log(1/\beta)$ of independent
repetitions, choosing $r=O(\log(1/\beta))$. A binomial tail bound gives
failure probability at most $e^{-r/8}\leq\beta$. Each controlled Grover
iterate uses a constant number of the supplied operations, proving the call
bound.
\end{proof}

\begin{proof}[Proof of Theorem~\ref{thm:heralded}]
For $0<\eps<K$, prepare the original outer law, rotate a weight flag with amplitude $\sqrt{G_b(x)/K}$, and reverse the weight arithmetic. With the flag suppressed, its unnormalized successful branch is
\[
 \sum_x\sqrt{\frac{p_xG_b(x)}{K}}\,|x\rangle,
\]
with success probability $Z_b/K$. Choose $e=\sqrt\eps/32$. Lemma~\ref{lem:amplitude}, with tolerance $e/\sqrt K$ and failure probability $\beta/2$, gives a rescaled estimate $\widehat z\in[0,\sqrt K]$ satisfying $|\widehat z-\sqrt{Z_b}|\leq e$ on its confidence event. Set
\[
 Z_-=(\max\{0,\widehat z-e\})^2,\qquad
 Z_+=\min\{K,(\widehat z+e)^2\}.
\]
On this event, $Z_-\leq Z_b\leq Z_+$. If $Z_+\leq\eps$, returning $\bar W=Z_+$ is sound and gives acceptance, including when $Z_b=0$.

On every outcome with $Z_+>\eps$, one has $\widehat z+e>\sqrt\eps$ and $2e=\sqrt\eps/16$. Hence
\begin{equation}
 Z_->\frac{225}{256}\eps,\qquad
 1\leq\frac{Z_+}{Z_-}
 \leq\left(\frac{\widehat z+e}{\widehat z-e}\right)^2
 \leq\frac{256}{225}.
 \label{eq:normalizer-bracket}
\end{equation}
Choose $r_0=15/16$. Fixed-point amplitude amplification calibrated to $Z_-/K$ uses $O(\sqrt{K/Z_-})$ weight preparations and inverses \cite{yoder}. On the first confidence event, it gives success probability $r_{\mathrm{amp}}\geq r_0$. The generalized reflections preserve the span of the successful and unsuccessful components. Consequently, the normalized successful outer state remains $\sum_x\sqrt{\widetilde p_b(x)}|x\rangle$, up to a common phase. Retaining the weight flag and applying the conditional encoding on its successful branch gives $p_{\mathrm{herald}}=r_{\mathrm{amp}}W_b/Z_b$ when both flags and the zero conditional registers are included in the final projection.

Conditional on the first estimate, apply Lemma~\ref{lem:amplitude} to this fixed circuit with tolerance $t=\sqrt{\eps/Z_+}/16$ and failure probability $\beta/2$. It returns $\widehat\alpha_{\mathrm{herald}}\in[0,1]$ with error at most $t$ relative to $\sqrt{p_{\mathrm{herald}}}$ on its confidence event. Return
\begin{equation}
 \bar W=\frac{Z_+}{r_0}
        (\widehat\alpha_{\mathrm{herald}}+t)^2.
 \label{eq:heralded-certificate}
\end{equation}
The returned bound satisfies
\[
 W_b=\frac{Z_b}{r_{\mathrm{amp}}}p_{\mathrm{herald}}
 \leq\frac{Z_+}{r_0}
       (\widehat\alpha_{\mathrm{herald}}+t)^2
 =\bar W
\]
on the joint confidence event. If $W_b\leq\eps/4$, then $r_{\mathrm{amp}}\leq1$ and $Z_b\geq Z_-$ give
\[
 \sqrt{\bar W}
 \leq\frac{\sqrt\eps}{\sqrt{r_0}}
 \left(\frac12\sqrt{\frac{Z_+}{Z_-}}
       +2t\sqrt{\frac{Z_+}{\eps}}\right).
\]
The chosen parameters satisfy the stronger error budget
\[
 \frac12\sqrt{\frac{Z_+}{Z_-}}
       +4t\sqrt{\frac{Z_+}{\eps}}
 \leq\frac8{15}+\frac14
 =\frac{47}{60}<\sqrt{r_0}.
\]
This proves acceptance; using $4t$ in place of $2t$ leaves the implementation-error margin used in Appendix~\ref{app:finite}. The first estimate and the conditional second estimate have failure probabilities at most $\beta/2$ each, so their joint failure probability is at most $\beta$.

The first estimate costs $\widetilde O(T_X\sqrt{K/\eps})$. The second uses $\widetilde O(\sqrt{Z_+/\eps})$ complete circuit calls, each costing $O(T_X\sqrt{K/Z_-}+T_{\rm inner})$. By~\eqref{eq:normalizer-bracket}, their total work is
\[
 \widetilde O\!\left(T_X\sqrt{K/\eps}
       +T_{\rm inner}\sqrt{Z_+/\eps}\right).
\]
On the first confidence event, $\sqrt{Z_+}\leq\sqrt{Z_b}+2e$, proving~\eqref{eq:rejection-cost}. Since $Z_+\leq K$ and~\eqref{eq:normalizer-bracket} hold on every continuing outcome, the unconditional work bound follows as well.
\end{proof}

For classical access to the same original law, an original outer draw followed by a Bernoulli trial with success probability $G_b(x)/K$ yields a weight observation of mean $Z_b/K$. For the empirical mean $\widehat p$ of $n$ independent observations, the binomial Chernoff bounds give
\[
 \Prb\!\left(\left|\sqrt{K\widehat p}-\sqrt{Z_b}\right|>e\right)
 \leq 2\exp(-ne^2/K).
\]
Thus $n=O((K/\eps)\log(1/\beta))$ observations yield the same bracket with $\widehat z=\sqrt{K\widehat p}$ and failure probability at most $\beta/3$. If $Z_+\leq\eps$, accept. Otherwise sample $\widetilde p_b$ by rejection with acceptance probability $G_b(x)/K$ and generate fresh conditional samples at accepted states.

Using $a=\chi_b/D_b$ from~\eqref{eq:normalized-testing}, apply Theorem~\ref{thm:classical} to the source $a/\sqrt8$ at threshold $\eps/(4Z_+)$. Its squared conditional-mean average is
\[
 \E_{\widetilde p_b}\!\left[(\E[a/\sqrt8\mid X])^2\right]
 =\frac{W_b}{8Z_b}.
\]
On the bracket event, $Z_+/Z_b\leq256/225<2$ implies
\[
 \begin{aligned}
 W_b\leq\eps/4&\ \Longrightarrow\
   \frac{W_b}{8Z_b}\leq\frac{\eps}{16Z_+},\\
 W_b\geq2\eps&\ \Longrightarrow\
   \frac{W_b}{8Z_b}\geq\frac{\eps}{4Z_+}.
 \end{aligned}
\]
Confidence amplification reduces the tester's failure probability to $\beta/3$ using $\widetilde O(Z_+/\eps)$ accepted outer draws and conditional samples. Cap the total rejection attempts at $\widetilde O(K/\eps)$ and reject if the cap is reached. On the bracket event, the lower acceptance probability $Z_-/K$ and~\eqref{eq:normalizer-bracket} allow the cap to be chosen so that its failure probability is at most $\beta/3$, by a binomial tail bound. The three failure budgets give error at most $\beta$ for~\eqref{eq:promise}. Finally, $\sqrt{Z_+}\leq\sqrt{Z_b}+2e$ on the bracket event gives the work bound~\eqref{eq:classical-rejection-work}.

The corresponding oracle lower bounds follow from two separate constructions. For the outer term, take $X\in\{0,1\}$ with unknown probability $\lambda\in\{0,2\eps/K\}$ of label one, where $0<\eps\leq K/8$. Classical access supplies independent label samples; quantum access supplies the corresponding unknown real rotation, its inverse, and controlled versions. Set $w=1$, $b=K$, $s=-1$, $\Phi(x)=K(2x-1)$, and $D_b=2K$. Then $G_b=Z_b=K$ and $W_b=L_s=K\lambda$. Coupling the classical observations until the first label one gives an $\Omega(K/\eps)$ sample lower bound. The two oracle rotations differ by $O(\sqrt{\eps/K})$ in operator norm, so the hybrid argument in Appendix~\ref{app:noise-proof} gives an $\Omega(\sqrt{K/\eps})$ quantum query lower bound. Source evaluation is deterministic in this family.

For the inner term, the one-state family in Theorem~\ref{thm:noisy} has trivial outer preparation and query complexities $\Theta(\sqrt{Z_b/\eps})$ quantumly and $\Theta(Z_b/\eps)$ classically. The outer- and inner-source constructions give the corresponding worst-case cost lower bounds.

\subsection{Common-access query complexity}
\label{app:query-proof}

\begin{proof}[Proof of Theorem~\ref{thm:query-optimal}]
For the upper bound, Theorem~\ref{thm:projection} provides a
certificate circuit with success probability $W_b/Z_b$.
By Lemma~\ref{lem:amplitude}, using
$O(\sqrt{Z_b/\eps})$ complete circuit calls, one obtains
$\widehat\alpha\in[0,1]$ satisfying
\[
 \left|\widehat\alpha-\sqrt{W_b/Z_b}\right|
 \leq\frac14\sqrt{\eps/Z_b}
\]
with probability at least $2/3$.
Reject when $\widehat\alpha\geq\sqrt{\eps/Z_b}$ and accept
otherwise. On the estimation event,
\[
 \begin{aligned}
 W_b\leq\eps/4
 &\quad\Longrightarrow\quad
 \widehat\alpha
 \leq\frac34\sqrt{\eps/Z_b}
 <\sqrt{\eps/Z_b},\\
 W_b\geq2\eps
 &\quad\Longrightarrow\quad
 \widehat\alpha
 \geq\left(\sqrt2-\frac14\right)\sqrt{\eps/Z_b}
 >\sqrt{\eps/Z_b}.
 \end{aligned}
\]
This proves the upper bound.

For the lower bounds, fix the value $Z_b>0$ to be realized, and let $N$ be
the largest power of two not exceeding $Z_b/(2\eps)$. Then
\[
 \frac{Z_b}{4\eps}<N\leq\frac{Z_b}{2\eps},
 \qquad N\geq2.
\]
Let $f:\{1,\ldots,N\}\to\{0,1\}$ be an unknown function,
promised to be identically zero or to equal one at exactly
one state. Give $X$ the uniform law on $\{1,\ldots,N\}$,
and define a source with no inner randomness by
\[
 s=-1,\qquad
 w=1,\qquad
 b=Z_b,\qquad
 D_b=2Z_b,\qquad
 \Phi(x)=Z_b(2f(x)-1).
\]
These choices give
\[
 m(x)=\Phi(x),\qquad
 \chi_b(x)=2Z_bf(x),\qquad
 G_b(x)=Z_b.
\]
Hence $D_b$ is valid, the normalizer equals the prescribed $Z_b$, and
$\widetilde p_b$ is the same uniform law for every $f$.
The outer preparation is independent of $f$.
Since $|m(x)|=b(x)=Z_b$,
\[
 W_b=L_s=\frac{Z_b}{N}\sum_{x=1}^{N}f(x).
\]
The unmarked source has $W_b=0$, whereas a source with one
marked state has $W_b=Z_b/N\geq2\eps$. Thus the two search
cases satisfy the two sides of \eqref{eq:promise}, with
zero certificate slack and the same public certificate data.

Every source-dependent operation supplied to the quantum
algorithm, including its controlled version and inverse, can
be implemented with a constant number of queries to the
value oracle for $f$. The outer preparation and the remaining
operations are independent of $f$. A certificate tester
therefore distinguishes the unmarked input from an input
with one unknown mark with only a constant-factor change
in query count. The quantum search lower bound
\cite{bennett} gives
\[
 \Omega(\sqrt N)=\Omega(\sqrt{Z_b/\eps}).
\]

For the classical lower bound, allow the stronger access
model in which any state may be queried directly.
Couple the algorithm's randomness on the unmarked input and
an input with a uniformly located mark. With at most $k$
queries, their transcripts can differ only if the mark is
among the states queried along the unmarked execution,
an event of probability at most $k/N$.
Error at most $1/3$ on every input requires the rejection
probabilities in the two cases to differ by at least $1/3$.
Consequently $k/N\geq1/3$, proving an $\Omega(N)$ lower bound.

Conversely, draw $\lceil N\log 3\rceil$ independent uniform
outer states, evaluate the source once at each, and reject
if any evaluation reveals a mark. The unmarked source is
always accepted. With one marked state, the probability
of missing it is at most
\[
 \left(1-\frac1N\right)^{\lceil N\log 3\rceil}
 \leq\frac13.
\]
This uses $O(N)$ outer draws and conditional-source queries
under the original sampling access. The classical complexity
on the constructed family is therefore
$\Theta(N)=\Theta(Z_b/\eps)$.
\end{proof}

For the general source class, the multiscale classical upper bound follows from the following construction.
\phantomsection\label{app:classical-proof}

\begin{proof}[Proof of Theorem~\ref{thm:classical}]
Let $X$ have the outer law specified in the theorem, and retain
$\mu(x)=\E[a\mid X=x]$ and
$p_{\mathrm{cert}}=\E[\mu(X)^2]$.
For the certificate problem in \eqref{eq:normalized-testing},
this outer law is $\widetilde p_b$.
Fix $0<\delta\leq1/4$ and an absolute constant
$C_{\mathrm{alg}}\geq2\cdot16^2$, independent of $\delta$
and the source law.

Use geometric thresholds $\theta_l$, with $N_l$ outer draws
at level $l$ and $N_{\rm out}$ outer draws in total:
\begin{equation}
 \begin{aligned}
 N_{\mathrm{scale}}
   &=\left\lceil
      \log_2(C_{\mathrm{alg}}/\delta)
     \right\rceil,
 &\qquad
 \theta_l
   &=2^{-l/2},\\
 N_l
   &=\left\lceil
      C_{\mathrm{alg}}\theta_l^2/\delta
     \right\rceil,
 &\qquad
 N_{\rm out}
   &=\sum_{l=1}^{N_{\mathrm{scale}}}N_l,
 \end{aligned}
 \label{eq:multiscale-schedule}
\end{equation}
where $l=1,\ldots,N_{\mathrm{scale}}$.
At level $l$, draw outer states
$X_{l,1},\ldots,X_{l,N_l}$.
At each state $X_{l,i}$, take
\begin{equation}
 n_l
 =
 \left\lceil
 C_{\mathrm{alg}}\theta_l^{-2}\log(24N_{\rm out})
 \right\rceil
 \label{eq:inner-schedule}
\end{equation}
conditional samples of $a$, and denote their average by
$\widehat\mu_{l,i}$.
All outer draws are independent; conditional on these draws,
all samples in all batches are independent.
Define
\begin{equation}
 T_{\mathrm{stat}}
 =
 \sum_{l=1}^{N_{\mathrm{scale}}}
 \frac{\theta_l^2}{N_l}
 \sum_{i=1}^{N_l}
 \ind_{\{|\widehat\mu_{l,i}|\geq\theta_l\}}.
 \label{eq:multiscale-statistic}
\end{equation}
The tester accepts if $T_{\mathrm{stat}}<7\delta/10$ and
rejects otherwise. All sample counts are fixed before sampling.

Since $a\in[-1,1]$, Hoeffding's inequality and
\eqref{eq:inner-schedule} give
\[
 \begin{aligned}
 &\Prb\!\left(
  |\widehat\mu_{l,i}-\mu(X_{l,i})|>\frac{\theta_l}{16}
  \,\middle|\,X_{l,i}
 \right)\\
 &\qquad\leq
 2\exp\!\left(
   -\frac{n_l\theta_l^2}{2\cdot16^2}
 \right)
 \leq\frac{1}{12N_{\rm out}}.
 \end{aligned}
\]
Consequently, for every $l$ and $i$,
\[
 \begin{aligned}
 \Prb\!\left(|\mu(X)|\geq\frac{17\theta_l}{16}\right)
 -\frac{1}{12N_{\rm out}}
 &\leq
 \Prb\!\left(|\widehat\mu_{l,i}|\geq\theta_l\right)\\
 &\leq
 \Prb\!\left(|\mu(X)|\geq\frac{15\theta_l}{16}\right)
 +\frac{1}{12N_{\rm out}}.
 \end{aligned}
\]
The contribution of these additive errors to
$\E T_{\mathrm{stat}}$ is bounded by
\[
 \frac{1}{12N_{\rm out}}
 \sum_{l=1}^{N_{\mathrm{scale}}}\theta_l^2
 \leq
 \frac{\delta}{12C_{\mathrm{alg}}},
\]
because
$N_{\rm out}\geq
(C_{\mathrm{alg}}/\delta)
\sum_{l=1}^{N_{\mathrm{scale}}}\theta_l^2$.

Summing the geometric tail from the first threshold not
exceeding $u$ gives
\[
 u^2-\theta_{N_{\mathrm{scale}}}^2
 \leq
 \sum_{l=1}^{N_{\mathrm{scale}}}
 \theta_l^2\ind_{\{u\geq\theta_l\}}
 \leq2u^2,
 \qquad 0\leq u\leq1.
\]
If $u$ lies below the smallest threshold, the sum is zero
and the same bounds hold. The upper bound also holds for
every $u\geq0$.
Applying these bounds to $16|\mu(X)|/17$ and
$16|\mu(X)|/15$, respectively, yields
\[
 \begin{aligned}
 \E T_{\mathrm{stat}}
 &\geq
 \left(\frac{16}{17}\right)^2p_{\mathrm{cert}}
 -\theta_{N_{\mathrm{scale}}}^2
 -\frac{\delta}{12C_{\mathrm{alg}}},\\
 \E T_{\mathrm{stat}}
 &\leq
 2\left(\frac{16}{15}\right)^2p_{\mathrm{cert}}
 +\frac{\delta}{12C_{\mathrm{alg}}}.
 \end{aligned}
\]
The lower bound is applicable because $|\mu(X)|\leq1$.
Using
$\theta_{N_{\mathrm{scale}}}^2
 \leq\delta/C_{\mathrm{alg}}$
and the chosen lower bound on $C_{\mathrm{alg}}$, we obtain
\begin{equation}
 \begin{aligned}
 p_{\mathrm{cert}}\leq\delta/4
 &\quad\Longrightarrow\quad
 \E T_{\mathrm{stat}}<\frac35\delta,\\
 p_{\mathrm{cert}}\geq\delta
 &\quad\Longrightarrow\quad
 \E T_{\mathrm{stat}}>\frac45\delta.
 \end{aligned}
 \label{eq:multiscale-separation}
\end{equation}

The indicators in \eqref{eq:multiscale-statistic} are
independent across $(l,i)$ and identically distributed
within each level. Since
$\theta_l^2/N_l\leq\delta/C_{\mathrm{alg}}$,
their Bernoulli variances imply
\begin{equation}
 \begin{aligned}
 \Var(T_{\mathrm{stat}})
 &\leq
 \sum_{l=1}^{N_{\mathrm{scale}}}
 \frac{\theta_l^4}{N_l}
 \Prb\!\left(|\widehat\mu_{l,1}|\geq\theta_l\right)\\
 &\leq
 \frac{\delta}{C_{\mathrm{alg}}}
 \E T_{\mathrm{stat}}.
 \end{aligned}
 \label{eq:multiscale-variance}
\end{equation}
Under $p_{\mathrm{cert}}\leq\delta/4$, Chebyshev's inequality
and \eqref{eq:multiscale-separation} therefore give
\[
 \Prb\!\left(
 T_{\mathrm{stat}}\geq\frac{7\delta}{10}
 \right)
 \leq
 \frac{
   \delta\,\E T_{\mathrm{stat}}
 }{
   C_{\mathrm{alg}}
   (7\delta/10-\E T_{\mathrm{stat}})^2
 }
 \leq\frac{60}{C_{\mathrm{alg}}}.
\]
Under $p_{\mathrm{cert}}\geq\delta$, the same argument gives
\[
 \Prb\!\left(
 T_{\mathrm{stat}}<\frac{7\delta}{10}
 \right)
 \leq
 \frac{
   \delta\,\E T_{\mathrm{stat}}
 }{
   C_{\mathrm{alg}}
   (\E T_{\mathrm{stat}}-7\delta/10)^2
 }
 \leq\frac{80}{C_{\mathrm{alg}}}.
\]
The last inequality uses that
$t\mapsto t/(t-7\delta/10)^2$ is decreasing for
$t>7\delta/10$.
Since $C_{\mathrm{alg}}\geq2\cdot16^2$,
both error probabilities are less than $1/3$.

The constant $C_{\mathrm{alg}}$ is fixed, so
$N_{\mathrm{scale}}=O(\log(1/\delta))$.
Moreover,
\[
 \begin{aligned}
 N_{\rm out}
 &\leq
 \frac{C_{\mathrm{alg}}}{\delta}
 \sum_{l=1}^{N_{\mathrm{scale}}}\theta_l^2
 +N_{\mathrm{scale}}\\
 &\leq
 \frac{C_{\mathrm{alg}}}{\delta}
 +N_{\mathrm{scale}}
 =O(\delta^{-1}),
 \end{aligned}
\]
and
\[
 \sum_{l=1}^{N_{\mathrm{scale}}}\theta_l^{-2}
 =
 2^{N_{\mathrm{scale}}+1}-2
 <
 \frac{4C_{\mathrm{alg}}}{\delta}.
\]
Accounting for the ceilings in both sampling schedules gives
\begin{equation}
 \begin{aligned}
 \sum_{l=1}^{N_{\mathrm{scale}}}N_ln_l
 &=
 O\!\left(
 \log(24N_{\rm out})
 \left[
   \frac{N_{\mathrm{scale}}}{\delta}
   +\sum_{l=1}^{N_{\mathrm{scale}}}\theta_l^{-2}
 \right]
 \right)\\
 &=
 O\!\left(\delta^{-1}\log^2(1/\delta)\right).
 \end{aligned}
 \label{eq:classical-total}
\end{equation}
The sample counts are deterministic, and all implied constants
are absolute and independent of the outer law and conditional
source.
\end{proof}

\subsection{Noisy sources and boundary-dependent bounds}\label{app:noise-proof}

\begin{proof}[Proof of Theorem~\ref{thm:noisy}]
The payoff-one probabilities of the two inputs are $p_0=(1-\eps/B)/2$ and
$p_1=(1+2\eps/B)/2$, with $\eps/B\leq1/8$. Direct substitution into the
quadratic certificate gives~\eqref{eq:noisy-normalization}; the loss is $m_+$.
The normalizer is common to the two inputs and reveals neither one.

For classical access, the relative entropy of one payoff observation satisfies
\[
 D_{\rm KL}(\operatorname{Ber}(p_0)\|\operatorname{Ber}(p_1))
 \leq\frac{(p_0-p_1)^2}{p_1(1-p_1)}
 \leq10\,\frac{\eps^2}{B^2}.
\]
For $n$ samples, additivity and Pinsker's inequality bound total variation by
$\sqrt{5n}\,\eps/B$. Error at most $1/3$ on both inputs requires variation at
least $1/3$, hence $n\geq B^2/(45\eps^2)$. A bounded adaptive procedure can be
padded to $n$ samples. Hoeffding's inequality gives the matching upper bound by
estimating $m$ and thresholding at $\eps/2$.

For quantum access, take the real two-dimensional rotation with angle
$\theta(t)=\arcsin\sqrt{(1+t)/2}$ for $t=m/B$. On $[-\eps/B,2\eps/B]$,
\[
 \theta'(t)=\frac1{2\sqrt{1-t^2}},\qquad
 \|U_{2\eps}-U_{-\eps}\|
 \leq|\theta(2\eps/B)-\theta(-\eps/B)|\leq\frac{2\eps}{B}.
\]
The same norm bound holds for inverses and controlled calls. Purify any
$Q$-query algorithm. A telescoping hybrid changes its final vector by at most
$2Q\eps/B$, so its output trace distance is at most $2Q\eps/B$. Bounded-error
distinction requires $Q\geq B/(6\eps)$. Amplitude estimation estimates $p_m$ to
accuracy $O(\eps/B)$ with $O(B/\eps)$ calls, giving the matching upper bound;
Theorem~\ref{thm:projection}, with~\eqref{eq:noisy-normalization}, attains it
directly.
\end{proof}

\phantomsection\label{app:masked-boundary}
\begin{proof}[Proof of Proposition~\ref{prop:masked-boundary}]
On $\mathcal D^c$, the fit guarantee gives $sm\geq sF-h>0$,
so $\ell_s(m)=0$. The masked certificate identity therefore yields
\[
 W_{b,\mathcal D}-L_s
 =\E\frac{\ind_{\mathcal D}(|m|-b)^2}{4b}
 \leq\frac{h^2}{4}\E\frac{\ind_{\mathcal D}}{b}
 \leq\frac{h^2}{B^2}Z_{b,\mathcal D},
\]
where $||m|-b|\leq h$ follows as in
Proposition~\ref{prop:boundary}. Restricting a nonnegative
integrand also gives $W_{b,\mathcal D}\leq W_b$.

Since $h\leq b\leq B$,
$(B+b)^2/(4b)\leq B^2/b$. Thus the contribution to
$Z_{b,\mathcal D}$ from $\{|F|\leq2h\}$ is at most
\[
 \frac{B^2}{h}\Prb(|F|\leq2h)
 \leq 2^\kappa C B(h/B)^{\kappa-1}.
\]
On $\mathcal D\cap\{|F|>2h\}$, one has
$sF=-|F|$, $b=|F|$, and
$\ell_s(m)=-sm\geq|F|-h>|F|/2$. Consequently,
\[
 \frac{(B+b)^2}{4b}
 \leq\frac{B^2}{|F|}
 \leq\frac{2B^2}{|F|^2}\ell_s(m)
 \leq\frac{B^2}{2h^2}\ell_s(m).
\]
Taking expectations over the two regions proves
\eqref{eq:masked-boundary-normalization}.
\end{proof}

\begin{proof}[Proof of Theorem~\ref{thm:margin-rates}, case~(ii)]
First reject if
\[
 Z_{b,\mathcal D}
 >2^\kappa C B(h/B)^{\kappa-1}
   +\frac{B^2\eps}{8h^2}.
\]
The condition excludes every input with
$W_{b,\mathcal D}\leq\eps/4$, by $L_s\leq W_{b,\mathcal D}$ and
\eqref{eq:masked-boundary-normalization}.
On every remaining input,
\[
 \frac{Z_{b,\mathcal D}}{\eps}
 \leq \frac{2^\kappa C B(h/B)^{\kappa-1}}{\eps}
       +\frac{B^2}{8h^2}
 =O\!\left((B/h)^2\right).
\]
For $Z_{b,\mathcal D}/\eps\geq4$, apply the quantum or
classical common-access tester to the masked certificate.
If $Z_{b,\mathcal D}<2\eps$, acceptance is valid under the
promise because $W_{b,\mathcal D}\leq Z_{b,\mathcal D}$.
For $2\leq Z_{b,\mathcal D}/\eps<4$, a constant number of
independent outer draws, each with two independent conditional
samples of $a=\chi_b/D_b$, suffices: the product of the two
samples lies in $[-1,1]$ and has unconditional mean
$W_{b,\mathcal D}/Z_{b,\mathcal D}$, and the two promised
mean ranges have a constant gap. Quantum access implements
the same sampling procedure in a constant number of calls.
These constructions use $O(B/h)$ coherent calls or
$\widetilde O((B/h)^2)$ classical queries. Substituting the
assumed relation between $h$ and $\eps$ gives
\eqref{eq:boundary-rates}.
\end{proof}

\phantomsection\label{app:boundary-proof}
\begin{proof}[Proof of Proposition~\ref{prop:boundary-hard}]
Fix $\kappa\geq0$ and let the uncertain label have probability
$\rho=(h/B)^\kappa$. There set $F=0$, $s=-1$, $b=h$, and let
$\Phi\in\{-B,B\}$ have mean $-h/2$ or $h$. At the other label set
$F=m=\Phi=B$, $s=1$, $b=B$. Use $D_b=B+b$ throughout. For $h/B\leq t<1$,
$\Prb(|F|\leq Bt)=\rho\leq t^\kappa$; at $t=1$ both sides equal one.
Both fit errors are at most $h$.

The certain label lies outside $\mathcal D=\{sF\leq h\}$ and contributes zero
loss and zero certificate, whereas $\mathcal D$ consists of the uncertain
label. With $\eps=\rho h/4$,
\[
 L_s\in\{0,\rho h\},\qquad
 W_{b,\mathcal D}=W_b\in\{\rho h/16,\rho h\}=\{\eps/4,4\eps\},\qquad
 Z_{b,\mathcal D}=\frac{\rho(B+h)^2}{4h},
\]
so $Z_{b,\mathcal D}/\eps=(B+h)^2/h^2$ for every $\kappa\geq0$. The masked
tilted law is concentrated on the known uncertain label independently of the
input. For the unmasked certificate,
\[
 Z_b=(1-\rho)B+\frac{\rho(B+h)^2}{4h},
\]
whose tilted preparation also depends only on $B,h,\kappa$. When
$\kappa\leq1$, $\rho/(h/B)\geq1$ gives $Z_b/\eps=\Theta((B/h)^2)$, and the
tilted mass of the uncertain label is at least $1/5$.

Even granting free access to the uncertain label, its unknown mean is the
noisy pair of Theorem~\ref{thm:noisy} with accuracy parameter $h/2\leq B/8$.
Its lower bounds give $\Omega(B/h)$ coherent queries and $\Omega(B^2/h^2)$
samples, while the certain label contains no information about the input.
Theorem~\ref{thm:projection} attains the quantum bound; sampling the uncertain
label and estimating its mean attains the classical bound (if labels must first
be drawn from the tilted law, the masked tilted law selects the uncertain label
directly for all $\kappa\geq0$, and for $\kappa\leq1$ a constant number of
unmasked tilted draws finds it with constant high probability). Substituting
$\eps/B=(h/B)^{\kappa+1}/4$ gives~\eqref{eq:boundary-tight}.
\end{proof}

\section{Certification with short coherent experiments}
\label{sec:depth}

\begin{theorem}[Query--depth tradeoff]\label{thm:depth}
Under the access assumptions of Theorem~\ref{thm:projection},
let $R=Z_b/\eps\geq4$, let $d\geq1$ be an integer,
and $0<\beta<1/2$.
There is a test for \eqref{eq:promise} with error at most
$\beta$ using
\begin{equation}
 Q_d
 =
 O\!\left(
 \left[\sqrt R+\frac{R}{d}\right]\log(1/\beta)
 \right)
 \label{eq:depth-tradeoff}
\end{equation}
complete certificate-circuit calls, with
$O(\min\{d,\sqrt R\})$ calls per independent experiment.
The bound is uniform in $R,d,\beta$.
\end{theorem}

The construction in Appendix~\ref{app:depth-proof} uses
ordinary Grover iterates and independent measurements,
without controlled Grover operations or a phase-estimation
register. Its acceptance rule satisfies
\[
 \Prb\bigl(\text{accept and }W_b\geq2\eps\bigr)\leq\beta
\]
for every admissible source. Run at threshold $\eps/2$, with
$0<\eps\leq Z_b/2$, the test therefore accepts a certificate
$W_b\geq\eps$ with probability at most $\beta$, and accepts with
probability at least $1-\beta$ whenever $W_b\leq\eps/8$.

For $0<\eta<\sqrt{Z_b}$, the windowed least-squares amplitude
estimator of Erle and Koczor~\cite[Theorem~1]{erle}, applied with
angle tolerance $\eta/\sqrt{Z_b}$ and a uniform depth window capped
at $\min\{d,\lfloor\sqrt{Z_b}/\eta\rfloor\}$, estimates
$\sqrt{W_b}$ to additive error $\eta$ with failure
probability at most $\beta$, using
\[
 \widetilde O\!\left(
 \frac{\sqrt{Z_b}}{\eta}+\frac{Z_b}{d\eta^2}
 \right)
\]
complete circuit calls.
The conversion from angle error to error in $\sqrt{W_b}$
uses the 1-Lipschitz property of sine.
The same bound covers classical arithmetic work up to
logarithmic factors when observations are grouped by depth
and the grid objective is evaluated by a discrete cosine
transform.
With $\eta=\sqrt\eps/4$, this estimator can replace phase estimation in
the acceptance rule of Sec.~\ref{sec:encoding} without changing its
completeness guarantee at $W_b\leq\eps/4$.

For the noisy-payoff family of Theorem~\ref{thm:noisy},
consider sequential experiments whose query budgets are
fixed before observations are collected.
The operations within an experiment may depend on earlier
classical outcomes, but no quantum state is retained between
experiments.
Here a query is a call to the unknown payoff rotation,
its inverse, or a controlled version, and total query cost
is the sum of the predetermined budgets.

\begin{corollary}[Depth-limited noisy-payoff certification]
\label{cor:depth-noise}
With at most $d\geq1$ queries per experiment in the model
above, the minimum total query budget for distinguishing
the two inputs with error at most $1/3$ is
\begin{equation}
 Q_{\rm noise}(d)
 =
 \Theta\!\left(
 \frac B\eps+\frac{B^2}{d\eps^2}
 \right),
 \label{eq:depth-noise}
\end{equation}
uniformly over integer $d\geq1$ as $\eps/B\downarrow0$.
\end{corollary}

\subsection{Proof of Theorem~\ref{thm:depth}}
\label{app:depth-proof}

\begin{proof}
Let $\delta=1/R$.
Append an independent flag with success probability $1/4$
to the certificate preparation and require both success
conditions, giving joint success probability
$p_{\mathrm{cert}}/4$, where $p_{\mathrm{cert}}=W_b/Z_b$.
For a fixed absolute constant $C_{\mathrm{alg}}\geq128$, set
\begin{equation}
 \begin{aligned}
 n_{\mathrm G}
 &=
 \min\left\{
 d,\max\left\{
 1,\left\lfloor\frac{\sqrt R}{4}\right\rfloor
 \right\}
 \right\},\\
 \tau
 &=n_{\mathrm G}^2\delta,
 \qquad
 n=
 \left\lceil
 \frac{C_{\mathrm{alg}}}{\tau}\log\frac2\beta
 \right\rceil.
 \end{aligned}
 \label{eq:depth-schedule}
\end{equation}
Each of $n$ independent experiments chooses $t$ uniformly
from $\{0,\ldots,n_{\mathrm G}-1\}$, applies $t$ Grover
iterates after the diluted preparation, and measures success.
The test accepts if the empirical success frequency is
below $\tau/8$ and rejects otherwise.

For $\phi=\arcsin(\sqrt{p_{\mathrm{cert}}}/2)\in[0,\pi/6]$,
the success probability averaged over the random depth is
\cite{boyer}
\begin{equation}
 \begin{aligned}
 P^{\mathrm{avg}}_{n_{\mathrm G}}(\phi)
 &=
 \frac1{n_{\mathrm G}}
 \sum_{t=0}^{n_{\mathrm G}-1}\sin^2((2t+1)\phi)\\
 &=
 \frac12-
 \frac{\sin(4n_{\mathrm G}\phi)}
      {4n_{\mathrm G}\sin(2\phi)},
 \end{aligned}
 \label{eq:random-grover}
\end{equation}
with value zero at $\phi=0$.
Using $|\sin(k\phi)|\leq k\sin\phi$ for positive integers
$k$ and
$n_{\mathrm G}^{-1}\sum_{t=0}^{n_{\mathrm G}-1}(2t+1)^2
=(4n_{\mathrm G}^2-1)/3$, we obtain
\[
 p_{\mathrm{cert}}\leq\delta/4
 \quad\Longrightarrow\quad
 P^{\mathrm{avg}}_{n_{\mathrm G}}(\phi)
 \leq
 \frac{4n_{\mathrm G}^2-1}{12}p_{\mathrm{cert}}
 \leq\frac{\tau}{12}.
\]

Suppose $p_{\mathrm{cert}}\geq2\delta$.
If $n_{\mathrm G}\phi\leq\pi/4$, then
$\sin u\geq2u/\pi$ applies to every $(2t+1)\phi$.
Since $\phi^2\geq p_{\mathrm{cert}}/4$,
\[
 P^{\mathrm{avg}}_{n_{\mathrm G}}(\phi)
 \geq
 \frac{4(4n_{\mathrm G}^2-1)\phi^2}{3\pi^2}
 \geq
 \frac{n_{\mathrm G}^2p_{\mathrm{cert}}}{\pi^2}
 \geq\frac{2\tau}{\pi^2}
 >\frac{\tau}{5}.
\]
If $n_{\mathrm G}\phi>\pi/4$, concavity of sine on
$[0,\pi/3]$ gives
$\sin(2\phi)\geq3\sqrt3\,\phi/\pi$, so
\eqref{eq:random-grover} yields
\[
 P^{\mathrm{avg}}_{n_{\mathrm G}}(\phi)
 \geq
 \frac12-\frac{1}{4n_{\mathrm G}\sin(2\phi)}
 >
 \frac12-\frac{1}{3\sqrt3}
 >
 \frac{\tau}{5},
\]
where $\tau\leq1/4$ follows from
$n_{\mathrm G}^2\leq R/4$.
Thus the high case has mean success probability at least
$\tau/5$ uniformly.

The independent experiments yield Bernoulli outcomes with
common mean $P^{\mathrm{avg}}_{n_{\mathrm G}}(\phi)$.
By monotonicity of binomial tails, Bernstein's inequality
at mean $\tau/12$ and the lower-tail Chernoff bound at
mean $\tau/5$ give
\[
 \begin{aligned}
 \Prb(\text{reject})
 &\leq e^{-n\tau/112},
 &&p_{\mathrm{cert}}\leq\delta/4,\\
 \Prb(\text{accept})
 &\leq e^{-9n\tau/640},
 &&p_{\mathrm{cert}}\geq2\delta.
 \end{aligned}
\]
Both bounds are at most $e^{-n\tau/128}\leq\beta/2$.
The second holds for every source with $W_b\geq2\eps$,
establishing also the soundness of acceptance without
the promise.

Each experiment uses at most $2n_{\mathrm G}-1$ preparation
or inverse calls.
Since $n_{\mathrm G}=\Theta(\min\{d,\sqrt R\})$ uniformly
and $n_{\mathrm G}^2\leq R/4$, the total budget, including
the ceiling in $n$, is
\[
 \begin{aligned}
 O(nn_{\mathrm G})
 &=
 O\!\left(
 \frac{R}{n_{\mathrm G}}\log(2/\beta)+n_{\mathrm G}
 \right)\\
 &=
 O\!\left(
 \left[\sqrt R+\frac Rd\right]\log(1/\beta)
 \right).
 \end{aligned}
\]
The construction uses ordinary Grover iterates with
classically chosen repetition counts, requiring neither
controlled Grover operations nor phase estimation.
\end{proof}

\subsection{Proof of Corollary~\ref{cor:depth-noise}}
\label{app:depth-noise}

\begin{proof}
Let $q_j\leq d$ be the predetermined budget of experiment
$j$, and let $Q=\sum_jq_j$.
Conditional on a common classical history, experiment $j$
starts in the same state under both hypotheses.
The hybrid bound in Appendix~\ref{app:noise-proof} places
its final purifications within Euclidean distance
$2q_j\eps/B$, so the conditional measurement laws have
affinity at least $1-2q_j^2\eps^2/B^2$.
This bound is uniform over the history.

For the complete transcript laws $P_0,P_1$, summing the
conditional affinity deficits over successive transcript
prefixes and applying the total variation--affinity
inequality gives
\[
 \begin{aligned}
 \operatorname{TV}(P_0,P_1)^2
 &\leq
 2\left(1-\sum_z\sqrt{P_0(z)P_1(z)}\right)\\
 &\leq
 \frac{4\eps^2}{B^2}\sum_jq_j^2
 \leq
 \frac{4dQ\eps^2}{B^2}.
 \end{aligned}
\]
Error at most $1/3$ on both inputs requires
$\operatorname{TV}(P_0,P_1)\geq1/3$, hence
$Q\geq B^2/(36d\eps^2)$.
The unrestricted hybrid bound also gives $Q\geq B/(6\eps)$.
Together these establish the lower bound in
\eqref{eq:depth-noise}.

For the upper bound, the noisy-payoff family satisfies
$R=(B+\eps)^2/(4\eps^2)=\Theta((B/\eps)^2)$.
Each complete certificate call uses a constant number of
primitive payoff-rotation queries.
For sufficiently large $d$, a constant-factor reduction
of the depth parameter in Theorem~\ref{thm:depth} therefore
ensures at most $d$ primitive queries per experiment and
total budget
\[
 O\!\left(\sqrt R+\frac Rd\right)
 =
 O\!\left(\frac B\eps+\frac{B^2}{d\eps^2}\right).
\]
For the remaining bounded values of $d$, independent payoff
sampling uses one query per experiment and
$O(B^2/\eps^2)$ queries in total, which satisfies the same
bound.
Both constructions retain only classical information
between experiments; charging each experiment its
predetermined maximum budget preserves these orders.
\end{proof}

\section{A sharper stopping certificate}\label{sec:dual}
The martingale dual~\cite{rogers,haughkogan} can sharpen the defect sum by avoiding charges at incompatible exercise dates. For $I_j^\pi=\ind_{\{s_j=1\}}$, $j<H$, define the pathwise defect
\begin{equation}
 \Delta_\pi=\max_{0\leq t\leq H}
 \left\{\sum_{j<t}(1-I_j^\pi)m_j-I_t^\pi m_t\right\},
 \label{eq:dual-defect}
\end{equation}
with the convention $I_H^\pi m_H:=0$. All date-$j$ state functions in this expression are evaluated at $X_j$ on the same full path. For fixed predictors $\widehat C_j\in[0,M]$, let $\widehat\Delta_\pi$ be the same functional with $m_j$ replaced by $\widehat C_j-g_j$ for $j<H$, keeping the policy indicators and terminal convention unchanged.

\begin{theorem}[Stopping refinement and surrogate stability]\label{thm:dual-refinement}
Under the assumptions of Theorem~\ref{thm:policy},
\begin{equation}
 0\leq J^*-J^\pi\leq \E\Delta_\pi
 \leq\sum_{j=0}^{H-1}\E d_j\leq W_\Sigma.
 \label{eq:dual-chain}
\end{equation}
The following bounds hold pathwise:
\begin{equation}
 \begin{gathered}
 0\leq \Delta_\pi\leq\sum_{j=0}^{H-1}d_j,
 \qquad 0\leq\widehat\Delta_\pi\leq HM,\\
 |\Delta_\pi-\widehat\Delta_\pi|
 \leq\sum_{j=0}^{H-1}|C_j^\pi-\widehat C_j|.
 \end{gathered}
 \label{eq:dual-stability}
\end{equation}
Consequently,
\begin{equation}
 J^*-J^\pi
 \leq\E\widehat\Delta_\pi+
 \sum_{j=0}^{H-1}
 \|C_j^\pi-\widehat C_j\|_{L^2(p_j)}.
 \label{eq:dual-implementable}
\end{equation}
\end{theorem}
\begin{proof}
Let $\mathcal F_t=\sigma(X_0,\ldots,X_t)$ and define
\[
 M_0^\pi=0,\qquad
 M_t^\pi=\sum_{j<t}
 \bigl(V_{j+1}^\pi(X_{j+1})-C_j^\pi(X_j)\bigr).
\]
The Markov property gives
$\E[V_{j+1}^\pi(X_{j+1})\mid\mathcal F_j]=C_j^\pi(X_j)$.
Thus $M^\pi$ is a martingale, and $|M_t^\pi|\leq HM$.
For every $\mathcal F_t$-stopping time $\tau\leq H$, optional sampling gives $\E M_\tau^\pi=0$. It follows that
\[
 J^*=\sup_{\tau\leq H}
 \E\bigl[g_\tau(X_\tau)-M_\tau^\pi\bigr]
 \leq\E\max_{0\leq t\leq H}
 \bigl\{g_t(X_t)-M_t^\pi\bigr\}.
\]
The identities $C_j^\pi-V_j^\pi=(1-I_j^\pi)m_j$ for $j<H$ and $V_H^\pi=g_H$ give
\[
 \begin{aligned}
 g_t(X_t)-M_t^\pi-V_0^\pi(X_0)
 &=\sum_{j<t}(C_j^\pi-V_j^\pi)(X_j)
   +g_t(X_t)-V_t^\pi(X_t)\\
 &=\sum_{j<t}(1-I_j^\pi)m_j-I_t^\pi m_t.
 \end{aligned}
\]
Taking maxima and expectations yields $J^*-J^\pi\leq \E\Delta_\pi$.

At the first exercise date of $\pi$, every term in the corresponding candidate in~\eqref{eq:dual-defect} is zero. This remains true under surrogate substitution, including at $H$ under the terminal convention. Hence $\Delta_\pi,\widehat\Delta_\pi\geq0$. For $j<H$,
\[
 d_j=(1-I_j^\pi)(m_j)_++I_j^\pi(-m_j)_+.
\]
Each candidate contains at most one term from each date, either $(1-I_j^\pi)m_j$ or $-I_j^\pi m_j$, and each is bounded above by $d_j$. Therefore $\Delta_\pi\leq\sum_{j=0}^{H-1}d_j$. Together with Theorem~\ref{thm:policy}, this proves~\eqref{eq:dual-chain}. The terminal convention leaves at most $H$ terms in each surrogate candidate. Since $|\widehat C_j-g_j|\leq M$, we also have $\widehat\Delta_\pi\leq HM$.

With the policy indicators fixed, the coefficient of each $m_j$ in any candidate belongs to $\{-1,0,1\}$. Surrogate substitution therefore changes each candidate, and hence their maximum, by at most $\sum_{j=0}^{H-1}|C_j^\pi-\widehat C_j|$ in absolute value. This completes~\eqref{eq:dual-stability}. Taking expectations and applying Cauchy--Schwarz under each probability law $p_j$ gives
\[
 \begin{aligned}
 J^*-J^\pi
 &\leq\E\widehat\Delta_\pi+
       \sum_{j=0}^{H-1}\E|C_j^\pi-\widehat C_j|\\
 &\leq\E\widehat\Delta_\pi+
       \sum_{j=0}^{H-1}
       \|C_j^\pi-\widehat C_j\|_{L^2(p_j)},
 \end{aligned}
\]
proving~\eqref{eq:dual-implementable}.
\end{proof}

For the same fixed predictors, write $e_j=C_j^\pi-\widehat C_j$,
$j<H$, and define
\begin{equation}
 \Gamma_\pi
 =\min\left\{
 \begin{aligned}
 &\sum_{j=0}^{H-1}\|e_j\|_{L^2(p_j)},\\
 &\sum_{j=0}^{H-1}
   \sqrt{\E(1-I_j^\pi)\,\E[(1-I_j^\pi)e_j^2]}
   +\left(\sum_{j=0}^{H-1}\E[I_j^\pi e_j^2]\right)^{1/2}
 \end{aligned}
 \right\}.
 \label{eq:dual-action-correction}
\end{equation}
All expectations use the unconditional full-process marginals.

\begin{corollary}[Action-dependent surrogate correction]
\label{cor:dual-action}
Under the assumptions of Theorem~\ref{thm:dual-refinement},
\begin{equation}
 \begin{aligned}
 \E\Delta_\pi&\leq\E\widehat\Delta_\pi+\Gamma_\pi,\\
 0\leq J^*-J^\pi
 &\leq\min\{W_\Sigma,\ \E\widehat\Delta_\pi+\Gamma_\pi\}.
 \end{aligned}
 \label{eq:dual-action-bound}
\end{equation}
\end{corollary}

\begin{proof}
The policy indicators are unchanged by surrogate substitution.
The difference of two maxima is bounded above by the maximum
of their differences. Hence, pathwise,
\begin{equation}
 \begin{aligned}
 \Delta_\pi-\widehat\Delta_\pi
 &\leq\max_{0\leq t\leq H}
   \left\{\sum_{j<t}(1-I_j^\pi)e_j-I_t^\pi e_t\right\}\\
 &\leq\sum_{j=0}^{H-1}(1-I_j^\pi)(e_j)_+
       +\max_{0\leq j<H}I_j^\pi(-e_j)_+,
 \end{aligned}
 \label{eq:dual-action-pathwise}
\end{equation}
with $I_H^\pi e_H:=0$.
For each date, Cauchy--Schwarz gives
\[
 \E[(1-I_j^\pi)(e_j)_+]
 \leq
 \sqrt{\E(1-I_j^\pi)\,\E[(1-I_j^\pi)e_j^2]}.
\]
For the endpoint term, the pointwise bound by the Euclidean norm
and Cauchy--Schwarz under the full-path law yield
\[
 \E\max_{0\leq j<H}I_j^\pi(-e_j)_+
 \leq\E\left(\sum_{j=0}^{H-1}I_j^\pi e_j^2\right)^{1/2}
 \leq\left(\sum_{j=0}^{H-1}\E[I_j^\pi e_j^2]\right)^{1/2}.
\]
Taking expectations in~\eqref{eq:dual-action-pathwise} proves the
bound using the second expression in
\eqref{eq:dual-action-correction}.
The stability inequality~\eqref{eq:dual-stability} gives
\[
 \E\Delta_\pi-\E\widehat\Delta_\pi
 \leq\sum_{j=0}^{H-1}\E|e_j|
 \leq\sum_{j=0}^{H-1}\|e_j\|_{L^2(p_j)}.
\]
Taking the smaller correction and using~\eqref{eq:dual-chain}
proves~\eqref{eq:dual-action-bound}.
\end{proof}

In the deterministic $(1,0,2)$ example of Sec.~\ref{sec:stopping}, $\E\Delta_\pi=1$ equals the policy gap, whereas $\sum_j\E d_j=2$. In its $(3,0,2)$ variant, $\E\Delta_\pi=0$ and the defect sum remains $2$.

For each $j<H$, the forced-continuation source
$P_j^\pi-\widehat C_j(X_j)$ lies in $[-M,M]$ and has conditional
mean $e_j(X_j)$. Under the reversible access assumptions of
Sec.~\ref{sec:stopping}, apply the conditional projection
construction in the proof of Theorem~\ref{thm:projection},
with the source divided by $M$.
With no action restriction, with an exercise restriction, and
with a uniform date and a continuation restriction, respectively,
the success probabilities are
\begin{equation}
 \frac{\E[e_j^2]}{M^2},\qquad
 \frac{\E[(1-I_j^\pi)e_j^2]}{M^2},\qquad
 \frac{\sum_{j=0}^{H-1}\E[I_j^\pi e_j^2]}{HM^2}.
 \label{eq:dual-correction-probabilities}
\end{equation}
The first two circuits prepare $p_j$; the last prepares
$(j,x)$ with probability $p_j(x)/H$.
The success projector additionally checks the required action,
and the joint circuit retains the date label.
The factors $\sqrt{\E(1-I_j^\pi)}$ require only outer preparation
and evaluation of the policy indicator.

For $0<\eta<M$ and failure probability $\beta\in(0,1/2)$
per estimate, Lemma~\ref{lem:amplitude} estimates
$\|e_j\|_{L^2(p_j)}$ or
$\sqrt{\E[(1-I_j^\pi)e_j^2]}$ to additive error $\eta$ using
$O((M/\eta)\log(1/\beta))$ complete datewise calls.
It estimates
$\bigl(\sum_{j=0}^{H-1}\E[I_j^\pi e_j^2]\bigr)^{1/2}$
to the same error using
$O((M\sqrt H/\eta)\log(1/\beta))$ complete joint calls.
Pooling combines the datewise squared errors in a joint expectation. Each joint
call executes the full required continuation rollout, including state
preparation, source evaluation, uncomputation, reflections, and controlled
operations.

The surrogate $\widehat\Delta_\pi\in[0,HM]$ is evaluated on full paths.
Simultaneous nonnegative upper confidence bounds for its expectation
and all factors entering~\eqref{eq:dual-action-correction} give
an upper bound on $\E\widehat\Delta_\pi+\Gamma_\pi$.
The minimum of this bound and $\bar W_\Sigma$ may replace
$\bar W_\Sigma$ in~\eqref{eq:policy-interval} on that joint event.
The interval's failure probability is at most the sum of the
failure budgets for all bounds used, including policy valuation,
the original certificate and any statistical mask guarantees.
Implementation errors enter each amplitude estimate as in
Appendix~\ref{app:finite}.

\section{Numerical implementation and supporting evidence}
\label{app:repro}

\subsection{Shared implementation and common-access validation}
\label{app:quantum-implementation}

QPE supplies the estimation procedure, and QuAIRKit implements the
corresponding finite-source and conditional-projection circuits. The
simulations use QuAIRKit version 0.5.1~\cite{quairkit} on CPU with \texttt{complex128}; the
finite-source probability laws and projection relations are those specified by
the model. The portfolio and Bermudan reference quantities are evaluated by
finite-state summation and complete-path enumeration.

The conditional-projection and generic-mean circuits use the same canonical-QPE
schedule and median estimator. Holding the source, confidence rule, and
estimation schedule fixed makes the work difference attributable to the phase
resolution required by the two encodings. The common-access and unequal-cost
benchmarks use the canonical-QPE probability model with the schedules specified
in the corresponding query and cost comparisons. The original-scenario
benchmark implements the normalization-learning and heralded-preparation
construction, with priced work separated into normalization, preparation, and
certification components.

\FloatBarrier

\phantomsection
\label{app:me1-details}

The common-access benchmark separates two classical roles. The finite-family
procedure $\texttt{C\_NP\_EXACT}$ provides the reference schedule used in the
finite-cost comparison, whereas $\texttt{C\_MS}$ implements the
general-source guarantee of Theorem~\ref{thm:classical}. The quantum procedure
$\texttt{Q\_CP\_QPE}$ uses the same promise inputs and confidence target. Table
\ref{tab:me1-error-summary} reports the observed LOW/HIGH decisions over
$42$ source--input instances with $1{,}000$ repetitions per instance. For a
zero-error group, the two-sided 95\% Clopper--Pearson upper endpoint is
$0.00368$.

\begin{table}[htbp]
\centering
\caption{LOW/HIGH decisions of the quantum tester
$\texttt{Q\_CP\_QPE}$, the finite-family classical comparator
$\texttt{C\_NP\_EXACT}$ and the general-source multiscale classical tester
$\texttt{C\_MS}$, over $42$ source--input instances with $1{,}000$
trials each. The last column is the largest error count in a single
instance.}
\label{tab:me1-error-summary}
\begin{tabular}{lrrr}
\toprule
Method & Trials & Total errors & Maximum group error\\
\midrule
$\texttt{Q\_CP\_QPE}$ & $42{,}000$ & $0$ & $0/1{,}000$\\
$\texttt{C\_NP\_EXACT}$ & $42{,}000$ & $2{,}067$ & $67/1{,}000$\\
$\texttt{C\_MS}$ & $42{,}000$ & $0$ & $0/1{,}000$\\
\bottomrule
\end{tabular}
\end{table}

\begin{figure}[htbp]
\centering
\IfFileExists{figures/fig_price_primary.png}{%
  \includegraphics[width=0.92\linewidth]{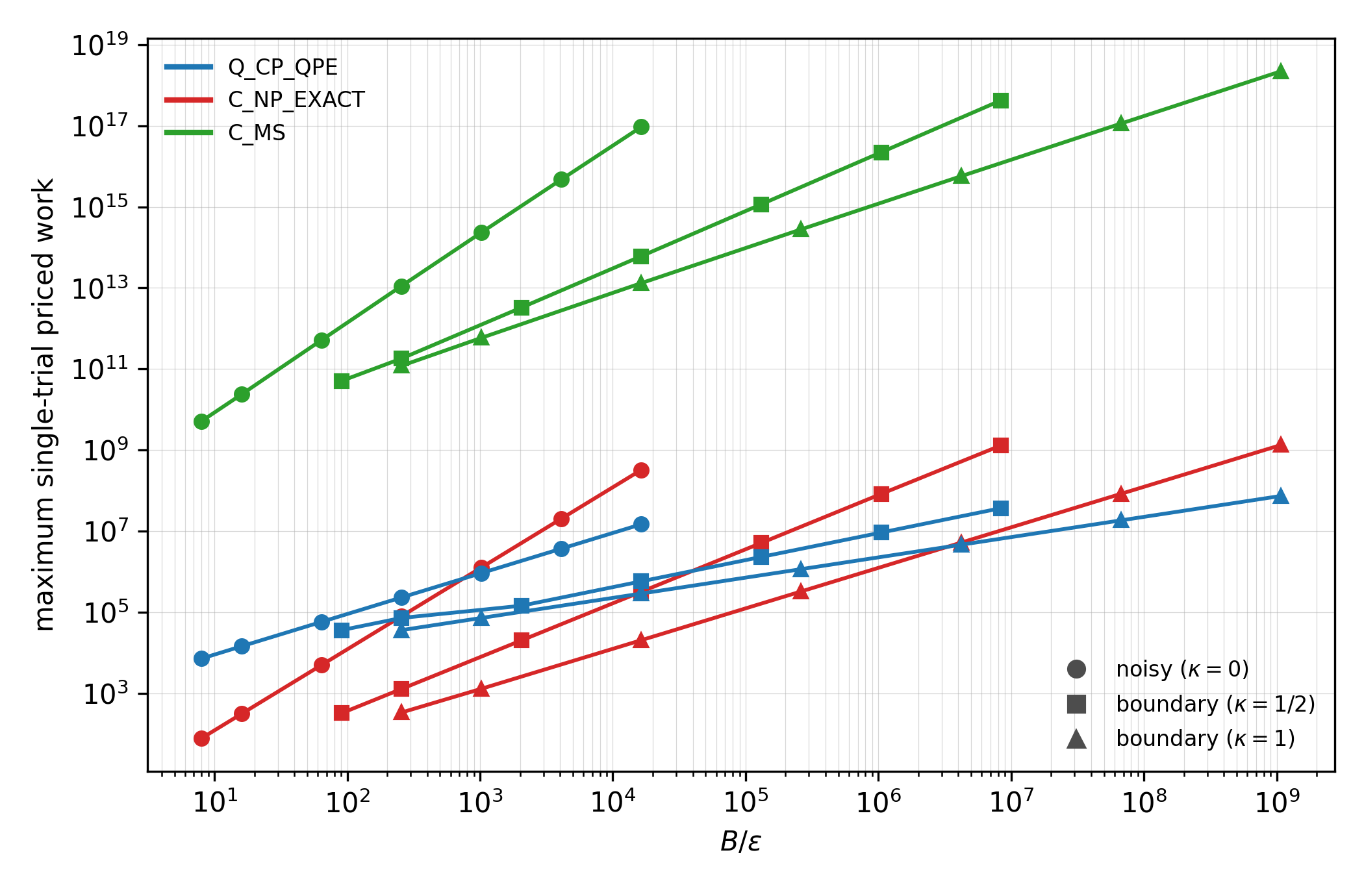}%
}{%
  \framebox{\parbox{0.85\linewidth}{\centering\vspace{2cm}
  \textbf{Figure 5 Placeholder (\texttt{figures/fig\_price\_primary.png})}\\
  \small\textit{Automatically loads the image when compiled with the \texttt{figures/} directory.}
  \vspace{2cm}}}%
}
\caption{Maximum single-trial priced work vs tolerance $\eps$ for
$\texttt{Q\_CP\_QPE}$, the finite-family comparator $\texttt{C\_NP\_EXACT}$
and the general-source multiscale tester $\texttt{C\_MS}$ on the noisy family
($\kappa=0$) and the boundary families with $\kappa=1/2$ and $\kappa=1$, on
logarithmic axes. The quantum advantage grows as the tolerance decreases and
is largest against the general-source tester.}
\label{fig:me1-price-primary}
\end{figure}

Figure~\ref{fig:me1-price-primary} shows the priced work of
$\texttt{Q\_CP\_QPE}$, $\texttt{C\_NP\_EXACT}$ and the general-source tester
$\texttt{C\_MS}$ across the precision grid.

\FloatBarrier

\subsection{Financial certificate and stopping-policy validation}
\label{app:bermudan-numerics}

The datewise decomposition localizes the degree-three certificate slack at the
late continuation boundary: dates five through seven contribute $88.7\%$ of
the local-defect term and $98.8\%$ of the magnitude slack. The exact reference
uses the $285$ date--state pairs and $204$ nonterminal certificate nodes of the
eight-step lattice, with unconditional full-process marginals and all
$4^8=65{,}536$ paths. The structural mask removes the zero-defect states
$\{s_j=1,g_j=0\}$ and $\{s_j=-1,g_j=110\}$, so the policy-loss target is
preserved.

\begin{table}[htbp]
\centering
\caption{Datewise decomposition for the degree-three
Bermudan policy under the reference magnitudes and the shifted interval bound,
by exact finite-model summation. The columns $W_j$ and $Z_j$ sum to $W_\Sigma$
and $Z_\Sigma$.}
\label{tab:bermudan-by-date}
\begingroup
\small
\setlength{\tabcolsep}{5pt}
\begin{tabular}{rrrrr}
\toprule
Date $j$ & States & $\sum_x p_j(x)d_j(x)$ & $W_j$ & $Z_j$\\
\midrule
0 & 1  & 0.000000 & 0.000000 &  539.971\\
1 & 4  & 0.000000 & 0.000000 &  483.952\\
2 & 9  & 0.000000 & 0.000000 &  594.187\\
3 & 16 & 0.000000 & 0.000468 &  534.526\\
4 & 25 & 0.021701 & 0.023420 &  975.847\\
5 & 36 & 0.101295 & 0.107045 & 1491.745\\
6 & 49 & 0.054617 & 0.113949 & 4854.716\\
7 & 64 & 0.014750 & 0.132115 & 6685.708\\
\bottomrule
\end{tabular}
\endgroup
\end{table}

Structural masking removes magnitude slack on zero-defect boundary states
while preserving the policy-loss target. On the common date-sum scale, define
the unmasked certificate by
\[
 W_\Sigma^{\rm full}
 =\sum_{j=0}^{H-1}\E_{p_j}
 \frac{(m_j-s_jb_j)^2}{4b_j}.
\]
The masked certificate is $W_\Sigma$ in
\eqref{eq:policy-certificate}. Across all twelve fit--candidate comparisons,
the masked and unmasked quantities bound the same local-defect total
\[
\sum_j\E_{p_j}d_j=0.192364,
\]
and
\begin{equation}
 W_\Sigma^{\rm full}-W_\Sigma
 =\sum_{j=0}^{H-1}\E_{p_j}
   \frac{\ind_{\mathcal D_j^c}(|m_j|-b_j)^2}{4b_j}\geq0.
 \label{eq:mask-common-scale}
\end{equation}
Their difference is exactly the magnitude-calibration slack on the excluded
zero-defect states. Across the fitted degree-three candidates of the
calibration study, masking lowers the certificate by $13$--$32\%$ and removes
no loss: for the floor $h=0.05$ the certificate falls from
$1.000$--$1.217$ to $0.866$--$1.041$, and for $\lambda=10^{-4}$ from
$0.713$--$0.758$ to $0.586$--$0.626$.

\FloatBarrier

\phantomsection
\label{app:b2-stopping-correction}

The pathwise refinement supplies a second upper-bound channel for fitted
continuation values. With exact continuations, $\E\Delta_\pi$ exceeds the policy gap
by at most $0.0038$ across the five policies; for the degree-three policy,
\[
\E\Delta_\pi=0.091564,
\qquad
J^*-J^\pi=0.091530.
\]
The combined selection rule
\[
\min\{W_\Sigma,\E\widehat\Delta_\pi+\Gamma_\pi\}
\]
identifies the active certificate for each fitted policy. In the reported
five-policy comparison, the direct quadratic certificate $W_\Sigma$ is the
active bound throughout.

Table~\ref{tab:b2-stopping-correction} is obtained by exact enumeration of
all $4^8=65{,}536$ paths for the five fixed policies. Exact continuation values
determine $\E\Delta_\pi$, whereas the fitted continuation functions determine
$\E\widehat\Delta_\pi$ and $\Gamma_\pi$ under the same structural mask and
full-process marginals used in the Bermudan certificate.

\begin{table}[htbp]
\centering
\caption{Policy-loss bounds for five Bermudan
policies of regression degree $d_{\rm fit}$, by exact enumeration of all $4^8$
paths. $\E\Delta_\pi$ uses exact continuation values; $\E\widehat\Delta_\pi$
and the correction $\Gamma_\pi$ use the degree-five continuation predictors
$\widehat C_j$ fitted after each policy is frozen, which also define the
reference magnitudes of $W_\Sigma$. The last column is the implementable
pathwise bound.}
\label{tab:b2-stopping-correction}
\begingroup
\small
\setlength{\tabcolsep}{4pt}
\renewcommand{\arraystretch}{1.10}
\begin{tabular}{@{}rrrrrrrr@{}}
\toprule
$d_{\mathrm{fit}}$
& $J^*-J^\pi$
& $\E\Delta_\pi$
& $\sum_j\E d_j$
& $W_\Sigma$
& $\E\widehat\Delta_\pi$
& $\Gamma_\pi$
& $\E\widehat\Delta_\pi+\Gamma_\pi$\\
\midrule
0 & $0.034272$ & $0.037002$ & $0.120862$ & $0.273863$
  & $0.036616$ & $1.672509$ & $1.709125$ \\
1 & $0.348472$ & $0.350491$ & $0.420674$ & $0.614170$
  & $0.509688$ & $1.809324$ & $2.319012$ \\
2 & $0.256975$ & $0.260758$ & $0.379011$ & $0.597386$
  & $0.365347$ & $1.863902$ & $2.229249$ \\
3 & $0.091530$ & $0.091564$ & $0.192364$ & $0.376996$
  & $0.094883$ & $1.919189$ & $2.014072$ \\
4 & $0.081422$ & $0.081460$ & $0.168257$ & $0.351173$
  & $0.138740$ & $1.918566$ & $2.057307$ \\
\bottomrule
\end{tabular}
\endgroup
\end{table}

\FloatBarrier

\subsection{In-the-money regression}
\label{app:itm}

The policies of Sec.~\ref{sec:bermudan-numeric} are fitted on all reachable
nodes under the full-process marginals. The standard regression
of~\cite{longstaffschwartz} instead fits only the in-the-money nodes,
$g_j>0$, and continues wherever $g_j=0$. Table~\ref{tab:itm} repeats the
study with this rule, keeping the basis, probability weights, SVD cutoff,
reference magnitudes, structural mask and degree-five predictors $\widehat C_j$
unchanged, again by exact enumeration of all $4^8$ paths.

The in-the-money fit produces markedly better policies. Degrees three and four
yield the same exercise rule, which is optimal on the lattice, and degrees one
and two lie within $0.0023$ of $J^*$. For the two optimal policies the
certificate is pure calibration slack, $0.92\%$ of $J^*$. All four
near-optimal policies are certified below $1.05\%$ of $J^*$, against $3.60\%$
for the constant fit. Every local defect and between $99.4\%$ and $99.7\%$ of
the calibration slack fall on dates five to seven, and $W_\Sigma$ is
$2.9$--$10.8$ times tighter than the non-nested dual bound, whose correction
$\Gamma_\pi$ stays in $[1.64,1.65]$. With oracle magnitudes,
$b_j=b_\lambda$ of~\eqref{eq:calibration-magnitude} with $F=m_j$ and
$\lambda=10^{-6}$, the certificate equals the local-defect sum to within
$10^{-5}$ and orders all five policies as their gaps. With the degree-five
reference magnitudes, the slack exceeds the gap difference of degrees one and
two, and their order is exchanged. This is the calibration frontier of
Sec.~\ref{sec:calibration-numeric} at work: a certificate resolves policies
whose gaps differ by more than its calibration slack.

\begin{table}[htbp]
\centering
\caption{Bermudan study with the in-the-money regression
of~\cite{longstaffschwartz}, by exact enumeration. $W_\Sigma$ uses the
degree-five reference magnitudes of Table~\ref{tab:bermudan}; the oracle
column uses $b_\lambda$ with $F=m_j$ and $\lambda=10^{-6}$. The last column
is the non-nested dual bound $\E\widehat\Delta_\pi+\Gamma_\pi$ relative to
$W_\Sigma$.}
\label{tab:itm}
\begingroup
\small
\setlength{\tabcolsep}{4pt}
\begin{tabular}{@{}rrrrrrrr@{}}
\toprule
$d_{\rm fit}$ & $J^*-J^\pi$ & $\sum_j\E d_j$ & $W_\Sigma$
 & $W_\Sigma$ (oracle) & $\E\widehat\Delta_\pi$ & $\Gamma_\pi$ & Dual$/W_\Sigma$\\
\midrule
0 & $0.089103$ & $0.454868$ & $0.599393$ & $0.455031$ & $0.086998$ & $1.653500$ & $2.90$\\
1 & $0.002266$ & $0.012387$ & $0.164843$ & $0.012394$ & $0.003353$ & $1.636050$ & $9.95$\\
2 & $0.000423$ & $0.009574$ & $0.174189$ & $0.009581$ & $0.000827$ & $1.648255$ & $9.47$\\
3 & $0.000000$ & $0.000000$ & $0.152431$ & $0.000007$ & $0.000000$ & $1.638083$ & $10.75$\\
4 & $0.000000$ & $0.000000$ & $0.152431$ & $0.000007$ & $0.000000$ & $1.638083$ & $10.75$\\
\bottomrule
\end{tabular}
\endgroup
\end{table}

\FloatBarrier

\subsection{Access-regime validation}
\label{app:a1-original-access}

Table~\ref{tab:a1-original-access} reports the original-scenario benchmark of
Sec.~\ref{sec:original-access-benchmark}. The supplied-normalizer row is the
access regime in which $Z_b$ and the reweighted preparation are already
available; the classical-to-quantum work ratio under original access is
$84.7$--$84.9$.

\begin{table}[htbp]
\centering
\caption{Certification without a supplied normalizer.
Acceptance counts over four LOW ($W_b\leq\eps/4$) and four HIGH
($W_b\geq2\eps$) configurations with $1{,}000$ trials each; priced work per
trial that does not return early.}
\label{tab:a1-original-access}
\begingroup
\small
\setlength{\tabcolsep}{6pt}
\begin{tabular}{lrrr}
\toprule
Method & LOW accepted & HIGH accepted & Priced oracle work\\
\midrule
Quantum, learned $Z_b$ & $4{,}000/4{,}000$ & $0/4{,}000$ & $285{,}169$\\
Quantum, known $Z_b$ & $4{,}000/4{,}000$ & $0/4{,}000$ & $15{,}850$\\
Classical, learned $Z_b$ & $4{,}000/4{,}000$ & $0/4{,}000$ & $(24.15\text{--}24.21)\times10^6$\\
\bottomrule
\end{tabular}
\endgroup
\end{table}

The construction separates the LOW and HIGH regimes in all $27$
method--configuration cells of the $27{,}000$-trial experiment: every LOW
trial is accepted and every HIGH trial is rejected. For a zero-event cell,
the two-sided 95\% Clopper--Pearson upper endpoint is $0.0036821$.

The validation covers two source families, LOW and HIGH promise inputs, and an
early-return case. The heralded construction uses a 9-bit, 31-shot
normalization stage followed by an 8-bit, 31-shot certification stage; the
supplied-normalizer reference uses 6 bits and 25 shots. The finite input values
are $(0.0010612,0.001356)$ for the LOW cases,
$(0.270716875,0.25194375)$ for the HIGH cases, and
$8.4896\times10^{-6}$ for the early-return case. Finite-precision accounting
is given in Appendix~\ref{app:finite}.

\FloatBarrier

\section{Heterogeneous simulation costs}\label{app:hetero}\label{sec:stratified}

A coherent circuit padded to a common running time incurs the largest stratum
cost on every call. Separate stratum preparations instead permit
stratum-dependent estimation accuracies. As in quantum multilevel Monte Carlo
\cite{anmlmc}, the allocation depends on both cost and contribution size; here
the squared conditional means admit a Euclidean error budget.

With the operations of Sec.~\ref{sec:projection}, partition the outer support into $k$ disjoint, computable
sets $E_i$, determined by $X$, with known probabilities $\pi_i>0$. For each
stratum, suppose a controlled reversible preparation of $p(x\mid E_i)$ is
supplied and
\[
0\leq G_b(x)\leq K_i
\]
on $E_i$, with known $K_i>0$. Define
\begin{equation}
 W_i=\E\!\left[
 \ind_{E_i}\frac{w(m-sb)^2}{4b}
 \right],
 \qquad
 S_i=\pi_iK_i,
 \qquad
 W_b=\sum_iW_i.
 \label{eq:strata-mass}
\end{equation}
Then $0\leq W_i\leq S_i$. Let $T_i\geq1$ bound a complete stratum-circuit
call, including stratum and conditional preparation, weight and source
arithmetic, flag rotations, reflections, inverses, and controlled operations.
No global normalizer is needed, because each contribution is normalized by
its public bound $S_i$.

\begin{proposition}[Certification with unequal simulation costs]\label{prop:stratified}
Under the stratum access above, for $\eps>0$ and $0<\beta<1/2$, an algorithm
returns $\bar W$ such that, with probability at least $1-\beta$,
\[
 W_b\leq\bar W,\qquad
 W_b\leq\eps/4\ \Longrightarrow\ \bar W\leq\eps.
\]
Its work is bounded on every outcome by
\begin{equation}
 \widetilde O\!\left(
 \sum_{i=1}^k T_i+
 \frac{
 \left[\sum_{i=1}^k(T_i\sqrt{S_i})^{2/3}\right]^{3/2}
 }{\sqrt\eps}
 \right).
 \label{eq:stratified-work}
\end{equation}
\end{proposition}

If
\[
\sum_iS_i\leq\eps,
\]
return $\bar W=\sum_iS_i$ without simulation. Otherwise, a weight flag and
conditional projection encode each contribution with success probability
$W_i/S_i$. The exponent $2/3$ follows from minimizing the leading estimation
cost under a joint squared-error constraint
(Appendix~\ref{app:stratified}).

Strata of comparable cost can be pooled coherently before allocating accuracy
across groups. Grouping by running time also appears in variable-time quantum
search \cite{ambainissearch}. Define
\[
 \mathcal B_\ell
 =\{i:2^{\ell-1}<T_i\leq2^\ell\},
 \quad \ell\in\mathbb Z_{\geq0},
 \qquad
 T_{\max}=\max_iT_i,
 \qquad
 \mathcal T_2=\sum_iS_iT_i^2.
\]
For each nonempty $\mathcal B_\ell$, assume that the label amplitudes
\[
\sqrt{\frac{S_i}{\sum_{j\in\mathcal B_\ell}S_j}}
\]
can be prepared and that the corresponding stratum circuits can be selected
coherently, with the complete pooled preparation, its inverse, reflections,
and controlled calls each costing $O(2^\ell)$.

\begin{theorem}[Pooling within cost levels]\label{thm:cost-buckets}
Under this pooled access, the guarantees of
Proposition~\ref{prop:stratified} hold with work bounded on every outcome by
\begin{equation}
 \widetilde O\!\left(
 T_{\max}+\sqrt{\mathcal T_2/\eps}
 \right).
 \label{eq:bucket-work}
\end{equation}
\end{theorem}

\begin{corollary}[Cost-aware cutoff certification]\label{cor:cost-cutoff}
Under the pooled access of Theorem~\ref{thm:cost-buckets}, let
$T_\eps$ be the smallest dyadic cutoff for which
\[
  \sum_{i:T_i>T_\eps}S_i\leq\eps/4.
\]
If $\sum_iS_i\leq\eps$, the deterministic upper bound
$\bar W=\sum_iS_i$ suffices. Otherwise, for $0<\beta<1/2$, an algorithm
returns $\bar W$ with
\[
 W_b\leq\bar W,
 \qquad
 W_b\leq\eps/4\ \Longrightarrow\ \bar W\leq\eps
\]
with probability at least $1-\beta$, and its work is bounded on every outcome by
\begin{equation}
 \widetilde O\!\left(
 T_\eps+
 \sqrt{\frac{1}{\eps}
       \sum_{i:T_i\leq T_\eps}S_iT_i^2}
 \right).
 \label{eq:truncated-bucket-work}
\end{equation}
The cutoff is computed from the public costs and bounds before estimation.
\end{corollary}

In the price interval of Sec.~\ref{sec:work}, if
$\sum_iS_i>\eps_{\mathrm{price}}/2$, the certificate term
of~\eqref{eq:full-price-cost} becomes
\[
 \widetilde O\!\left(
 T_{\eps_{\mathrm{price}}/2}
 +\sqrt{\frac1{\eps_{\mathrm{price}}}
  \sum_{i:T_i\leq T_{\eps_{\mathrm{price}}/2}}S_iT_i^2}
 \right),
\]
and if $\sum_iS_i\leq\eps_{\mathrm{price}}/2$ the deterministic bound suffices.
For the stopping certificate of Sec.~\ref{sec:stopping}, dates are strata
with $S_j=(1/H)(HK_j)=K_j$. If $T_j\geq1$ bounds a complete datewise call,
including preparation of $p_j$ and the rollout, pooling gives work
\[
 \widetilde O\!\left(
 \max_jT_j+
 \sqrt{\frac{\sum_{j=0}^{H-1}K_jT_j^2}{\eps}}
 \right).
\]

\subsection{Proofs}\label{app:stratified}
\begin{proof}[Proof of Proposition~\ref{prop:stratified}]
For $x\in E_i$, prepare $p(x\mid E_i)$, rotate a weight flag with amplitude $\sqrt{G_b(x)/K_i}$, reverse the weight arithmetic, and apply the conditional encoding on its successful branch. Requiring both flags to be one and the conditional registers to be zero gives the successful coefficient
\[
 \sqrt{\frac{p_x}{\pi_i}}\sqrt{\frac{G_b(x)}{K_i}}
 \frac{m(x)-s(x)b(x)}{D_b(x)}
 =\frac1{\sqrt{S_i}}\sqrt{\frac{p_xw(x)}{4b(x)}}
   \bigl(m(x)-s(x)b(x)\bigr).
\]
Squaring and summing over $E_i$ gives success probability $W_i/S_i$.

If $\sum_iS_i\leq\eps$, the certificate is bounded by the public masses. Otherwise choose the error allocation and output rule
\begin{equation}
 \begin{aligned}
 \eta_i&=\frac{\sqrt\eps}{4}
 \frac{(T_i\sqrt{S_i})^{1/3}}
 {\bigl[\sum_j(T_j\sqrt{S_j})^{2/3}\bigr]^{1/2}},\\
 \bar W&=\left(\sqrt{\sum_i S_i\widehat\alpha_i^2}
                    +\frac{\sqrt\eps}{4}\right)^2.
 \end{aligned}
 \label{eq:stratified-allocation}
\end{equation}
Here $\widehat\alpha_i\in[0,1]$ is the amplitude estimate for stratum $i$. If $\eta_i\geq\sqrt{S_i}$, set $\widehat\alpha_i=0$ without queries. Otherwise use Lemma~\ref{lem:amplitude} with tolerance $\eta_i/\sqrt{S_i}$ and failure probability $\beta/k$. A union bound gives, with probability at least $1-\beta$,
\[
 \left|\sqrt{S_i}\widehat\alpha_i-\sqrt{W_i}\right|\leq\eta_i
 \quad\text{for all }i.
\]
Since $\sum_i\eta_i^2=\eps/16$, the reverse triangle inequality in Euclidean space yields
\[
 \left|\sqrt{\sum_iS_i\widehat\alpha_i^2}-\sqrt{W_b}\right|
 \leq\left[\sum_i
   \left(\sqrt{S_i}\widehat\alpha_i-\sqrt{W_i}\right)^2\right]^{1/2}
 \leq\frac{\sqrt\eps}{4}.
\]
Consequently $W_b\leq\bar W$, and $W_b\leq\eps/4$ implies
$\sqrt{\bar W}\leq\sqrt{W_b}+\sqrt\eps/2\leq\sqrt\eps$.

The total work is
\[
 \widetilde O\!\left(\sum_iT_i+
                  \sum_i\frac{T_i\sqrt{S_i}}{\eta_i}\right).
\]
For any positive allocation, H\"older's inequality gives
\[
 \left[\sum_i(T_i\sqrt{S_i})^{2/3}\right]^{3/2}
 \leq\left(\sum_i\frac{T_i\sqrt{S_i}}{\eta_i}\right)
       \left(\sum_i\eta_i^2\right)^{1/2}.
\]
The allocation in~\eqref{eq:stratified-allocation} attains equality and minimizes $\sum_iT_i\sqrt{S_i}/\eta_i$ subject to $\sum_i\eta_i^2\leq\eps/16$. Substitution proves~\eqref{eq:stratified-work}. The tolerances and query budgets are fixed before estimation, so the work bound holds on every outcome.
\end{proof}

\begin{proof}[Proof of Theorem~\ref{thm:cost-buckets}]
Let $S_\ell^{\rm B}=\sum_{i\in\mathcal B_\ell}S_i$, and let $N_{\mathrm{cost}}$ count the nonempty cost levels. All level sums below range over these levels. Retaining the stratum label when coherently selecting the circuits gives level success probability
\[
 \sum_{i\in\mathcal B_\ell}
 \frac{S_i}{S_\ell^{\rm B}}\frac{W_i}{S_i}
 =\frac{\sum_{i\in\mathcal B_\ell}W_i}{S_\ell^{\rm B}}.
\]
Apply the error-allocation construction above to these level circuits, whose costs are $O(2^\ell)$ by assumption. H\"older's inequality and $2^{\ell-1}<T_i$ for $i\in\mathcal B_\ell$ give
\[
 \begin{aligned}
 \left[\sum_\ell(4^\ell S_\ell^{\rm B})^{1/3}\right]^{3/2}
 &\leq N_{\mathrm{cost}}
       \left(\sum_\ell4^\ell S_\ell^{\rm B}\right)^{1/2}
 \leq2N_{\mathrm{cost}}\sqrt{\mathcal T_2},\\
 \sum_\ell2^\ell&<4T_{\max}.
 \end{aligned}
\]
The work is therefore $\widetilde O(T_{\max}+N_{\mathrm{cost}}\sqrt{\mathcal T_2/\eps})$. Since $N_{\mathrm{cost}}\leq1+\lceil\log_2T_{\max}\rceil$, this proves~\eqref{eq:bucket-work}. The same allocation and union-bound argument supplies the confidence and acceptance guarantees.
\end{proof}

\begin{proof}[Proof of Corollary~\ref{cor:cost-cutoff}]
The cutoff exists because the tail sum vanishes when $2^\ell\geq T_{\max}$. Since $\sum_iS_i>\eps$ and the omitted sum is at most $\eps/4$, at least one stratum is retained. The retained strata form complete cost levels, so their pooled circuits are supplied by the existing access assumption.

Write $S_\ell^{\rm B}=\sum_{i\in\mathcal B_\ell}S_i$ as in the pooling proof. All level sums below range over nonempty levels with $2^\ell\leq T_\eps$. Apply the allocation in~\eqref{eq:stratified-allocation} to these level circuits, replacing the total squared-error budget $\eps/16$ by $\eps/64$ and assigning total failure probability $\beta$. The resulting amplitude estimates satisfy, with probability at least $1-\beta$,
\[
 \left|
 \sqrt{\sum_{\ell:2^\ell\leq T_\eps}
                   S_\ell^{\rm B}\widehat\alpha_\ell^2}
 -\sqrt{\sum_{i:T_i\leq T_\eps}W_i}
 \right|\leq\frac{\sqrt\eps}{8}.
\]
Return
\[
 \bar W=\sum_{i:T_i>T_\eps}S_i+
 \left(\sqrt{\sum_{\ell:2^\ell\leq T_\eps}
                    S_\ell^{\rm B}\widehat\alpha_\ell^2}
                    +\frac{\sqrt\eps}{8}\right)^2.
\]
On this confidence event, the first term bounds the omitted contribution and the second bounds the retained contribution, giving $W_b\leq\bar W$. If $W_b\leq\eps/4$, then
\[
 \begin{aligned}
 \bar W
 &\leq\sum_{i:T_i>T_\eps}S_i+
       \left(\sqrt{\sum_{i:T_i\leq T_\eps}W_i}
                         +\frac{\sqrt\eps}{4}\right)^2\\
 &\leq\frac\eps4+
       \left(\frac{\sqrt\eps}{2}+\frac{\sqrt\eps}{4}\right)^2
 =\frac{13\eps}{16}<\eps.
 \end{aligned}
\]
Thus the original acceptance guarantee is preserved.

Halving the aggregate error tolerance changes the estimation work by a constant factor. The retained level costs satisfy
\[
 \sum_{\ell:2^\ell\leq T_\eps}2^\ell<2T_\eps,\qquad
 \sum_{\ell:2^\ell\leq T_\eps}4^\ell S_\ell^{\rm B}
 \leq4\sum_{i:T_i\leq T_\eps}S_iT_i^2.
\]
Applying the H\"older bound from the pooling proof to at most $1+\log_2T_\eps$ retained levels proves~\eqref{eq:truncated-bucket-work}. The supplied data fix all tolerances and query budgets before estimation, giving a per-outcome work bound. The implementation-error allocation below applies with the reduced error budget.

The cutoff and omitted upper bound can be computed by sorting the costs and scanning the occupied levels, using $O(k\log k)$ comparisons and $O(k)$ arithmetic operations. The expression inside~\eqref{eq:truncated-bucket-work} is nondecreasing as the cutoff increases, so $T_\eps$ minimizes it among dyadic cutoffs whose omitted upper bound is at most $\eps/4$. Finally, $T_\eps\leq2^{\lceil\log_2T_{\max}\rceil}<2T_{\max}$, so retaining all levels recovers~\eqref{eq:bucket-work} up to a constant factor.
\end{proof}

For the classical comparison, draw the stratum label with probability $S_i/\sum_jS_j$, prepare $x$ from $p(x\mid E_i)$, and use the conditional source
\[
 \sqrt{\frac{G_b(x)}{K_i}}\,\frac{\chi_b(x,y)}{D_b(x)}\in[-1,1].
\]
Its squared conditional mean, averaged within stratum $i$, is $W_i/S_i$. Averaging over the label gives
\[
 \sum_i\frac{S_i}{\sum_jS_j}\frac{W_i}{S_i}
 =\frac{W_b}{\sum_jS_j}.
\]
Theorem~\ref{thm:classical}, with threshold $\eps/\sum_jS_j$, therefore solves~\eqref{eq:promise}. Let $T_i^{\rm C}$ include label generation and the per-sample stratum cost. The fixed sampling schedules give expected work
\begin{equation}
 \widetilde O\!\left(\frac{\sum_iS_iT_i^{\rm C}}{\eps}\right),
 \qquad 0<\eps\leq\frac14\sum_iS_i,
 \label{eq:stratified-classical}
\end{equation}
at fixed confidence. This follows by multiplying the total sample bound by the mean sample cost $\sum_iS_iT_i^{\rm C}/\sum_jS_j$.

The dependence on source costs is illustrated by two configurations. When all $T_i=T_{\max}$ and all $S_i$ are equal, the accuracy-dependent term in~\eqref{eq:stratified-work} is $kT_{\max}\sqrt{\sum_iS_i/\eps}$, whereas pooling gives $T_{\max}\sqrt{\sum_iS_i/\eps}$. For two strata with $(S_1,S_2)=(1,T_{\max}^{-2})$ and $(T_1,T_2)=(1,T_{\max})$, one has $\mathcal T_2=2$. The pooled bound is $\widetilde O(T_{\max}+\eps^{-1/2})$, compared with $\widetilde O(T_{\max}[1+\eps^{-1/2}])$ for a fully padded preparation. With $T_i^{\rm C}=T_i$,~\eqref{eq:stratified-classical} gives $\widetilde O(\eps^{-1})$ expected work in its stated accuracy range.

For outer-state partitions, each $E_i$ is determined by $X$, so conditioning on $E_i$ leaves the conditional simulation law given $X$ unchanged. Thus the stratum contributions sum to the original $W_b$. In the datewise stopping application, adjoining a uniform date label to the outer state and multiplying the weight by $H$ preserves the sum over dates. A datewise bound $K_j$ then gives stratum probability $1/H$ and range-factor bound $HK_j$, hence $S_j=K_j$.

To account for implementation error, suppose that the implemented successful branch differs from its ideal counterpart by at most $\nu_i$ in Hilbert norm. Statistical amplitude tolerance $\eta_i/(2\sqrt{S_i})$ and $\sqrt{S_i}\nu_i\leq\eta_i/2$ ensure
\[
 \left|\sqrt{S_i}\widehat\alpha_i-\sqrt{W_i}\right|\leq\eta_i
\]
on the confidence event. The same Euclidean error bound proves the certification guarantees. This argument also applies to the complete pooled level circuits. The stratum probabilities and conditional laws are those of the fixed finite model; its discretization error is treated in Appendix~\ref{app:finite}.

We establish the matching lower bounds in a priced-oracle model for payoff bits $f(i,r)$.
\phantomsection\label{app:cost-lower} A coherent query, or its
inverse, on a set of stratum labels is charged the largest $T_i$ in that set,
while a classical query to stratum $i$ costs $T_i$. Input-independent
operations are free, and both models permit direct scenario queries.

\begin{proposition}[Worst-case cost comparison]\label{prop:cost-lower}
Fix $S_i\geq4\eps$ and $T_i\geq1$, and write $\mathcal T_1=\sum_iS_iT_i$ and $\mathcal T_2=\sum_iS_iT_i^2$. In this priced-oracle model, finite sources exist for which testing $W_b\leq\eps/4$ against $W_b\geq2\eps$ requires worst-case expected work
\begin{equation}
 {\operatorname{Work}_{\mathrm Q}}=\Omega\!\left(\sqrt{\frac{\mathcal T_2}{{N_{\mathrm{cost}}}\eps}}\right),
 \qquad {\operatorname{Work}_{\mathrm C}}=\Omega\!\left(\frac{\mathcal T_1}{{N_{\mathrm{cost}}}\eps}\right)
 \label{eq:cost-lower}
\end{equation}
at error at most $1/10$, where ${N_{\mathrm{cost}}}$ is the number of occupied dyadic cost levels. Together with~\eqref{eq:bucket-work} and~\eqref{eq:stratified-classical}, this gives minimax costs $\widetilde\Theta(\sqrt{\mathcal T_2/\eps})$ quantum and $\widetilde\Theta(\mathcal T_1/\eps)$ classical for this class with efficient preparation and selection. 
\end{proposition}
\begin{proof}
Take $\pi_i=1/k$, $K_i=kS_i$, and $N_i=\lfloor S_i/(2\eps)\rfloor$. Conditional on $i$, the outer scenario $r$ is uniform on $N_i$ locations. Let
\[
 \Phi(i,r)=K_i(2f(i,r)-1),\qquad
 s=-1,\quad b(i,r)=K_i,\quad D_b(i,r)=2K_i,\quad w=1.
\]
There is no inner randomness. Thus $G_b=K_i$ and
$W_i=(S_i/N_i)\sum_r f(i,r)$, with zero slack. The null input has $W_b=0$; a single marked location has $W_b=S_i/N_i\geq2\eps$. All supplied bounds, laws, and decisions are identical across these inputs.

Restrict the possible mark to one cost level $\mathcal B_\ell$, containing $N_\ell=\sum_{i\in \mathcal B_\ell}N_i$ locations. Queries to other levels carry no information and can be replaced by known identities. Every query involving this level costs more than $2^{\ell-1}$. The search lower bound \cite{bennett} gives $\Omega(\sqrt{N_\ell})$ such quantum queries; classically, coupling to a uniform marked location gives $\Omega(N_\ell)$ queries. These bounds also hold for worst-case expected budgets: truncating at a constant multiple of that budget reduces to a bounded-budget algorithm with constant error. Since $N_i\geq S_i/(4\eps)$ and $T_i\leq2^\ell$ on the level, these costs are respectively
\[
 \Omega\!\left(\sqrt{\sum_{i\in \mathcal B_\ell}S_iT_i^2/\eps}\right),
 \qquad \Omega\!\left(\sum_{i\in \mathcal B_\ell}S_iT_i/\eps\right).
\]
Choose the maximizing level for each bound and use that its sum is at least $1/{N_{\mathrm{cost}}}$ of the total. Finally, $S_i\geq4\eps$ implies $\sqrt{\mathcal T_2/\eps}\geq2T_{\max}$, absorbing the setup term in the upper bound.
\end{proof}

For common costs, define $S=\sum_iS_i$, $\overline T=\mathcal T_1/S$, and $T_{\rm rms}=\sqrt{\mathcal T_2/S}$. The ratio of these minimax complexities, up to logarithms, is
\begin{equation}
 \frac{{\operatorname{Work}_{\mathrm C}}^*}{{\operatorname{Work}_{\mathrm Q}}^*}=\widetilde\Theta\!\left(
 \sqrt{S/\eps}\,\frac{\overline T}{T_{\rm rms}}\right).
 \label{eq:cost-advantage}
\end{equation}
Equal costs recover the square-root advantage in normalized accuracy. With
heterogeneous costs the advantage is reduced by the ratio of the mean to the
root-mean-square cost, and the lower-bound construction realizes it as an
exposure problem with deterministic conditional payoffs.

\subsection{Numerical comparison}
\label{sec:supp-unequal-cost}

\begin{figure}[htbp]
\centering
\IfFileExists{figures/fig_me3_declared_work.png}{%
  \includegraphics[width=\linewidth]{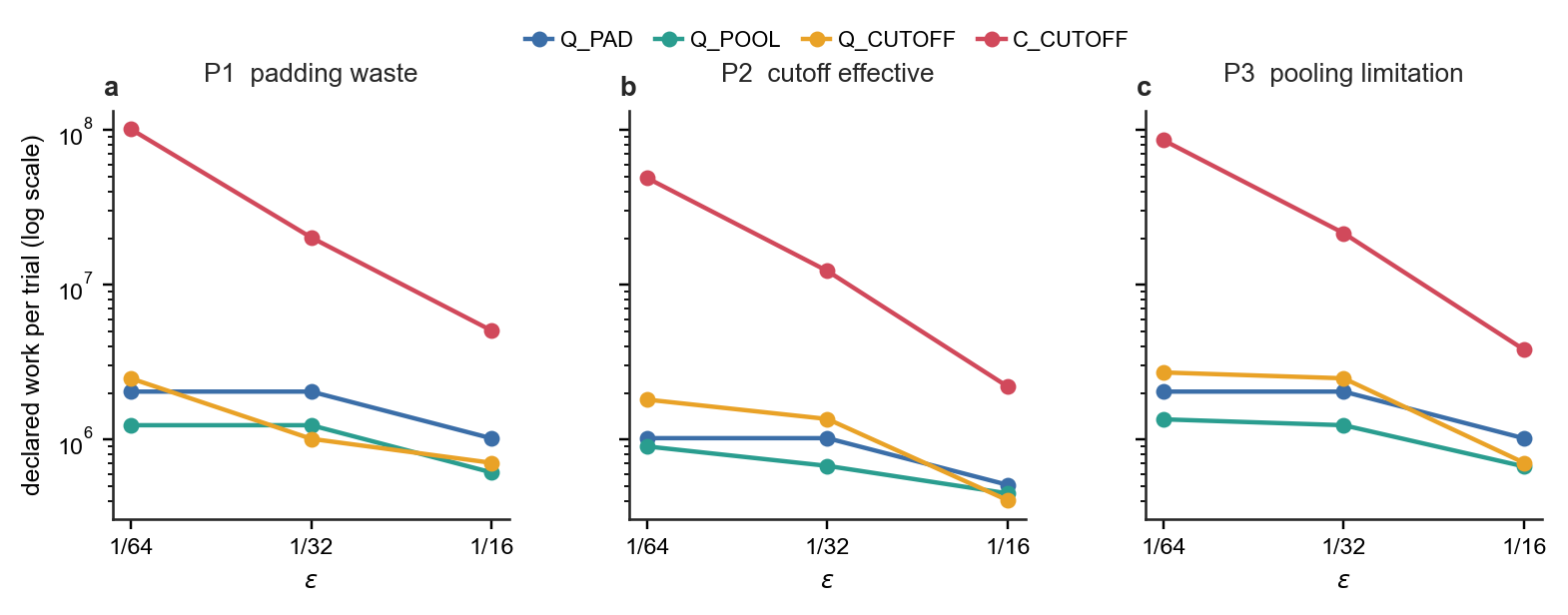}%
}{%
  \framebox{\parbox{0.85\linewidth}{\centering\vspace{2cm}
  \textbf{Figure 6 Placeholder (\texttt{figures/fig\_me3\_declared\_work.png})}\\
  \small\textit{Automatically loads the image when compiled with the \texttt{figures/} directory.}
  \vspace{2cm}}}%
}
\caption{Priced work per trial of the padded, pooled,
quantum-cutoff and classical-cutoff schedules across the tolerance grid for
panels P1--P3. The cheaper of pooling and cutoff depends on the tolerance and
on the price of the expensive tail; in P1 the cheapest quantum schedule needs
$8.3$--$82$ times less work than the classical cutoff schedule.}
\label{fig:unequal-cost-work}
\end{figure}

When strata have different simulation prices, there are two ways to save
work: pooling strata of similar cost (Theorem~\ref{thm:cost-buckets}) and
omitting an expensive tail whose public mass bound is small
(Corollary~\ref{cor:cost-cutoff}). Three eight-stratum panels vary the price
dispersion and the mass of the expensive tail
(Appendix~\ref{app:unequal-cost-settings}). The two mechanisms are
complementary. In
panel P1 the pooled schedule is $39\%$ cheaper than padding at
$\eps=1/64$ ($1.24\times10^6$ against $2.04\times10^6$ units) and cheaper than
the cutoff schedule, cutoff is cheaper at $\eps=1/32$, and pooling is cheaper
again at $\eps=1/16$; in P2 cutoff wins only at $\eps=1/16$, and in P3 pooling
wins throughout. The reversals follow the dyadic cutoff levels, which jump
between tolerances (Appendix~\ref{app:unequal-cost-settings}). The classical
cutoff schedule, run on the same panels and cutoff rule, needs
$1.0\times10^8$, $2.0\times10^7$ and $5.1\times10^6$ units per trial in P1 at
$\eps=1/64$, $1/32$ and $1/16$, i.e.\ $82$, $20$ and $8.3$ times the cheapest
quantum schedule (Fig.~\ref{fig:unequal-cost-work}).

Because both bounds are computable from the public masses and prices before
any estimation, the choice between them need not be guessed: evaluating
\eqref{eq:bucket-work} and~\eqref{eq:truncated-bucket-work} and running the
cheaper schedule attains the minimum of the two at no simulation cost. All
$72{,}000$ trials across panels, tolerances and schedules return the correct
LOW/HIGH decision.

\FloatBarrier

\label{app:unequal-cost-settings}

The unequal-cost benchmark varies the mass and price of the expensive tail
across three finite panels. Each panel contains eight strata with public
masses $S_i$ and prices $T_i$. The outer states are
$x=(i,\sigma)$, $\sigma\in\{-1,1\}$, with $p_x=S_i/2$. The conditional source
is deterministic, with
\[
s=b=w=1,\qquad D_b=2,\qquad
\Phi(i,\sigma)=1+2\sigma\sqrt{W_i/S_i}.
\]
Thus $G_b=K_i=1$, $Z_b=\sum_iS_i=1$, and the certificate contribution of
stratum $i$ is $W_i$. The LOW input has $W_i=0.001S_i$ in every panel,
whereas Table~\ref{tab:unequal-cost-inputs} reports the panel-specific $W_i$ vectors for the HIGH input.
Both hidden inputs share the public masses and prices, and their total
certificates are $0.001$ and $0.16$, respectively.

\begin{table}[htbp]
\centering
\caption{Public masses $S_i$, prices $T_i$ and
HIGH-input certificate contributions $W_i$ of the three eight-stratum panels,
ordered by stratum index; adjacent strata share a cost level. The LOW input
has $W_i=0.001S_i$.}
\label{tab:unequal-cost-inputs}
\begingroup
\small
\setlength{\tabcolsep}{5pt}
\begin{tabular}{@{}lll@{}}
\toprule
Panel & Quantity & Vector\\
\midrule
P1 & $S_i$
& $(0.30,0.25,0.18,0.16,0.06,0.045,0.003,0.002)$\\
   & $T_i$
& $(1,1,4,4,16,16,64,64)$\\
   & $W_i$
& $(0.06,0.05,0.03,0.019,0.0006,0.0003,0.00006,0.00004)$\\
\addlinespace
P2 & $S_i$
& $(0.40,0.37,0.09,0.07,0.035,0.025,0.006,0.004)$\\
   & $T_i$
& $(1,1,2,2,8,8,32,32)$\\
   & $W_i$
& $(0.0001,0.00005,0.06,0.04,0.035,0.024,0.0005,0.00035)$\\
\addlinespace
P3 & $S_i$
& $(0.36,0.31,0.15,0.10,0.04,0.03,0.007,0.003)$\\
   & $T_i$
& $(1,1,4,4,16,16,64,64)$\\
   & $W_i$
& $(0.06,0.04,0.025,0.015,0.012,0.007,0.0006,0.0004)$\\
\bottomrule
\end{tabular}
\endgroup
\end{table}

For each $\eps$, the cutoff is the smallest occupied dyadic cost threshold
whose omitted mass
$\sum_{T_i>T_\eps}S_i$ is at most $\eps/4$. Across the tolerance grid, the thresholds are
$(64,16,16)$ in P1, $(32,32,8)$ in P2, and $(64,64,16)$ in P3. The retained
upper bound receives another $\eps/4$ of slack, and the quantum phase outcomes
use the canonical-QPE probability mass function associated with each source
configuration. These thresholds generate the panel-specific schedules compared
in Sec.~\ref{sec:supp-unequal-cost}.

\FloatBarrier

\section{Finite precision and validation}\label{app:finite}

All circuit guarantees apply to a fixed finite source; discretization error is added through the stated interval extension, with the stopping-value bounds for optimal and policy values included separately.
If $|J-J_f|\leq b_J$, extending a confidence interval for
$J_f$ by $b_J$ at both endpoints preserves coverage for $J$.
For stopping gaps, the discretization bounds for the optimal
and policy values add.

Assume fixed unitary implementations with exact adjoints,
unchanged success projectors, and exact auxiliary estimation
operations. If the implemented successful branch differs
from the ideal branch by at most $\nu$ in Hilbert norm,
an amplitude estimate $\widehat\alpha$ with statistical
error $\xi$ satisfies
$|\widehat\alpha-\alpha|\leq\xi+\nu$
on its confidence event, by the reverse triangle inequality.
Here $\alpha$ is the ideal success amplitude, and $\nu$
bounds the error of the complete preparation.

For Theorem~\ref{thm:projection}, with known $Z_b>0$,
\[
 \begin{aligned}
 W_b
 &\leq
 \bar W:=Z_b(\widehat\alpha+\xi+\nu)^2,\\
 \sqrt{\bar W}
 &\leq
 \sqrt{W_b}+2\sqrt{Z_b}(\xi+\nu).
 \end{aligned}
\]
Thus $\sqrt{Z_b}(\xi+\nu)\leq\sqrt\eps/4$
preserves completeness at $W_b\leq\eps/4$.
Replacing $Z_b$ in $\bar W$ by a certified upper bound
$Z_+$ preserves validity on the joint confidence event;
a sufficient completeness condition becomes
\[
 \sqrt{\frac{Z_+}{Z_b}}\sqrt{W_b}
 +2\sqrt{Z_+}(\xi+\nu)
 \leq\sqrt{\eps}.
\]

For $0<\eps\leq Z_b/4$, Theorem~\ref{thm:depth} applied
to the implemented circuit gives
\[
 \Prb\!\left(
 \text{accept and }
 W_b>
 \left(\sqrt{2\eps}+\sqrt{Z_b}\nu\right)^2
 \right)\leq\beta.
\]
It accepts with probability at least $1-\beta$ if
$\sqrt{W_b}+\sqrt{Z_b}\nu\leq\sqrt\eps/2$.
Both statements follow by applying the amplitude
perturbation bound to the implemented success probability.

For Theorem~\ref{thm:heralded}, retain the calibration
$e,t,r_0$ of Appendix~\ref{app:heralded-proof}.
Use first-stage statistical tolerance $e/(2\sqrt K)$
and weight-flag amplitude error $\nu_X$ satisfying
$\sqrt K\nu_X\leq e/2$. Then
\[
 |\widehat z-\sqrt{Z_b}|
 \leq e/2+\sqrt K\nu_X
 \leq e
\]
on the first confidence event. The bracket
$Z_-\leq Z_b\leq Z_+$ and the early return
$\bar W=Z_+$ when $Z_+\leq\eps$ therefore remain valid.

On $Z_+>\eps$, condition on the first estimate and let
$\nu$ bound the successful-branch error of the complete
heralded preparation, including amplification, relative
to the ideal circuit selected by that estimate.
With statistical tolerance $t$,
\eqref{eq:heralded-certificate} gives
\[
 W_b
 \leq
 \bar W:=
 \frac{Z_+}{r_0}
 \left(\widehat\alpha_{\mathrm{herald}}+t+\nu\right)^2
\]
on the joint confidence event.
If $\nu\leq t$ and $W_b\leq\eps/4$, the bracket bound
$\sqrt{Z_+/Z_-}\leq16/15$ implies
\[
 \begin{aligned}
 \sqrt{\bar W}
 &\leq
 \frac1{\sqrt{r_0}}
 \left(
 \sqrt{\frac{Z_+}{Z_b}}\sqrt{W_b}
 +2\sqrt{Z_+}(t+\nu)
 \right)\\
 &\leq
 \frac{47}{60\sqrt{r_0}}\sqrt\eps
 <\sqrt\eps,
 \end{aligned}
\]
using $t=\sqrt{\eps/Z_+}/16$ and $r_0=15/16$.
Allocating failure probability $\beta/2$ to the first
estimate and conditional failure probability $\beta/2$
to the second preserves validity and completeness with
probability at least $1-\beta$.

Conditional on training, the decision, predictors, masks,
and floors are fixed. With independent validation randomness
and the source, mask, and implementation assumptions valid
conditional on training, averaging preserves the confidence
guarantees. Failure probabilities for separately certified
training or discretization assumptions add to the overall
budget.
\bibliographystyle{unsrt}   
\bibliography{references}         

\end{document}